# When Can fsQCA Consistency Be Trusted? Outcome Saturation, a Null Level, and a Diagnostic Procedure

**Yuki Toyoda**

Graduate School of Innovation Management, Hosei University, Tokyo, Japan

yuki.toyoda.ds@hosei.ac.jp · ORCID: 0009-0007-4477-1383

## Abstract

Fuzzy-set QCA commonly codes truth table rows using a fixed consistency threshold; however, this threshold’s evidential meaning depends on observed membership distributions. This study defines the null level of consistency as its expected value under the random reassignment of outcome values and derives exact formulas for the mean and standard deviation of its permutation distribution. Across 21 simulation experiments, fixed thresholds frequently admit causally false configurations as outcome saturation increases. A two-stage permutation procedure substantially reduces false discoveries under the complete null while retaining much of the detection ability of uncorrected permutation tests. Nevertheless, its performance depends on sample size, the number of conditions, and the distribution of memberships, and statistical association does not establish causal sufficiency. This study develops a diagnostic procedure, illustrates it using simulated and published data, and implements it in R. The results support reading consistency against a configuration-specific baseline rather than abandoning fuzzy calibration.

Keywords: fuzzy-set QCA, consistency, outcome saturation, null level, permutation test, truth table row coding

## 1. Introduction

### 1.1 How Strong Is a Consistency of 0.973?

In fuzzy-set qualitative comparative analysis (fsQCA), a truth table row is accepted as a candidate for sufficiency when its consistency clears a threshold, such as 0.80 (Greckhamer et al. 2018). Accordingly, how strong is the evidence when a row has a consistency of 0.973?

In a simulated data set of 30 cases (analyzed in Section 8), one combination of conditions had exactly this consistency. Each case’s membership in the combination was kept fixed and outcome values were randomly reassigned across cases to keep intact the distribution of outcome values. Consistency, averaged over many reassignments, was 0.974, which was slightly higher than the observed value. Even so, a threshold of 0.80 admitted all 13 observed rows of the truth table. Nine of them corresponded to no true path, and minimization returned a tautology, a formula in which every distinction between conditions vanished. By contrast, one true path had a consistency of 0.996 against a mean of 0.939 under reassignment. What separates the two combinations is not the size of their consistency but the difference between each consistency and its value under reassignment. Figure 1 shows all 13 observed rows: each clears 0.80, but their consistency lies at very different distances from their own null levels.

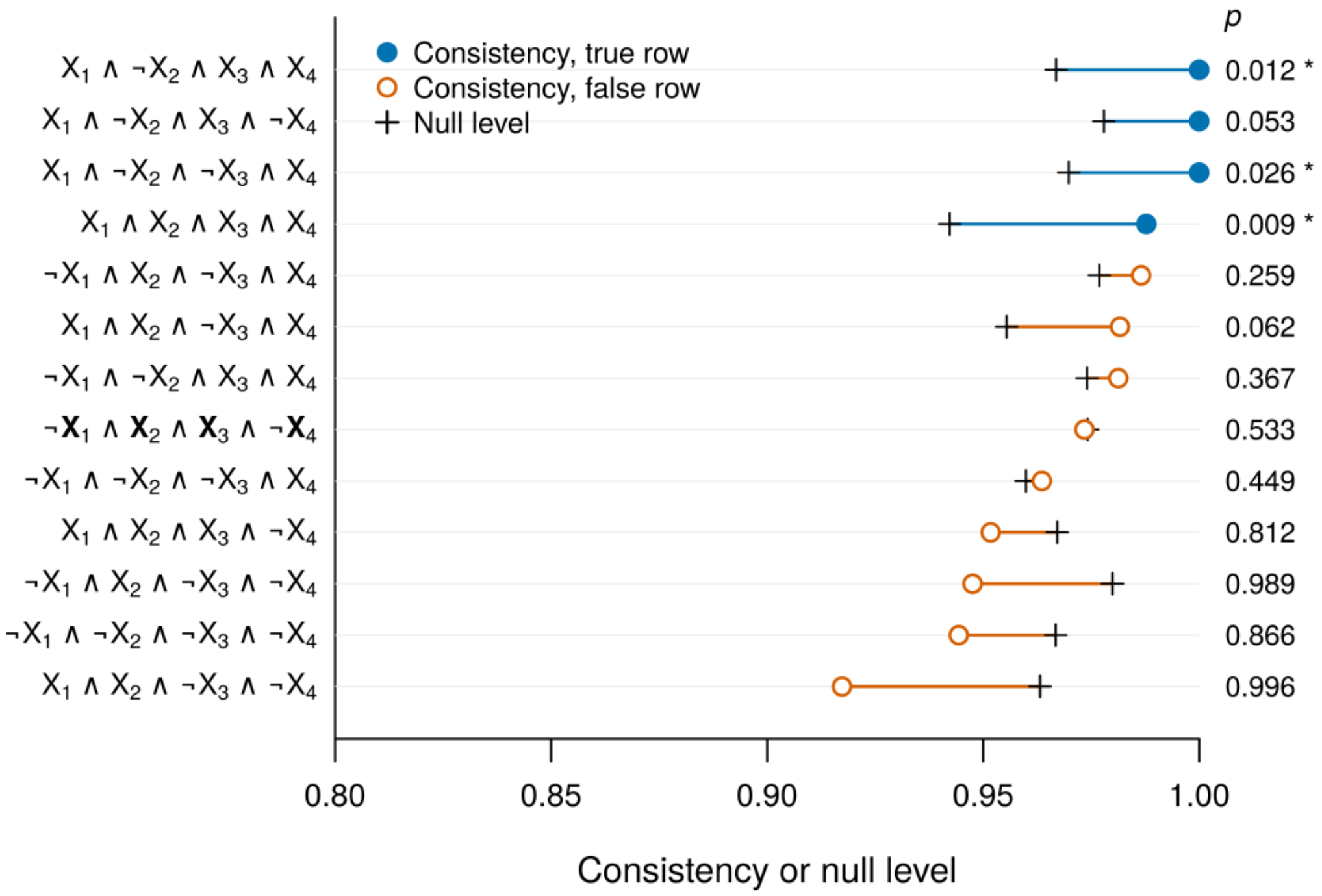

**Figure 1**

*Consistency and Null Level of the 13 Observed Truth Table Rows in the Worked Example ($N = 30$)*

*Note.* Data of Sections 1.1 and 8.2 (fuzzy process, saturation level 8, true structure $(X_1 \wedge \neg X_2) \vee (X_2 \wedge X_3 \wedge X_4)$). Filled circles mark rows contained in the true structure, open circles all other rows, and crosses the null level $E_0$ of each row. Every row clears the threshold of 0.80, which lies at the left edge of the axis. p is the uncorrected permutation p from the permutations of Table S19 in the online supplement (9,999 permutations); an asterisk marks the three rows judged sufficient by the two-stage test (Section 8.2). The row in bold face is the row discussed in Section 1.1.

Why does consistency stay high when the outcome is reassigned? Suppose a case has membership 0.05 in the combination and 0.60 in the outcome. All of its small membership in the combination lies inside the outcome. Although each such contribution is small, many of them add up; further, when outcome memberships are high overall, this happens just as readily after reassignment.

The problem is practical. Researchers usually guard against false claims of sufficiency with a consistency threshold, often supplemented by PRI (proportional reduction in inconsistency), a frequency cutoff and robustness checks across thresholds. However, none of these measures tells them whether the threshold can distinguish between related and unrelated configurations in their own data. In 7 of 11 published fuzzy-set analyses that we re-examined, some observed row had a null level above 0.80 (Section 8.3). How well QCA recovers known causal structures has long been debated (Lucas and Szatrowski 2014; Krogslund, Choi, and Poertner 2015; Baumgartner and Thiem 2020), and fuzzy consistency is known to be inflated by the distribution of memberships (Thomann and Maggetti 2020; Rohlfing 2020; Rutten 2026). However, applied researchers still lack a clear answer to whether fuzzy sets can be used.

This study poses a question that analysts can examine in their own data: How high does consistency become when configuration and outcome are paired at random? This mean is called the null level of consistency, which equals the share of cases with the outcome in crisp sets (De Souter and Baumgartner 2025; Glaesser 2026). In fuzzy sets, the null level depends on the membership distributions of both configuration and outcome, and this study shows how to compute it exactly for each truth table row. When the null level is close to or above the threshold, clearing the threshold is limited evidence of a relation between the configuration and outcome.

## 1.2 What This Study Shows and What It Does Not

This study makes three contributions to the existing literature: First, it gives exact formulas for the null level and standard deviation of consistency under reassignment, both of which are computable from the observed data prior to the coding of any row (Section 3). This baseline is the study’s main contribution, and the decision rules evaluated in this paper are ways of using it.

Second, using one simulation program, it shows in which data the fixed threshold fails and evaluates alternative decision rules for both row coding and minimized solutions (Sections 4–7). The designs include data without causal structure and small samples of 20 to 80 cases that are common in applied work. A permutation test, which compares consistency with its distribution under reassignment, is a natural replacement for the threshold. However, testing rows one at a time admits at least one row in 36–44 percent of data sets with four conditions even when the outcome is unrelated to every condition. Therefore, the study proposes and evaluates a two-stage procedure, which applies the logic of protected multiple comparisons to truth tables: It judges rows one by one only after the truth table as a whole shows a row associated with the outcome beyond chance. It kept that share near 5 percent and worked in 345 of the 894 design cells, against 26 for the fixed threshold (Section 6.1). Third, it transforms the results into a diagnostic procedure for applied researchers and applies it to published data (Section 8).

This study does not show three things. Its results do not support abandoning fuzzy sets: In the designs examined, the failure was mainly in the practice of comparing consistency with a constant (Section 5.4). None of the examined rules establishes sufficiency, because a permutation test detects association (Section 7). Nor does it evaluate published studies: judging how well a rule recovers causal structure requires data whose true structure is known, so Section 8.3 shows only what the procedure reports in real data.

## 2. Previous Debates

### 2.1 Consistency and the Distribution of Memberships

Scholars have repeatedly pointed out that the distribution of set memberships can increase consistency. Thomann and Maggetti (2020) observe that sufficiency consistency is inflated when membership in the configuration is skewed toward zero and that condition-oriented applications rarely take this into account. For coincidence analysis, Swiatczak and Baumgartner (2025) found that imbalanced distributions impair causal structures’ recovery when they occur together with fragmented or noisy data. Braumoeller (2017) showed that conjunction shrinks memberships, so that in random data a growing share of cases lies above the diagonal as conditions are added. He proposed the p_I test of this aggregation bias. Rohlfing (2020) found that, for 167 of 267 rows from 10 published studies, consistency was higher on fuzzy sets than after dichotomization, and cases below the crossover in the configuration, which do not enter crisp consistency, raise fuzzy consistency whenever their membership in the outcome is at least as large. Rutten (2026) argues that such cases say nothing about a claim of sufficiency, yet they raise fuzzy consistency.

For crisp sets, the level that consistency reaches by chance is known. De Souter and Baumgartner (2025) indicate that consistency equals outcome prevalence when configuration and outcome are unrelated and that their adjusted measures, which equal one half under independence, do not directly carry over to fuzzy sets. Glaesser (2026) considers prevalence the lowest consistency threshold that can reasonably be used, and De Souter (2024) recommends using a threshold slightly above prevalence when prevalence is high.

Each of the proposed remedies leaves part of the problem open (Table 1). New consistency measures (Haesebrouck 2015; Veri 2019; De Souter 2024) change the index but are still compared with a fixed cutoff. Although the prevalence-adjusted consistency proposed by De Souter and Baumgartner (2025) takes a constant value under independence in crisp sets, its authors regard the correction it needs for fuzzy sets, which we use as implemented in the R package cna 4.1.0, as not yet settled. Dichotomization (Rohlfing 2020) discards graded information and leaves prevalence as the baseline, and PRI, the safeguard most used in practice, does not compare consistency with chance (Section 8.3). In this study, consistency is retained as it is and its baseline is supplied for fuzzy sets, extending the crisp-set practice of comparing consistency with prevalence.

**Table 1**
*Approaches to Evaluating Sufficiency Consistency and Their Reference Criteria*

| Approach | Sources | Reference criterion | Use with fuzzy sets | Decision procedure |
| --- | --- | --- | --- | --- |
| Fixed threshold | Greckhamer et al. 2018 | A constant (e.g., 0.80) | Yes | Threshold |
| Alternative consistency measures | Haesebrouck 2015; Veri 2019; De Souter 2024 | A constant cutoff on the new measure | Yes | Fixed cutoff |
| Prevalence-adjusted consistency | De Souter and Baumgartner 2025 | A value that is constant under independence in crisp sets | Correction regarded by its authors as not yet settled | Fixed cutoff |
| Prevalence as the lowest threshold | De Souter 2024; Glaesser 2026 | Outcome prevalence | Argued for crisp sets | Guide for choosing the threshold |
| p_I test | Braumoeller 2017 | A reference that depends only on the number of conditions | Yes | Test |

| Approach | Sources | Reference criterion | Use with fuzzy sets | Decision procedure |
| --- | --- | --- | --- | --- |
| Dichotomization | Rohlfing 2020 | Outcome prevalence (implicitly) | Graded information is discarded | Crisp-set threshold |
| Reading the evidence differently | Rutten 2026 | None | Addressed | None |
| PRI | Greckhamer et al. 2018 | Consistency with the negated outcome, not chance | Yes | Used with a threshold |
| Permutation test of a configuration | Braumoeller 2015 | Distribution under permutation of the outcome, with no association as the null hypothesis | Yes | Test for each configuration, with correction for multiple testing |
| Permutation-based power analysis | Rohlfing 2018 | A null hypothesis set at the consistency threshold | Yes | Power analysis of consistency tests |
| Bootstrap robustness assessment | Gibson and Vann 2025 | Results from random data with the same distributions | Examined with crisp sets | Assessment of the whole analysis and choice of thresholds |
| The current study’s approach | Sections 3, 4.4, and 8 | Configuration-specific permutation distribution, with exact mean and standard deviation | Yes | Data-dependent choice of permutation procedure (Section 8.1) |

*Note*. The table summarizes Sections 2.1 and 2.2. It describes each approach’s reference criterion, not how well an approach performs. Sections 5–7 empirically compare selected row-coding rules.

## 2.2 Permutation Testing

Braumoeller (2015) proposed comparing a configuration’s consistency with its distribution under the permutation of outcome, leaving memberships in the configuration unchanged and destroying only their relation to the outcome, and noted that testing many configurations at once requires a correction for multiple testing. Rohlfing (2018) added a permutation-based power analysis with a null hypothesis defined by the consistency threshold rather than, as here, by the absence of any relation, and found that about half of the 63 published truth table analyses fell short of conventional power. Gibson and Vann (2025) drew repeated random samples of crisp-set data and found that conventional thresholds protect against spurious solutions only to a degree that depends on the data’s properties; accordingly, they proposed a bootstrap assessment to identify the thresholds that suit the data at hand. Other inferential tools for set relations include goodness-of-fit tests for fuzzy-set analysis (Eliason and Stryker 2009) and a two-sample test for ambivalent subset relations (Veri 2024).

This study evaluates the row-wise test where its behavior had not been examined: saturated outcomes, several conditions, large samples, and data without any causal structure, the last of which clarifies that concern with multiplicity is not a minor refinement (Section 6.2). Because the mean and standard deviation of the permutation distribution can be computed exactly from the observed data, analysts can assess, before running any test, whether a fixed threshold warrants particular caution in the data at hand.

Results bear on two other debates, as well. The robustness protocol of Oana and Schneider (2024) examines whether the same solution is obtained when the threshold or the calibration is varied. However, varying the threshold alone cannot reveal a solution that is wrong in the same way at every threshold (Section 5.3). Moreover, benchmarks for the number of cases per condition (Marx and Dușa 2011) have been criticized for encouraging the omission of relevant conditions (Thiem and Mkrtchyan 2024; Glaesser 2025). Accordingly, our results point to the number of cases per observed row (Section 7.2).

# 3. Null Level of Consistency

## 3.1 Definition

Each formula below is followed by a verbal explanation, and readers less familiar with the relevant mathematics can follow the argument from these explanations alone. For $n \geq 2$ cases, let $C_1, \ldots, C_n$ be the memberships in a configuration (a truth table row or any conjunction of conditions), with $\Sigma_i C_i > 0$ and mean $\bar{C}$, and let $Y_1, \ldots, Y_n$ be the memberships in the outcome. Then, consistency (Ragin 2006) is calculated as follows:

$$\text{Consistency} = \frac{\sum_i \min(C_i, Y_i)}{\sum_i C_i}.$$

The baseline of consistency is its expected value when outcome is unrelated to configuration. As in the test performed by Braumoeller (2015), memberships in the configuration are kept fixed and outcome values are randomly reassigned to cases. Reassignment preserves the distribution of memberships in the configuration and in the outcome and, therefore, the denominator of consistency; it destroys only their pairing.

## 3.2 Exact Mean under Reassignment

Under a uniformly random permutation, each outcome value $Y_j$ is assigned to each case with probability $1/n$. As the denominator does not change, the mean consistency for all permutations is

$$E_0 = \frac{1}{n^2 \bar{C}} \sum_{i=1}^{n} \sum_{j=1}^{n} \min(C_i, Y_j).$$

In other words, $E_0$ is the consistency when every case’s membership in the configuration is matched against every case’s membership in the outcome in all combinations. No approximation is involved: The formula equals the mean over all $n!$ permutations exactly, and it can be computed for every row before any row is coded at a cost of order $n \log n$ per row.

The formula also shows why the null level can be high. Each term $\min(C_i, Y_j)$ takes its largest possible value, $C_i$, whenever $Y_j$ is at least $C_i$. If outcome values are usually at least as large as memberships in the configuration, almost every pairing, related or not, fully contributes to the numerator and $E_0$ approaches 1. Two features of the data make this likely: One is outcome memberships that are high overall, which we call outcome saturation. The other is low memberships in the configuration, which arise whenever conditions are conjoined, because membership in a conjunction is the minimum of the memberships in its conditions (the aggregation bias analyzed by Braumoeller 2017).

Accordingly, saturation and conjunction are two sources that tend to raise the same baseline. Neither feature indicates whether the configuration is related to the outcome.

### 3.3 Consistency Spread under Reassignment

The spread of consistency under reassignment can also be obtained exactly. Write $a_{ij} = \min(C_i, Y_j)$, with row means $a_{i\cdot}$, column means $a_{\cdot j}$ and grand mean $a_{\cdot\cdot}$. According to Hoeffding’s (1951) exact variance formula for permutation sums, the variance of $\Sigma_i \, a_{i\pi(i)}$ under a uniformly random permutation $\pi$ is

$$\frac{1}{n-1}\sum_i \sum_j \left(a_{ij} - a_{i\cdot} - a_{\cdot j} + a_{\cdot\cdot}\right)^2,$$

and the standard deviation of consistency under reassignment is its square root divided by $\Sigma_i C_i$.

This standard deviation describes how far consistency can move away from its null level by chance alone. As it differs from row to row, the same distance between consistency and null level can be large relative to chance for one row and small for another. Dividing the distance by the standard deviation places rows on a common scale, and our max-T procedure uses this standardized statistic to compare rows with different null variances. If the standard deviation is 0, consistency does not vary under reassignment, and the row is left out of the max-T comparison (Section S6.16 in the online supplement). Section S6.16 in the online supplement clarifies how to compute it at the same cost and checks both formulas against random permutations.

### 3.4 Two Special Cases

Crisp configurations: If memberships in the configuration are only 0 or 1, a case outside the configuration contributes nothing; further, for a case inside the configuration, $\min(1, Y_j) = Y_j$. Averaging over the outcome values, $E_0$ equals the mean outcome membership $\bar{Y}$; if the outcome too is crisp, this is the share of cases with the outcome. Hence, the fuzzy null level extends to fuzzy sets the crisp-set practice of comparing consistency with outcome prevalence (De Souter and Baumgartner 2025; Glaesser 2026).

Independent, uniformly distributed memberships: If condition and outcome memberships are mutually independent and each is uniformly distributed on $[0, 1]$, $E_0$ for a conjunction of $k$ conditions tends to $(k+1)/(k+2)$ as $n$ grows: 0.667 for one condition, 0.800 for three conditions, and 0.833 for four. Although the outcome mean is then only 0.5, a conjunction of three conditions unrelated to the outcome reaches the conventional threshold of 0.80, on average. Figure S3 in the online supplement shows that the null level rises both with the number of conditions in the conjunction and with the outcome mean.

### 3.5 Chance-Adjusted Consistency as an Effect Size

For $E_0 < 1$, consistency can be expressed as the share of the distance from the chance value to one covered by a configuration: $\text{adj} = (\text{Consistency} - E_0)/(1 - E_0)$. It is 0 when observed consistency equals its null level, negative when it falls below the null level, and 1 under perfect consistency; finally, it is undefined when $E_0 = 1$. We recommend reporting it beside consistency as a descriptive measure of effect size and not using it as a new fixed cutoff for coding rows because the denominator becomes small and small chance fluctuations are highly magnified when $E_0$ is close to 1 (Section 7.3).

### 3.6 Rise in Null Level with Outcome Saturation

Figure 2 shows how null level and consistency change with outcome saturation for the baseline design in Section 4 (Table S1 in the online supplement gives the values). Under the binary data-generating process, the mean null level of the 16 truth table rows is 0.475 at an outcome mean of 0.17, 0.825 at 0.50 and 0.978 at 0.71. Under the fuzzy process it starts at 0.743 and passes 0.80 at an outcome mean of about 0.40.

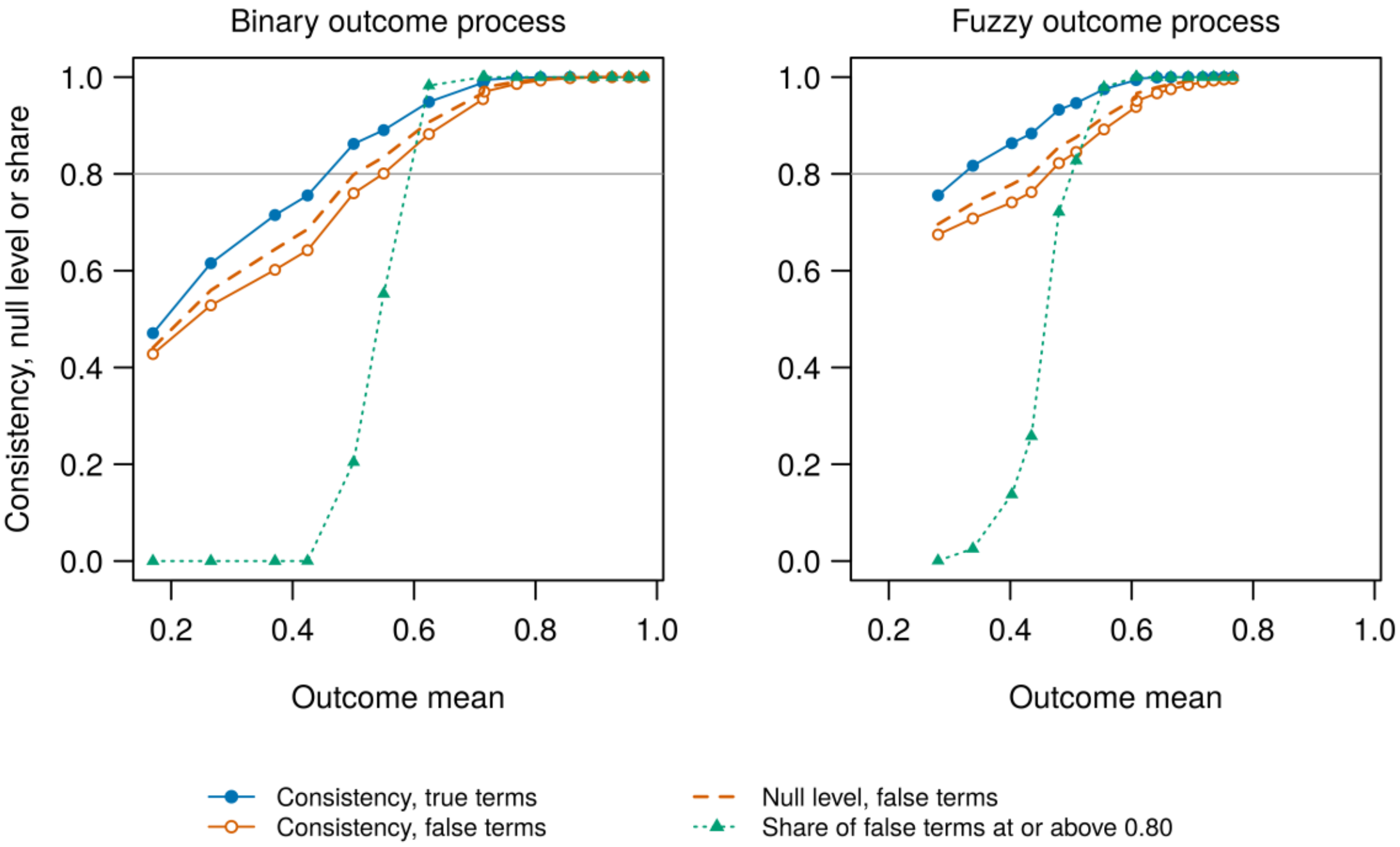

**Figure 2**

*Null Level and Consistency by Level of Outcome Saturation (Baseline Design, $N = 200$, 1,000 Data Sets per Level)*

*Note.* Outcome mean is the mean outcome membership. Solid lines indicate the mean consistency of the true conjunctive terms (filled circles) and false conjunctive terms (open circles) of Section 4.3, the dashed line shows the mean null level of the false terms, and the dotted line with triangles shows the share of false terms whose consistency is 0.80 or more. The horizontal line marks the value 0.80. Table S1 in the online supplement gives the values at all 16 levels, including the null level of the true terms and the mean null level of the 16 truth table rows.

Two features of these values stand out. First, the null level of false terms is only slightly lower than that of true terms (0.799 vs. 0.807 at a binary outcome mean of 0.50). The null level alone does not distinguish true from false configurations. Second, the consistency of false terms follows just below their null level and at high levels of saturation the gap between the consistency of true and false terms narrows. A fixed threshold compares consistency with a constant; however, the quantity that moves together with consistency is the null level. Therefore, a high null level is a warning that the threshold cannot be trusted; however, a low null level does not by itself guarantee that the threshold can be trusted (Section 5.1).

# 4. Simulation Design

## 4.1 Evaluation Program and Standards

All results came from one R program that generated data, computed every measure and decision rule, ran the 21 experiments (E01 to E20 and E10T) listed in Table S2 in the online supplement, and built every table and figure reporting simulation results; its seeding and agreement with the QCA package are documented in Section S1 in the online supplement. Hereafter, experiments are referred to by these codes; Table S2 lists the factors varied in each. Following earlier debates on QCA evaluation by simulation (Rohlfing 2015, 2016; Baumgartner and Thiem 2020; Arel-Bundock 2022), thresholds were examined from 0.70 to 0.95, a range that includes those common in practice; data with a known causal structure were used; and parsimonious solutions were evaluated for correctness and completeness, using both the mean and the best solution where several fit equally well (model ambiguity).

## 4.2 Data

In the baseline design, four conditions were drawn independently from Beta(2, 2), and the sample size is $N = 200$. The causal structure is $(X_1 \land \neg X_2) \lor (X_2 \land X_3 \land X_4)$. Whether a case satisfies this structure is evaluated at the crossover of 0.5, and the outcome membership is drawn from a mixture of two Beta distributions, which is shifted toward one over 16 levels to produce outcome saturation. Under the binary data-generating process, this draw is the outcome membership; under the fuzzy process, it is blended, with weight 0.4, with the degree to which the case satisfies the structure. Therefore, binary refers to a causal structure that is either present or absent, the outcome being fuzzy under both processes. The other experiments varied one or two factors at a time and answered four questions: Where does the fixed threshold fail (E05, E06, E08, E15, and E18: calibration sharpness, N, the threshold, calibration from raw data, and the number of causal conditions)? How do the decision rules compare (E01 to E09, 894 design cells with three further structures, irrelevant, correlated or skewed conditions and measurement error; E10 and E10T for solutions)? What happens when there is nothing to find (E13, whose outcome has the distribution of each saturation level but comes from a separate draw of the conditions)? Where do tests of association reach their limits (E12, frequency cutoffs with N up to 2,000 and up to eight conditions; E14, 1,500 designs with every factor drawn at random; E20, memberships clustered near 0.5; E16, E17, and E19, samples of 15 to 80 cases)?

### 4.3 Two Error Types

A truth table row is observed if at least one case has membership higher than 0.5 in it, and it is true if it satisfies a path of the true causal structure. To examine consistency without the truth table, the 80 conjunctions (conjunctive terms) of one to four conditions were examined. The share of false terms, those contradicting every path, whose consistency reaches the threshold is the false admission rate. Appendix A defines the terms used in this study.

Row coding involves two error types: The first is a statistical false positive: judging a row to be sufficient when the outcome is unrelated to it. We measure it in data without causal structure (E13), where the share of data sets in which at least one row is judged sufficient (familywise error) is the error rate itself. The second is the error affecting causal inference: judging a row to be sufficient when it satisfies no path of the true structure. We measure it by the causal false discovery rate (causal FDR), the share of false rows among the rows judged sufficient, averaged over the data sets in which at least one row is judged sufficient. This takes the form of positive FDR (Storey 2002); it is never smaller than the FDR proposed by Benjamini and Hochberg (1995), which counts data sets without any judgment as zero; the positive FDR is therefore the more stringent of the two. Furthermore, recall, the share of observed true rows judged sufficient, was measured.

The two errors coincide when false rows are truly unrelated to the outcome. They diverge when a false row partly overlaps a true path under fuzzy memberships or when conditions are correlated. Then, the false row is genuinely associated with the outcome without being sufficient for it, and a test of association cannot, by construction, prevent this error.

A rule works in a design cell if its causal FDR is at most 0.05 and recall is at least 0.80, and the range of cells in which it works is its window. The rules’ ranking hardly depends on this criterion (Table S3 in the online supplement), and each share in a cell is computed from 100 to 1,000 data sets. For solutions, each rule’s coding was minimized to the parsimonious solution (eQMC algorithm; Thiem and Dușa 2013) and we recorded whether it was a tautology, whether it was correct in the sense of Baumgartner and Thiem (2020) (i.e., it covered no false corner), and whether it recovered exactly the true corners.

### 4.4 Decision Rules Examined

We compare the fixed threshold, alone and combined with PRI (Greckhamer et al. 2018) or a frequency cutoff; five recently proposed measures, at the thresholds their authors used or, where none was fixed, at the conventional 0.80 (Haesebrouck 2015; Braumoeller 2017; Veri 2019; De Souter 2024; De Souter and Baumgartner 2025); the consistency gap common in applied work, which places the cut where consistency drops the most (E16 to E19 only); chance-adjusted consistency with cutoffs from −0.10 to 0.50; and the row-wise permutation test (Braumoeller 2015), uncorrected and with Benjamini–Hochberg (BH), Holm or maximum-statistic (max-T) adjustment (Benjamini and Hochberg 1995; Holm 1979; Westfall and Young 1993; Dudoit, Shaffer, and Boldrick 2003). Table S4 in the online supplement describes every rule.

In its first stage, the two-stage permutation test proposed by this study applies a step-down max-T test to all observed rows; this test’s permutation form accounts for the dependence among rows (Westfall and Young 1993; Meinshausen, Maathuis, and Bühlmann 2011). When the outcome is unrelated to every row, this test controls the probability of admitting any row at the nominal 5 percent level irrespective of the number of rows examined. If it does not reject any row, no row is judged sufficient; otherwise, the second stage judges sufficient every row whose uncorrected permutation p is below 0.05. Because a row’s step-down max-T p is never smaller than its uncorrected p, the two-stage rule admits at least one row exactly when the max-T test does; hence, its error in data without structure is the same; once the first stage opens, it finds as many true rows as the uncorrected test. This is the logic behind Fisher’s protected least significant difference procedure.

Therefore, the errors considered in this study can be categorized into three layers:

1. Admitting at least one row when every row is unrelated to the outcome (the complete null). Through its first stage, the two-stage procedure controls this error at the nominal 5 percent level (weak control of the familywise error), assuming cases’ exchangeability.

2. Admitting unrelated rows when related and unrelated rows are mixed (a partial null). Once the first stage opens, the procedure becomes the uncorrected test. Hence, the control of this error is not guaranteed; strong control of the familywise error, or control of the statistical FDR, requires a correction such as BH or max-T, subject to their assumptions (Sections 7.1 and 7.3).

3. Admitting a row that is associated with the outcome but causally false. No multiple-testing correction prevents it (Section 7).

## 5. Failure of the Fixed Threshold

### 5.1 Steep Increase in False Admissions near the Null Level

In Figure 2, dotted lines indicate the abrupt failure of the threshold of 0.80: over a range of outcome means that is common in applied work, the share of false conjunctive terms admitted by it increased from nearly zero at 0.42 to 0.98 at 0.62 under the binary process and from 0.14 at 0.40 to 0.98 at 0.55 under the fuzzy process.

The first saturation level at which the false admission rate reaches 0.10 is called the onset of failure. In this study’s simulations, the onset occurred near the point at which the mean null level reached the threshold. At the onset, mean null levels were 0.825 and 0.813 under the binary and fuzzy processes, respectively, and between 0.81 and 0.86 across the four causal structures. When memberships were calibrated from raw data (E15), the null level at the onset was between 0.81 and 0.87 in all 16 settings examined, and in none of them did the warning given when the mean null level reached 0.80 come late (Table S5 in the online supplement). Structures with five or six causal conditions (E18) showed the same pattern (Table S6 in the online supplement), as well.

This coincidence is an observed regularity, not a boundary derived from the formulas of Section 3. Whether a false row clears the threshold depends on how much consistency varies around its null level and on how far the outcome is associated with the row. Indeed, in data where condition memberships are skewed toward zero, false admissions begin earlier (Section 7.4). Accordingly, the null level should be considered a warning, rather than a boundary.

## 5.2 More Cases or a Stricter Threshold Does Not Solve the Problem

In E06 designs, increasing N from 30 to 1,000 did not shift the onset. Above the onset, larger samples increased false admissions (0.91 with 30 cases and 0.9997 with 1,000 at a binary outcome mean of 0.62) because the random variation that occasionally kept false terms below the threshold disappeared.

A stricter threshold delays the onset by a few saturation levels but does not remove it. At a binary outcome mean of 0.62, the false admission rate was still 0.34 at a threshold of 0.90; at 0.72, the rate was 0.86 even at 0.95, and true rows became less likely to be admitted (Table S7 in the online supplement).

In these designs, longer conjunctions tended to have higher null levels and to fail earlier. At a binary outcome mean of 0.50, false terms of two, three, and four conditions had null levels of 0.75, 0.80, and 0.83 and false admission rates of 0.000, 0.055, and 0.515, respectively. Truth table rows conjoin all the conditions and, thereby, reach the threshold first. Neither PRI nor a frequency cutoff prevented this failure in the designs examined by the study. Increasing only the outcomes of the cases outside the true paths was enough to produce it (E04; Section S6.4 in the online supplement).

## 5.3 A Robust Tautology

When enough false rows are judged sufficient, minimization eliminates every condition and the solution becomes a tautology. Under a fixed threshold, the parsimonious solution was a tautology in 8 percent of data sets at a binary outcome mean of 0.50 and in all of them from 0.63 onward, and under the fuzzy process in 98 percent or more from 0.48 onward.

Once the binary outcome mean reached 0.63, or the fuzzy outcome mean reached 0.55, the share of tautologies was 1.00 at every threshold from 0.70 to 0.85, and no correct solution was obtained at any threshold in that range (Table S8 in the online supplement). These tautologies are incorrect yet invariant across the thresholds examined; hence, a sensitivity analysis with variation in only the threshold, one component of the robustness protocol of Oana and Schneider (2024), would not reveal the error.

A stricter threshold helps only at low saturation: At a binary outcome mean of 0.50, solutions were correct in 86 percent of data sets at 0.85 and 97 percent at 0.90; however, all were tautologies at 0.70. The threshold that works depends on the data’s saturation, which is revealed by the null level. Permutation rules, which do not use a fixed consistency threshold, returned no tautology in any cell, and the solutions of the two-stage test were correct in 73 to 100 percent of the data sets that yielded a solution (Table S8 in the online supplement).

## 5.4 Comparison of Fuzzy and Crisp Calibrations

Our results agree, with one qualification, with Rohlfing (2020) and Rutten (2026), who located the problem in fuzzy consistency itself. In E05, memberships were sharpened step by step from the values as generated to crisp sets without changing the causal structure or the side of the crossover on which any case lay (Table S9 in the online supplement). Whereas the fixed threshold worked at no level of saturation with the generated memberships, it worked over outcome means of 0.35 to 0.59 under the binary process and 0.36 to 0.64 under the fuzzy process with crisp sets. The cases and their sides of the crossover remain the same throughout; hence, what closes the window is the graded part of the memberships, whose contribution to consistency is measured by the null level.

However, once the decision rule is changed, crisp sets are no longer clearly favored. Under the permutation test, fuzzy calibration worked at 11 of the 16 saturation levels and crisp calibration at 8 when the causal structure held to some degree (the fuzzy process). When the structure is either present or absent (the binary process), the reverse held (3 levels against 5), because the fine detail of fuzzy memberships was noise for the test. Researchers who consider the causal structure a matter of degree have reason to keep fuzzy sets and change the decision rule, whereas those who regard it as present or absent have reason to consider crisp sets as well and to report both (Rohlfing 2020). Although crisp sets do not remove the problem of outcome prevalence, which in crisp sets is itself the null level, they make this danger visible without computation.

# 6. Comparison of Decision Rules

## 6.1 Where Each Rule Works across Experiments

Permutation-based rules worked in far more design cells than fixed-threshold rules and the published alternative consistency measures. Among the 894 design cells of E01 to E09, Table 2 counts the cells in which each rule works. The conventional fixed threshold, with or without PRI, and the published alternative consistency measures (prevalence-adjusted and contrapositive consistency and the measures proposed by Veri (2019) and Haesebrouck (2015)) performed poorly at the examined cutoffs, working in at most 48 cells, many of them with sharpened or crisp calibration (E05). They pass from admitting nothing to admitting every row within a narrow range of outcome means (Table S10 in the online supplement); hence, the alternative measures examined in this study did not overcome the limitations of fixed-threshold coding.

**Table 2**

*Number of Design Cells in which Each Rule Works (Causal FDR $\leq 0.05$ and Recall $\geq 0.80$), by Experiment*

| Rule | E01 (32) | E02 (128) | E03 (64) | E04 (124) | E05 (160) | E06 (72) | E07 (80) | E08 (192) | E09 (42) | Total (894) |
|---|---|---|---|---|---|---|---|---|---|---|
| Permutation | 14 | 49 | 9 | 59 | 77 | 30 | 24 | 84 | 15 | 361 |
| Permutation, two-stage | 14 | 48 | 7 | 52 | 75 | 29 | 23 | 82 | 15 | 345 |
| adj $\geq 0.10$ | 7 | 37 | 3 | 47 | 54 | 23 | 14 | 42 | 3 | 230 |
| Permutation, BH | 10 | 41 | 4 | 0 | 59 | 23 | 16 | 54 | 14 | 221 |
| Permutation, step-down max-T | 8 | 31 | 4 | 0 | 50 | 23 | 13 | 48 | 9 | 186 |
| p_I, observed reference | 4 | 13 | 2 | 0 | 27 | 8 | 5 | 24 | 12 | 95 |

| Rule | E01 (32) | E02 (128) | E03 (64) | E04 (124) | E05 (160) | E06 (72) | E07 (80) | E08 (192) | E09 (42) | Total (894) |
|---|---|---|---|---|---|---|---|---|---|---|
| Fixed + PRI ≥ 0.70 | 2 | 6 | 0 | 4 | 25 | 0 | 2 | 9 | 0 | 48 |
| Prevalence-adjusted | 0 | 2 | 0 | 2 | 39 | 1 | 0 | 3 | 0 | 47 |
| Haesebrouck | 1 | 3 | 0 | 0 | 23 | 2 | 2 | 2 | 0 | 33 |
| Fixed 0.80 | 0 | 2 | 0 | 0 | 23 | 0 | 0 | 1 | 0 | 26 |
| Contrapositive | 0 | 2 | 0 | 0 | 23 | 0 | 0 | 1 | 0 | 26 |
| Modified (Veri) | 0 | 0 | 0 | 0 | 24 | 0 | 0 | 0 | 0 | 24 |

*Note.* BH = Benjamini–Hochberg correction; PRI = proportional reduction in inconsistency. E01 to E09 are the experiments listed in Table S2 in the online supplement. Parenthetical values denote the number of cells per experiment. Selected rules: Table S11 in the online supplement reports the results for all rules. In E03, permutation rules are not computed for 12 conditions; hence, at most 48 of the 64 cells can enter.

Each of the other rules had a different weakness. The p_I test with a reference based on the observed distribution keeps the causal FDR low but finds few true rows. Although chance-adjusted consistency with a cutoff of 0.10 worked in 230 cells and finds almost every true row, its causal FDR increases with saturation as the denominator $1 - E_0$ decreases, to 0.20 at a binary outcome mean of 0.72.

The permutation rules kept the causal FDR at or below 0.015 at every saturation level of the baseline design. The uncorrected test worked in 361 cells and the two-stage test in 345. The corrected tests worked in fewer cells not because they admitted more false rows but because they found fewer true rows: The share of cells with a causal FDR of 0.05 or less was 0.84 to 1.00 across experiments for the corrected tests, against 0.67 to 0.96 for the uncorrected test. Correction buys protection against error at the cost of finding true rows, in line with Rohlfing’s (2018) power analysis. These results did not depend on the number of permutations (Section S6.17 in the online supplement).

## 6.2 Data without Structure

In the data without causal structure, testing rows one at a time admitted at least one row in a large share of data sets, whereas the two-stage test kept this share near the nominal 5 percent. The window (Section 4.3) measures the ability to find true rows without admitting false ones; however, it does not clarify a rule’s behavior when there is nothing to find, which is examined by E13. The uncorrected permutation test behaved as designed in every row: No single row was judged sufficient in more than 5.2 percent of data sets. However, across the truth table, small probabilities accumulated. Averaged over saturation levels up to 9, at least one row was judged sufficient in 36–44 percent of data sets with four conditions and in 45–86 percent with eight. Under the fixed threshold, the share was 56–100 percent. The share was at most 1 percent with BH correction and 3.5–4.9 percent with the step-down max-T test and, hence, the two-stage test (Table S12 in the online supplement). At the highest saturation levels, no permutation rule admitted any row in these simulations.

This is the reason for the two-stage procedure: Under the complete null, it held false admissions near the nominal level while working in nearly as many design cells as the uncorrected test (345 against 361). Its guarantee is limited to the complete null. Section 7 further discusses partial nulls and causally false rows.

### 6.3 Minimized Solutions

At the level of minimized solutions, permutation rules avoided the tautologies that fixed thresholds produced as saturation increased, and the resulting solutions were generally correct. Table 3 shows the solutions resulting from the minimization of each rule’s coding. Under a fixed threshold, correctness fell to 0.04 at the outcome means of 0.50 (binary process) and 0.40 (fuzzy process) and reached 0 at higher saturation levels. Under chance-adjusted consistency with a cutoff of 0.10, correctness fell with saturation to 0.16 and 0.42 under the binary and fuzzy processes, respectively, because false configurations entered the solution along with the true conditions.

**Table 3**

*Parsimonious Solutions (E10, 200 Data Sets per Cell)*

| Panel A. Fixed threshold and chance-adjusted consistency | | | | | | |
| --- | --- | --- | --- | --- | --- | --- |
| DGP | Outcome mean | Fixed: solution | Fixed: tautology | Fixed: correct | adj $\geq$ 0.10: correct | adj $\geq$ 0.10: exact |
| Binary | 0.37 | 0.02 | 0.00 | 1.00 | 0.99 | 0.14 |
| Binary | 0.50 | 1.00 | 0.08 | 0.04 | 0.96 | 0.51 |
| Binary | 0.63 | 1.00 | 1.00 | 0.00 | 0.65 | 0.48 |

Panel A. Fixed threshold and chance-adjusted consistency

| DGP | Outcome mean | Fixed: solution | Fixed: tautology | Fixed: correct | adj ≥ 0.10: correct | adj ≥ 0.10: exact |
|---|---|---|---|---|---|---|
| Binary | 0.72 | 1.00 | 1.00 | 0.00 | 0.16 | 0.12 |
| Fuzzy | 0.40 | 1.00 | 0.01 | 0.04 | 0.76 | 0.69 |
| Fuzzy | 0.48 | 1.00 | 0.98 | 0.00 | 0.69 | 0.69 |
| Fuzzy | 0.56 | 1.00 | 1.00 | 0.00 | 0.43 | 0.43 |
| Fuzzy | 0.61 | 1.00 | 1.00 | 0.00 | 0.42 | 0.42 |

Panel B. Permutation tests

| DGP | Outcome mean | Uncorr.: solution | Uncorr.: correct | Uncorr.: exact | Max-T: solution | Max-T: correct | Max-T: exact |
|---|---|---|---|---|---|---|---|
| binary | 0.37 | 1.00 | 0.98 | 0.22 | 0.97 | 1.00 | 0.03 |
| binary | 0.50 | 1.00 | 1.00 | 0.30 | 0.97 | 1.00 | 0.04 |
| binary | 0.63 | 0.98 | 0.96 | 0.16 | 0.80 | 1.00 | 0.02 |
| binary | 0.72 | 0.96 | 0.94 | 0.03 | 0.51 | 1.00 | 0.00 |
| fuzzy | 0.40 | 1.00 | 0.86 | 0.71 | 1.00 | 0.98 | 0.48 |
| fuzzy | 0.48 | 1.00 | 0.92 | 0.86 | 1.00 | 1.00 | 0.62 |
| fuzzy | 0.56 | 1.00 | 0.92 | 0.89 | 1.00 | 1.00 | 0.70 |
| fuzzy | 0.61 | 1.00 | 0.96 | 0.88 | 1.00 | 1.00 | 0.52 |

*Note.* Solution: share of data sets in which minimization returned a solution (including the tautology). Correct: share of the solutions containing no false corner. Exact: share of all data sets whose solution contains exactly the true corners. Tautology: share of all data sets whose solution is 1. Under adj ≥ 0.10, the share with a solution is at least 0.99 in every row shown. Uncorr.: uncorrected permutation test; Max-T: step-down max-T test.

The permutation test kept correctness at 0.86 to 1.00 and, under the fuzzy process, achieved the highest exact recovery of true corners among the rules shown (0.71–0.89).

The step-down max-T test kept correctness at 0.98–1.00 at the cost of exact recovery. Whenever its first stage opens, the two-stage test gives the same solution as the uncorrected test; its correctness and exact recovery equaled those of the uncorrected test at every level under the fuzzy process and differed by at most 0.03 under the binary process. However, at high saturation under the binary process, it recovers a smaller share of the four true causal conditions (0.48 against 0.91 for the uncorrected test at an outcome mean of 0.72, averaged over all data sets; Section S6.18 in the online supplement), because the first stage often finds nothing there and no solution is reported. Correctness was computed among the data sets that yielded a solution, a share that differed between rules. The correctness of 1.00 for the fixed threshold at a binary outcome mean of 0.37 was based on the mere 2 percent of data sets with a solution and, under the step-down max-T test, this share fell to 0.51 at a binary outcome mean of 0.72. In this case, correctness describes the solutions reported by a test, not how often the test can report one.

## 7. When Association Is Not Sufficiency

A high consistency, an association beyond chance, and causal sufficiency are three different things. Although permutation rules help with the second, guarding against rows unrelated to outcome, they do not guarantee the third, because a row can be associated with the outcome without being causally sufficient (Section 4.3). This section reports the designs in which the two types of errors diverge and clarifies what helped in each. Section 8 turns these results into conditional choices; Table 4 in Section 8.1 summarizes the procedure recommended for each situation.

### 7.1 Many Conditions

In E03 with eight conditions, the two-stage test alone did not keep the causal FDR at or below 0.05, whereas restricting both stages to rows with at least three cases did. Adding conditions unrelated to the outcome increases the number of truth table rows and decreases the number of cases in each row. When four irrelevant conditions were added to four causal ones, approximately 139 of the 256 rows were observed, and the uncorrected test admitted false rows at rates up to 0.27 under the binary process. The two-stage procedure offers limited protection here: Once the first stage rejects the complete null, the second stage tests each row without multiplicity adjustment, leaving both multiplicity and association without sufficiency (e.g., through overlapping fuzzy memberships) as sources of error. With eight conditions, the two-stage test did not keep causal FDR at or below 0.05 in any of the eight cells in which it judged at least one row sufficient (0.57 across all E03 cells with four to eight conditions). Restricting both stages to rows with at least three cases kept the causal FDR at or below 0.05 in all eight cells, and a BH-corrected test over those rows did so in all seven cells in which it judged at least one row sufficient, at the cost of finding fewer true rows.

## 7.2 Cases per Row

In E12, the effect of a frequency cutoff was determined by the number of cases per observed row (N divided by the number of observed rows), rather than N or the number of conditions. With 10 or more cases per row, a cutoff of three changed nothing. With only one to three cases per row, a cutoff lowered causal FDR but left recall near zero: with eight conditions, $N = 200$, and the binary process, causal FDR fell from 0.071 to 0.027, whereas recall decreased from 0.27 to 0.03. In these sparse designs, the examined rules could not reliably distinguish true from false rows. Moreover, cutoffs proportional to N discarded true rows in large samples (Section S6.8 in the online supplement). These results do not support a uniform ratio of cases to conditions, and adding cases or restricting the conditions is a theoretical decision (Thiem and Mkrtchyan 2024; Glaesser 2025).

## 7.3 Issues with Large Samples

In large samples, permutation tests detect weak but genuine associations of causally false rows, whereas in the designs examined the step-down max-T test limited this error. Under the fuzzy process with six or eight conditions, the causal FDR of the uncorrected test and of the two-stage test increased with N. With eight conditions, the causal FDR was about 0.07 at $N = 200$, 0.15 at $N = 1,000$, and 0.20 at $N = 2,000$ (Table S13 in the online supplement). We attribute this increase to overlap: Under fuzzy memberships, false rows partly overlap true paths; accordingly, they are weakly but genuinely associated with the outcome and enough cases make this association detectable. As these data contain structure, the first stage opens and offers little protection.

The step-down max-T test kept the causal FDR at or below 0.044 in every fuzzy cell of E12 at the cost of recall when cases were few (0.05 to 0.45 at $N = 200$ with six or eight conditions against 0.71 to 1.00 at $N = 1,000$ or more). This protection is empirical rather than theoretical, because max-T does not guarantee control of the causal FDR. A lower bound on chance-adjusted consistency combined with the test worked, as well. However, no single lower bound worked across all numbers of conditions (Section S6.9 in the online supplement, which reports four binary cells in which max-T exceeded 0.05).

### 7.4 Skewed and Correlated Conditions

The most damaging cases were conditions correlated with each other and condition memberships skewed toward zero, the latter being the situation on which Thomann and Maggetti (2020) focused particular attention. In E07, with a correlation of 0.6 between conditions, the uncorrected test under the fuzzy process admitted false rows at rates of 0.10–0.19 at saturation levels where it otherwise stayed near 0.01. With conditions drawn from Beta(2, 5) the rate rose to between 0.22 and 0.35, and the causal FDR reached 0.31 even with BH correction. Further, in the skewed designs, false admissions under the fixed threshold began before the mean null level reached 0.80; hence, the warning of Step 1 can come late (Section 5.1).

The stress test (E14) confirmed that this is the hardest case. Among the designs in which a rule admitted at least one row, so that its causal FDR is defined (1,326 of the 1,500 for the fixed threshold, 1,400 for the uncorrected test, and 1,380 each for the two-stage test and step-down max-T test), the shares with a causal FDR of 0.05 or less were 0.15, 0.52, 0.53, and 0.73 for the fixed threshold, uncorrected test, and two-stage and step-down max-T tests, respectively. Classification trees of failing designs split first on condition distribution; with conditions following Beta(2, 5), the shares fell to 0.07 for the two-stage test and 0.24 for the max-T test (Table S14 and Section S4 in the online supplement). Further, the memberships clustered near 0.5 made rows harder to distinguish, though less so (E20; Table S15 in the online supplement).

### 7.5 Few Cases

With few cases, fixed thresholds report structure where there is none, whereas the two-stage test often withholds judgment. Many applied studies analyze about 20 to 80 cases with four to seven conditions, the range of E16, E17, and E19 (Tables S16–S18 in the online supplement). First, in this range, the fixed threshold finds something even when there is nothing to find. In data without causal structure, a threshold of 0.80 judged at least one row to be sufficient in 75–89 percent of data sets under the binary process and in 98–100 percent under the fuzzy process. Placing the threshold at the largest gap in consistency gave 80–100 percent. In data with structure, 41–63 percent of the rows judged sufficient by either rule were false. The corners’ mean null level exceeded 0.80 in every fuzzy design and in every binary design from saturation level 5 onward, which is why the diagnostic of Step 1 (Section 8.1) is particularly important for small-N QCA. For minimized solutions in data without structure (E19), the fixed threshold returned a tautology or some other solution in 68–100 percent of data sets. The addition of PRI $\geq$ 0.70 reduced tautologies; however, nontautological solutions subsequently appeared in 21–64 percent of data sets instead. A tautology alerts the analyst to an error, whereas a plausible-looking solution does not.

Second, the two-stage permutation test holds errors down in this range, as well. However, in many cases, it withholds judgment. In data without structure, it judged at least one row sufficient in 2.6–5.0 percent of data sets (averaged over saturation levels; at most 6.8 percent in a single cell) and reported a solution in 4–5 percent. In data with structure, averaged over saturation levels for each N and number of conditions, the first stage opened in 4–45 percent of data sets under the binary process and 8–93 percent under the fuzzy process, and recall values were 0.02 to 0.27 and 0.04 to 0.77 under binary and fuzzy processes, respectively. In binary designs where the first stage rarely opens, it often included false rows when it did open (causal FDR up to 0.32). Counted by design cell, including the saturation level, only 1 of the 192 cells was inside the window (fuzzy process, four conditions, $N = 80$, saturation level 5).

This is a difficult trade-off for small-N QCA. Fixed thresholds frequently report structure in structureless data, whereas the two-stage test often withholds judgment even when a true structure exists. Our experiments cannot entirely separate limited information from the test’s conservativeness; however, withholding judgment is preferable when the priority is avoiding the reporting of spurious configurations.

## 8. Diagnostic Procedure

### 8.1 Steps of the Procedure

The procedure tells analysts what to check in their own data and what to decide on, before relying on a truth table row coding. It needs only calibrated conditions and outcome. Figure 3 summarizes the six steps.

Step 1. Compute the null level of every observed row. Report the outcome mean, the share of cases with outcome membership above 0.5, the distribution of each condition, and each row’s consistency beside its $E_0$. If the null level of any observed row is close to or above the intended threshold, avoid fixed-threshold coding, because unrelated configurations may readily clear that threshold, and switch the whole truth table, not single rows, to a permutation procedure. A low $E_0$ does not by itself certify the threshold (Section 5.1) either. If condition memberships are concentrated near zero, note that every rule examined admits causally false rows at a high rate (Section 7.4).

Step 2. Count the cases in each observed row. If most rows contain only one to three cases, no rule examined in this study can be expected to distinguish true from false rows. The remedies are to add cases or restrict the conditions on theoretical grounds (Sections 7.2 and 7.5).

Step 3. Choose the permutation procedure from Table 4. In the common case, use the two-stage test discussed in Section 4.4. If its first stage does not reject any row, report that no row associated with the outcome beyond chance was detected. In case there are many conditions, large samples, or skewed or correlated conditions, use the more protective procedure listed in Table 4, and where several situations apply, use the more cautious one. This choice is guided by the features of the data listed in Table 4, not by the null level. The null level serves as a warning against fixed-threshold coding, not as a guarantee that such coding is valid. Where cases form groups, such as several time points of the same country, permute whole groups rather than individual cases, treating the groups as exchangeable (Section 8.3).

**Table 4**
*Choice of Permutation Procedures for Step 3*

| Situation | Procedure | What to watch |
| --- | --- | --- |
| Few conditions (approx. four); enough cases in each row | Two-stage permutation test | Report chance-adjusted consistency as the effect size |
| Many conditions (six or more); a moderate number of cases (approx. 200–500) | Permutation test on rows with at least three cases, with BH correction (or the two-stage test on the same rows) | True rows are easily missed |
| Many cases (approx. 1,000 or more); many conditions and fuzzy calibration | Permutation test with step-down max-T correction | With significance alone, two-stage or uncorrected, weakly associated false rows are admitted |
| Condition memberships concentrated near 0, or strongly correlated conditions | Step-down max-T correction | Causally false rows can remain under every rule; state this as a limitation |

| Situation | Procedure | What to watch |
| --- | --- | --- |
| Few cases (fewer than approx. 80); a few cases per row | Two-stage permutation test | The first stage seldom opens. If it does not open, report that no decision is possible. Do not fall back on the fixed threshold or PRI, which report solutions from noise. |

*Note.* The recommendations are empirical guidelines based on the simulation designs examined, not universally optimal decision rules. Table rows correspond to Sections 6 and 7.1–7.5. The null level (Step 1) warns against fixed-threshold coding but does not establish its validity. In case several rows are applicable, use the more cautious procedure. The most cautious one is step-down max-T, which is not better than the others in every situation, because it finds fewer true rows. BH correction = Benjamini–Hochberg correction.

Step 4. For each row that is judged sufficient, report chance-adjusted consistency beside its consistency and p value, as the effect size, not as a cutoff for coding (Section 3.5). A row admitted by the test shows association beyond chance, not sufficiency: A row whose consistency is still low remains a candidate whose sufficiency must be judged from cases and theory (Section 7).

Step 5. Inspect the solution. A tautological solution, equal to 1 or with all conditions eliminated, should prompt the analyst to examine whether too many rows have been admitted; it was the typical result of a fixed threshold for a saturated outcome and survived changes of the threshold (Section 5.3).

Step 6. Decide whether to proceed. If $E_0$ is high and the selected procedure admits no row, no structure can be confirmed with the available data and decision rule; this does not show that no structure exists (Section 7.5). Do not fall back on the fixed threshold or PRI, which report solutions from noise in such data. Three options remain: Revisit the calibration of the outcome, particularly the placement of its crossover, on theoretical and substantive grounds, rather than to obtain a significant result; analyze the negated outcome; or report that the analysis was uninformative.

The R function nulllevel(), provided with the replication materials, reports Steps 1 to 4 and Step 6 for calibrated data; selects the procedure following Table 4; enables permutation by groups; and, using the QCA package, minimizes the coded truth table (Section S1 in the online supplement).

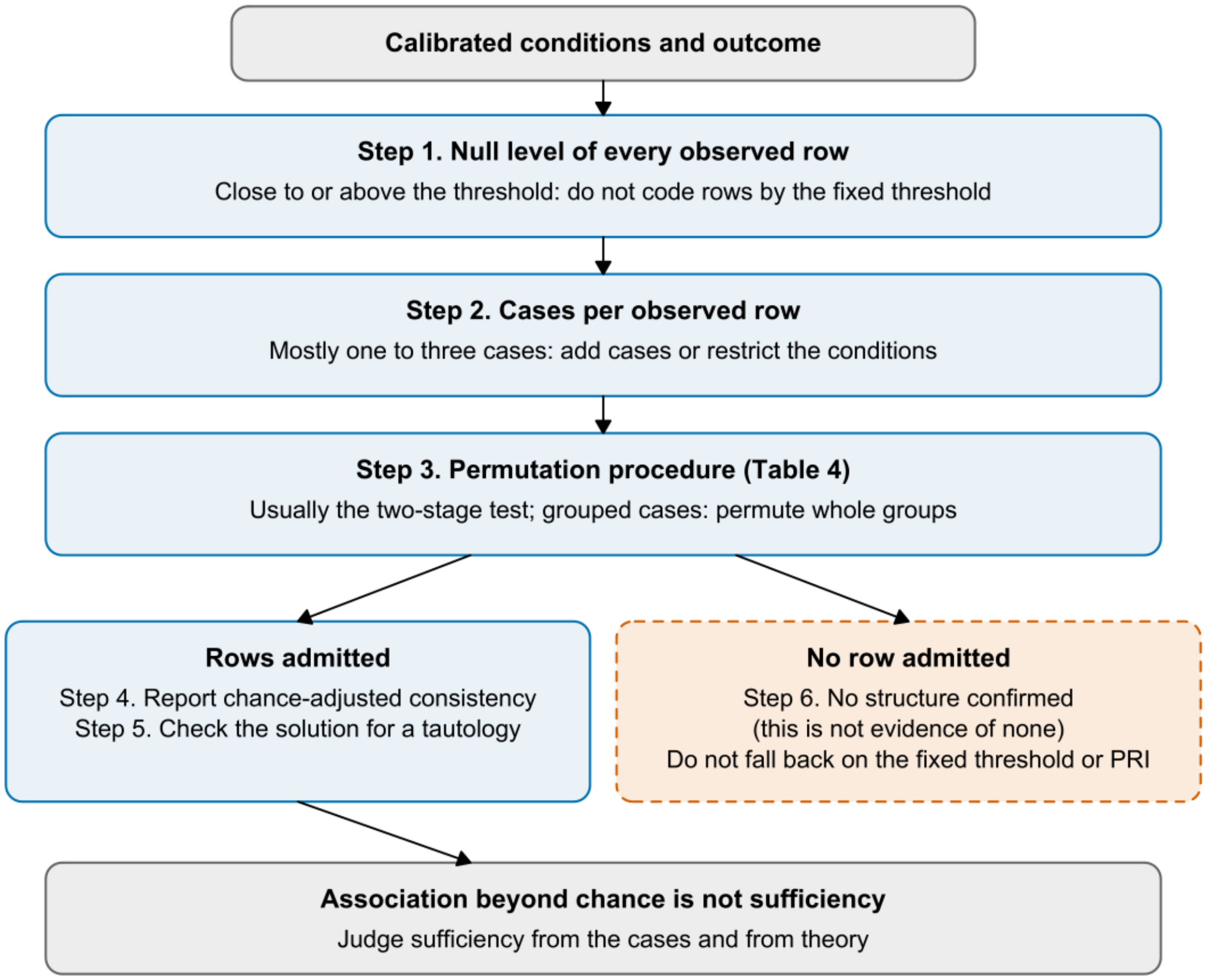

**Figure 3**

*Diagnostic Procedure of Section 8.1*

*Note.* Each box states the decision taken at that step; Section 8.1 gives the details. The choice of procedure in Step 3 follows Table 4. A low null level does not by itself certify the fixed threshold (Section 5.1). A row admitted by the permutation procedure shows association beyond chance, not sufficiency.

## 8.2 A Worked Example

The data of Section 1.1 were drawn, by fixing a seed in advance, from the fuzzy process at saturation level 8 with 30 cases and four conditions. The true structure is $(X_1 \wedge \neg X_2) \vee (X_2 \wedge X_3 \wedge X_4)$.

Steps 1 and 2. The outcome mean is 0.574, and the mean null level of the 16 corners is 0.971, which is much higher than 0.80; hence, the threshold should not be trusted. Further, 13 of the 16 rows were observed, with one to four cases for each row.

Step 3. The first stage of the two-stage test opens, because the row $X_1 \wedge X_2 \wedge X_3 \wedge X_4$ has a step-down max-T p of 0.014. In the second stage, three rows are judged sufficient (p values of 0.009, 0.012, and 0.026), and all three are true rows. The smallest p of any false row was 0.062. The fourth observed true row, containing a single case, had $p = 0.053$ and was not admitted (Table S19 in the online supplement). However, in data of the same design at saturation levels 7 and 9, the first stage opened in only 30–45 percent of data sets and recall was 0.10–0.28 (E16).

Step 4. Table 5 indicates what consistency alone hides for three configurations that a researcher might inspect: one true path, a false two-condition conjunction, and a false truth table row. They illustrate the diagnostic measures and are not the rows admitted in Step 3. All three clear 0.80, and the false row even has a higher consistency than the false two-condition configuration. However, its consistency is almost equal to its null level, whereas the true path clearly exceeds its own. Consistency is informative; however, comparing it with a constant fails. A high consistency of a long conjunction, which researchers tend to read as strong evidence, can be no more than the null level of that conjunction.

**Table 5**

*Worked Example (N = 30)*

| Configuration | Mean membership | Consistency | $E_0$ | adj | Permutation p (9,999) | PRI | Passes 0.80 |
| --- | --- | --- | --- | --- | --- | --- | --- |
| $X_1 \land \neg X_2$ (true) | 0.322 | 0.996 | 0.939 | 0.93 | 0.001 | 0.985 | Yes |
| $\neg X_1 \land X_2$ (false) | 0.354 | 0.931 | 0.947 | −0.30 | 0.790 | 0.620 | Yes |
| $\neg X_1 \land X_2 \land X_3 \land \neg X_4$ (false) | 0.266 | 0.973 | 0.974 | −0.03 | 0.531 | 0.756 | Yes |

*Note.* Permutation p from 9,999 permutations. PRI = proportional reduction in inconsistency. Figure 1 and Table S19 in the online supplement use a separate set of permutations; hence, the p of the false four-condition row differs slightly there (0.533).

Steps 5 and 6. Because the first stage opened, the analysis proceeds. The minimization of the three admitted rows, with the three unobserved rows as remainders, provides three equally parsimonious models, such as $X_1 \land \neg X_2 \land X_4 \lor X_2 \land X_3 \land X_4$; none of them is a tautology, and none covers a false corner, although none recovers every true corner. If the first stage does not open, as in most data sets of this design, Step 6 will apply.

### 8.3 Application to Published Data

Applying the procedure to published data shows what it reports with real data. Because the true structure is unknown, this neither validates the procedure, which is the role of Sections 5–7, nor evaluates the original studies, whose conclusions combine row coding with case knowledge and remainder treatment.

The study used the calibrated data of Schneider, Schulze-Bentrop, and Paunescu (2010), who explained the export strength of high-technology industries in 19 Organisation for Economic Co-operation and Development countries in 1990, 1995, 1999, and 2003 (76 cases) using six institutional conditions: employment protection (EMP), collective bargaining (BARGAIN), university education (UNI), occupational training (OCCUP), stock market size (STOCK), and cross-border mergers and acquisitions (MA). The memberships are those included in the SetMethods package (Oana and Schneider 2018).

Steps 1 and 2. The outcome mean is 0.547, and 22 of 64 rows were observed, with 1 to 12 cases each (median 2). The null levels of the observed rows ranged from 0.74 to 0.96 and exceeded 0.80 in 20 rows. Hence, the threshold 0.80 should not be trusted. Indeed, the threshold judges 18 of the 22 rows to be sufficient, and 12 remain when PRI $\geq 0.70$ is added. Among the 18 rows, 14 have p of 0.05 or more even under the uncorrected permutation test (Table 6; Table S20 in the online supplement). The third row of Table 6 passes both the threshold and PRI (consistency 0.964, PRI 0.866), yet its null level is 0.961 and its permutation p 0.519. PRI flags rows consistent with both the outcome and its negation; it does not compare consistency with chance, so it does not remove such rows.

**Table 6**

*Application to Published Data (Schneider, Schulze-Bentrop, and Paunescu 2010; N = 76, Six Conditions)*

| Configuration | Cases | Cons. | $E_0$ | adj | PRI | p (cases) | p (ctry) |
| --- | --- | --- | --- | --- | --- | --- | --- |
| ¬EMP ∧ BARGAIN ∧ ¬UNI ∧ ¬OCCUP ∧ STOCK ∧ ¬MA | 1 | 0.982 | 0.923 | 0.76 | 0.911 | 0.139 | 0.031 |
| ¬EMP ∧ BARGAIN ∧ UNI ∧ ¬OCCUP ∧ STOCK ∧ MA * | 2 | 0.966 | 0.917 | 0.59 | 0.899 | 0.027 | 0.127 |

| Configuration | Cases | Cons. | $E_0$ | adj | PRI | p (cases) | p (ctry) |
|---|---|---|---|---|---|---|---|
| ¬EMP ∧ ¬BARGAIN ∧ UNI ∧ OCCUP ∧ STOCK ∧ MA | 1 | 0.964 | 0.961 | 0.07 | 0.866 | 0.519 | 0.735 |
| EMP ∧ BARGAIN ∧ UNI ∧ OCCUP ∧ STOCK ∧ MA * | 7 | 0.941 | 0.836 | 0.64 | 0.860 | 0.005 | 0.154 |
| ¬EMP ∧ ¬BARGAIN ∧ UNI ∧ ¬OCCUP ∧ STOCK ∧ ¬MA * | 6 | 0.920 | 0.815 | 0.57 | 0.849 | 0.035 | 0.097 |
| ¬EMP ∧ BARGAIN ∧ UNI ∧ OCCUP ∧ ¬STOCK ∧ ¬MA | 1 | 0.900 | 0.930 | −0.43 | 0.333 | 0.750 | 0.600 |
| ¬EMP ∧ ¬BARGAIN ∧ UNI ∧ ¬OCCUP ∧ STOCK ∧ MA * | 10 | 0.880 | 0.789 | 0.43 | 0.789 | 0.045 | 0.250 |

*Note.* The table shows 7 of the 18 rows passing the threshold of 0.80 (Table S20 in the online supplement gives all 22 rows). Cons. = consistency, adj = chance-adjusted consistency, PRI = proportional reduction in inconsistency. Further, p is the uncorrected permutation p; p (cases) permutes 76 cases, and p (ctry) permutes the blocks of four time points of 19 countries (9,999 permutations each).

* Rows judged sufficient by the two-stage test with cases as the unit.

Step 3. The permutation test assumes cases’ exchangeability. However, the 76 cases include four time points of each of the 19 countries. When cases are permuted, the first stage of the two-stage test opens (step-down max-T $p = 0.032$ for EMP ∧ BARGAIN ∧ UNI ∧ OCCUP ∧ STOCK ∧ MA) and four rows are judged sufficient. When each country’s four time points are permuted as one block, the first stage does not open (smallest step-down max-T p 0.231). The block test standardizes each row by the mean and standard deviation of its own permutation distribution rather than by the case-level formulas of Section 3, on which the $E_0$ and adj of Table 6 are based; the block means differed from $E_0$ by at most 0.073. When the 19 countries are assumed to be exchangeable blocks, these data do not allow a decision. Because the conditions are strongly correlated (0.65 between EMP and BARGAIN, and 0.70 between BARGAIN and OCCUP), Table 4 calls for step-down max-T. It admits one row with case-level permutation but none with country-level permutation; hence, the conclusion does not change.

Further, Table S21 in the online supplement summarizes the same procedure applied to 10 fuzzy-set data sets from published studies (11 analyses) included in the QCA and SetMethods packages (Thiem and Dușa 2013; Oana and Schneider 2018). In 7 of the 11 analyses, the null level of some observed row exceeded 0.80 and, among the 88 rows judged sufficient by the threshold of 0.80, 40 had a p of 0.05 or more even under the uncorrected test. In instances where the null level was well below the threshold, the two codings largely agreed: In the analysis of high life expectancy by Paykani, Rafiey, and Sajjadi (2018), having null levels from 0.51 to 0.70, all 11 rows admitted by the threshold exceeded chance. Therefore, prior to the coding of any row, Step 1 identifies data in which fixed-threshold coding warrants particular caution. In the six analyses with strongly correlated conditions, following Table 4 would code fewer rows as sufficient, while the same analyses would still have at least one row coded sufficient (Section S6.15 in the online supplement).

## 9. Discussion and Conclusions

Consistency has a baseline. In fuzzy sets, this baseline is the null level. Both the null level and the standard deviation of consistency under random reassignment can be computed exactly from the observed memberships for any truth table row. Reading consistency against this baseline separates three judgments that the fixed threshold runs together: whether consistency is high, whether it exceeds the level reached by an unrelated configuration with the same memberships, and whether the configuration is causally sufficient. The first is an observed value. The second can be examined against the null level and permutation distribution. Finally, the third judgment requires theory and case knowledge because any association beyond chance does not establish sufficiency (Section 7).

This finding reframes two debates. On fuzzy sets (Rohlfing 2020; Rutten 2026), the study’s results locate the problem mainly in the comparison of fuzzy consistency with a constant: Once the decision rule was changed, crisp sets were no longer clearly favored, and fuzzy calibration worked at more saturation levels when the causal structure holds to a degree (Section 5.4). The diagnostic also complements robustness testing (Oana and Schneider 2024). A robustness test examines whether a solution is preserved when settings are changed plausibly; the diagnostic asks whether, in the data at hand, a row’s consistency can be distinguished from what chance would produce at all. For a saturated outcome, a solution can be invariant across thresholds and still wrong (Section 5.3). The diagnostic cannot replace case knowledge either. In the QCA tradition, truth table analysis is one stage in a dialogue that moves between cases and theory (Thomann and Maggetti 2020), and the procedure contributes to the dialogue by indicating when a pattern across cases is stronger than that produced by chance.

For applied researchers, the practical message is short: Report the null level of every observed row beside its consistency, treat a high null level as a warning against fixed-threshold coding, select a permutation procedure based on the features of the data (Table 4), and accept that some data do not allow a decision.

The study has several limitations. Three concern the scope of the simulations. First, the results are based on simulated data generated by specific processes, with conditions that follow Beta distributions or are calibrated from raw data, four to six causal conditions, and six causal structures. Other processes may shift the numerical boundaries, although the formulas in Section 3 do not depend on them; with five or six causal conditions, even the permutation rules had a causal FDR above 0.05 (up to 0.15) in more cells (Table S6 in the online supplement). Second, permutation tests were computed for up to eight conditions but only parsimonious solutions were evaluated; although model ambiguity was rare with many cases, it was common with fewer cases and more conditions (Section S6.1 in the online supplement). Third, the study considered only sufficiency and did not examine the null level of necessity consistency, although it could have been derived in the same way by exchanging the roles of configuration and outcome.

The other three concern what the permutation rules can establish. Fourth, the permutation rules detect association. When conditions have skewed memberships, are correlated, or are numerous, or when the sample is large and memberships overlap, causally false rows can be associated with the outcome and no rule examined prevents this completely. Further, under skewed conditions, the warning mentioned in Step 1 can come late. Fifth, the permutation test assumes the exchangeability of cases, or blocks of cases. Sixth, with few cases per row, the two-stage test seldom finds true rows (Section 7.5).

These limitations suggest three directions for future work: examining the null level of necessity consistency, developing more powerful procedures for small-N designs, and surveying how often published studies analyze saturated outcomes.

The convention that a configuration is sufficient once its consistency reaches 0.80 is based on the following premise: Consistency will be low if the configuration is unrelated to the outcome. In fuzzy-set data with saturated outcomes, this premise can fail, and the null level makes it checkable in the data at hand. None of this requires abandoning fuzzy sets. However, the consistency of each row must be read against the row’s own baseline.

# Appendix A

*Terms Used in This Study*

| Term | Meaning in this study |
| --- | --- |
| Outcome saturation | Concentration of outcome memberships toward one overall. Distinct from the “saturation” mentioned by Arel-Bundock (2022) |
| Null level $E_0$ | Mean consistency of a configuration when outcome values are reassigned across cases (the exact mean over all reassignments) |
| Chance-adjusted consistency (adj) | $(\text{Consistency} - E_0)/(1 - E_0)$, defined for $E_0 < 1$; the share of the distance from the chance value to one covered by the configuration |
| False row | A truth table corner that satisfies no path of the true causal structure |
| Familywise error | Share of data sets without causal structure in which at least one row is judged sufficient |
| Causal false discovery rate (causal FDR) | The share of rows judged sufficient that are false rows, averaged over the data sets in which at least one row is judged sufficient (the form of the positive FDR of Storey (2002)) |
| Recall | Share of observed true rows that are judged sufficient |
| Window | Range of design cells in which causal FDR is at most 0.05 and recall is at least 0.80 |

| Term | Meaning in this study |
| --- | --- |
| Two-stage permutation test | If at least one observed row passes the step-down max-T test, rows with an uncorrected permutation p below 0.05 are judged sufficient; if none passes, no row is judged sufficient |
| Correct solution | A solution that contains no false corner (Baumgartner and Thiem 2020) |
| Onset of failure | The saturation level at which the false admission rate of false terms at a threshold of 0.80 first reaches 0.10 |

*Note.* FDR = false discovery rate.

## Preregistration Statement

This study was not preregistered.

## Code, Materials, and Data Availability Statement

The R programs that produced every result reported in this study and its online supplement, the function nulllevel(), the simulated data of the worked example, and all simulation output will be deposited in a public repository upon journal publication. The published data sets analyzed in Section 8.3 are included in the R packages QCA and SetMethods.

## Acknowledgements

The author thanks Editage (www.editage.jp) for English language editing.

## Declaration of Conflicting Interests

The author declared no potential conflicts of interest with respect to the research, authorship, and/or publication of this article.

## Funding

This work was supported by the Japan Society for the Promotion of Science (JSPS) KAKENHI Grant Number JP26K05195.

## Declaration of Generative AI Use

During the preparation of this manuscript, the author used Claude (Anthropic; Claude Opus models) in order to translate the author’s Japanese draft into English, edit the text for clarity, and write and check parts of the R programs for simulations. The author designed the study, checked all text, and verified the computations, including the program’s agreement with the QCA package (Section S1 in the online supplement) and the reproduction of every reported value in a complete rerun of the replication programs. The author takes full responsibility for the content of the publication.

**Online Supplement**

# When Can fsQCA Consistency Be Trusted? Outcome Saturation, a Null Level, and a Diagnostic Procedure

Preprint, December 2026.

Contents: S1 The program and how the results were checked; S2 Supplementary tables (Tables S1 to S21); S3 Supplementary figures (Figures S1 to S3); S4 Classification trees for the stress test (E14); S5 Index of output files; S6 Additional results.

## S1. The Program and How the Results Were Checked

All results come from one R program, nulllevel_all.R (replication version, CODE_VERSION 2026-12-09-replication). It needs R 4.1 or later and base packages only, except for the solution-level experiments E10, E10T and E19, which need QCA (3.25.4 or later; the Windows builds of versions 3.25.0 to 3.25.3 can stop during minimization), and the classification trees of E14, which need rpart. The results reported were computed with R 4.6.1 and QCA 3.26.4 on Windows 11 with 18 parallel workers. If truthTable() or minimize() of QCA fails, the failure is counted separately from the absence of a solution (output columns *_sol_error); no failure occurred in the reported computations. This replication version contains only what the article and this supplement use: decision rules, measures and output tables that were explored during the research but are not reported were removed. None of them drew random numbers, and a complete rerun of this version in a new output folder reproduced every reported value. The program, the function described below and all output will be deposited in a public repository upon journal publication.

The program generates the data, computes and evaluates every measure and decision rule, runs the experiments, and builds the tables and figures. The seed of each data set depends only on the numbers of the experiment, the design cell and the replicate, so the results do not depend on the number of workers, on the order of execution, or on which other experiments are run. Each design cell is saved as soon as it is finished, and an interrupted run continues from the saved cells. Before any experiment, the program runs fourteen self-tests. Among them are a test of the closed-form null level and standard deviation against 20,000 random permutations, a test of the crisp-set identity $E_0 = \bar{Y}$, a test of the familywise error of the max-T corrections under independence, and a test of its consistency, PRI and cases per row against QCA::truthTable.

The results can be reproduced at three levels. Each is run from the R console with source("nulllevel_all.R"), after setting SETTINGS_OVERRIDE as shown.

| Level | Setting | Time | What it checks |
| --- | --- | --- | --- |
| 1. Tables and figures from the saved results | list(mode = "tables") | about 1 minute | every table and figure of the article and this supplement that reports computed results, from the output folder |
| 2. Reduced run | list(mode = "smoke") | about 10 minutes with 18 workers | that every experiment runs (the numbers come from 1 percent of the replicates) |
| 3. Full computation | default settings | about 3 to 4 hours with 18 workers | every number in the article |

The application to published data (Section 8.3, Table 6, Tables S20 and S21) is computed with a separate program, nulllevel_realdata.R. It loads the functions of nulllevel_all.R (without running any simulation) and uses the data included in the packages QCA and SetMethods. It takes about one minute and writes its results to the folder realdata/ of the output folder. The random seeds of the permutations were fixed at 20261207 for case-level permutation and at 20261208 for country-level permutation.

*A function for applied researchers.* To apply the procedure of Section 8.1 to their own data, researchers can use the R function nulllevel(), provided in nulllevel.R with the replication materials. It runs in base R (3.6 or later). Given calibrated data, the outcome and the conditions, it reports Step 1 (the distribution of the outcome, the null level of every observed row, and the number of rows that a fixed threshold would code sufficient although they do not exceed chance), Step 2 (cases per row), Step 3 (the choice of rule following Table 4 and the coding of rows), Step 4 (chance-adjusted consistency of the rows coded sufficient) and Step 6 (the options when no decision is possible). The rule can be chosen automatically from the situations of Table 4 (number of cases, number of conditions, skew of the condition memberships and correlation between conditions) or specified by the user. In the automatic choice, the function uses step-down max-T if any condition has a mean membership below 0.30, if the largest absolute correlation between conditions is 0.60 or more, or if there are six or more conditions and N is 1,000 or more; it uses the BH correction on rows with at least three cases if there are six or more conditions and N is at least 200 but below 1,000; otherwise, including when N is below 80, it uses the two-stage test. These cutoffs are practical guides matched to the simulation designs of Sections 7.1 to 7.5 of the article, not boundaries derived from theory. Where cases are grouped, the outcome can instead be reassigned across whole groups (arguments cluster and order, the latter giving the position of each case within its group, such as the time point). This requires groups of equal size and at least five groups, and it assumes that the groups, rather than the cases, are exchangeable. Where QCA is available, nulllevel_minimize() minimizes the coded truth table directly. A case with a condition membership of exactly 0.5 belongs to no row (as in QCA::truthTable); if there are such cases, the function reports their number with a warning.

```
source("nulllevel.R")
res <- nulllevel(data, outcome = "Y", conditions = c("A", "B", "C", "D"), seed = 1)
res                          # report of Steps 1 to 6
```

```
res$rows                         # values for each observed row
sol <- nulllevel_minimize(res)   # requires QCA
```

The computational part of the function was written separately from nulllevel_all.R, and nulllevel_check.R confirmed the following. (1) With seven cases, the mean and standard deviation of consistency over all 5,040 permutations agree with the formulas for the null level and the standard deviation (differences of $10^{-15}$ or less). (2) With crisp conditions, the null level equals the outcome mean. (3) Memberships, consistency, PRI, null level and standard deviation agree with those of nulllevel_all.R (50 data sets). (4) With the same random seed, the p values and the coding of the worked example (Table S19) are reproduced exactly. (5) Every value of the eleven analyses of published data (Table S21) and of the country-level permutation for SCHF (Table S20) is reproduced. (6) In data without structure (N = 40, four conditions, 400 data sets), the share in which the two-stage test codes some row as sufficient is 0.050. (7) Invalid input (memberships out of range, missing values, groups of unequal size and the like) is rejected.

# S2. Supplementary Tables

**Table S1. Null level and consistency at all sixteen saturation levels (E01, N = 200, 1,000 data sets per level).** Figure 2 of the article plots these values. Outcome mean is the mean outcome membership; MR is the share of cases with outcome membership above 0.5; E0 (corners) is the mean null level of the sixteen truth table rows. The next four columns are means over the false and the true conjunctive terms of Section 4.3 of the article, and the last is the share of false terms whose consistency is 0.80 or more.

| DGP | Level | Outcome mean | MR | $E_0$ (corners) | Null, false terms | Null, true terms | Cons., false terms | Cons., true terms | False admission at 0.80 |
|---|---|---|---|---|---|---|---|---|---|
| binary | 1 | 0.170 | 0.04 | 0.475 | 0.441 | 0.451 | 0.428 | 0.471 | 0.000 |
| binary | 2 | 0.265 | 0.19 | 0.589 | 0.559 | 0.569 | 0.528 | 0.615 | 0.000 |
| binary | 3 | 0.371 | 0.35 | 0.669 | 0.644 | 0.652 | 0.602 | 0.715 | 0.000 |
| binary | 4 | 0.425 | 0.41 | 0.709 | 0.686 | 0.693 | 0.642 | 0.755 | 0.000 |
| binary | 5 | 0.500 | 0.44 | 0.825 | 0.799 | 0.807 | 0.760 | 0.862 | 0.204 |
| binary | 6 | 0.550 | 0.49 | 0.859 | 0.835 | 0.843 | 0.801 | 0.890 | 0.552 |
| binary | 7 | 0.625 | 0.59 | 0.927 | 0.907 | 0.914 | 0.882 | 0.949 | 0.983 |
| binary | 8 | 0.713 | 0.77 | 0.978 | 0.967 | 0.971 | 0.954 | 0.988 | 1.000 |
| binary | 9 | 0.716 | 0.84 | 0.987 | 0.979 | 0.982 | 0.970 | 0.994 | 1.000 |
| binary | 10 | 0.769 | 0.93 | 0.995 | 0.991 | 0.992 | 0.986 | 0.999 | 1.000 |
| binary | 11 | 0.808 | 0.97 | 0.998 | 0.995 | 0.996 | 0.993 | 1.000 | 1.000 |
| binary | 12 | 0.857 | 1.00 | 1.000 | 0.999 | 0.999 | 0.998 | 1.000 | 1.000 |
| binary | 13 | 0.895 | 1.00 | 1.000 | 1.000 | 1.000 | 1.000 | 1.000 | 1.000 |
| binary | 14 | 0.926 | 1.00 | 1.000 | 1.000 | 1.000 | 1.000 | 1.000 | 1.000 |
| binary | 15 | 0.954 | 1.00 | 1.000 | 1.000 | 1.000 | 1.000 | 1.000 | 1.000 |
| binary | 16 | 0.978 | 1.00 | 1.000 | 1.000 | 1.000 | 1.000 | 1.000 | 1.000 |
| fuzzy | 1 | 0.281 | 0.07 | 0.743 | 0.696 | 0.711 | 0.675 | 0.756 | 0.001 |
| fuzzy | 2 | 0.338 | 0.24 | 0.779 | 0.739 | 0.752 | 0.708 | 0.817 | 0.025 |
| fuzzy | 3 | 0.403 | 0.36 | 0.813 | 0.778 | 0.789 | 0.741 | 0.863 | 0.138 |
| fuzzy | 4 | 0.435 | 0.39 | 0.832 | 0.800 | 0.810 | 0.762 | 0.883 | 0.258 |
| fuzzy | 5 | 0.480 | 0.41 | 0.886 | 0.855 | 0.865 | 0.822 | 0.933 | 0.721 |
| fuzzy | 6 | 0.509 | 0.44 | 0.904 | 0.876 | 0.885 | 0.845 | 0.946 | 0.827 |
| fuzzy | 7 | 0.554 | 0.50 | 0.941 | 0.917 | 0.925 | 0.892 | 0.975 | 0.979 |
| fuzzy | 8 | 0.607 | 0.63 | 0.973 | 0.957 | 0.963 | 0.938 | 0.994 | 1.000 |
| fuzzy | 9 | 0.608 | 0.70 | 0.981 | 0.967 | 0.972 | 0.951 | 0.997 | 1.000 |
| fuzzy | 10 | 0.642 | 0.81 | 0.989 | 0.979 | 0.983 | 0.967 | 0.999 | 1.000 |

| DGP | Level | Outcome mean | MR | $E_0$ (corners) | Null, false terms | Null, true terms | Cons., false terms | Cons., true terms | False admission at 0.80 |
|---|---|---|---|---|---|---|---|---|---|
| fuzzy | 11 | 0.664 | 0.88 | 0.993 | 0.985 | 0.988 | 0.975 | 1.000 | 1.000 |
| fuzzy | 12 | 0.693 | 0.96 | 0.997 | 0.991 | 0.993 | 0.984 | 1.000 | 1.000 |
| fuzzy | 13 | 0.717 | 0.99 | 0.999 | 0.995 | 0.996 | 0.990 | 1.000 | 1.000 |
| fuzzy | 14 | 0.735 | 1.00 | 0.999 | 0.997 | 0.998 | 0.993 | 1.000 | 1.000 |
| fuzzy | 15 | 0.752 | 1.00 | 1.000 | 0.998 | 0.999 | 0.995 | 1.000 | 1.000 |
| fuzzy | 16 | 0.767 | 1.00 | 1.000 | 0.999 | 0.999 | 0.996 | 1.000 | 1.000 |

**Table S2. Experiments.**

| | Factors varied | Cells | Data sets per cell |
|---|---|---|---|
| E01 | outcome saturation (16 levels) × DGP | 32 | 1,000 |
| E02 | structures A–D | 128 | 500 |
| E03 | irrelevant conditions (0, 2, 4, 8) | 64 | 500 |
| E04 | fixed signal: $m_0$, $m_1$, $\kappa$ | 124 | 500 |
| E05 | calibration sharpness (1, 2, 4, 8, $\infty$) | 160 | 500 |
| E06 | sample size (30 to 1,000) | 72 | 500 |
| E07 | correlation, skew, measurement error | 80 | 500 |
| E08 | threshold $\tau$ (0.70 to 0.95) | 192 | 500 |
| E09 | number of permutations (199, 999, 1,999) | 42 | 500 |
| E10 | solutions (minimization) | 14 | 200 |
| E10T | solutions × threshold $\tau$ (0.70 to 0.95) | 84 | 200 |
| E11 | $\theta$ chosen on structures A and B, validated on C and D | (analysis of E02) | |
| E12 | frequency cutoffs × N (50 to 2,000) × conditions (4, 6, 8) | 108 | 300 |
| E13 | no causal structure: saturation × N (50, 200, 1,000) × conditions (4, 8) × DGP | 192 | 500 |
| E14 | nine design factors crossed at random | 1,500 | 100 |
| E15 | calibration from raw data: crossover quantile (0.70 to 0.05) × signal × anchor width × blend × N (100, 300) | 128 | 500 |
| E16 | small samples: N (15 to 80) × irrelevant conditions (0 to 3) × saturation × DGP | 192 | 500 |
| E17 | design of E16 without causal structure | 192 | 500 |
| E18 | five (structure E) and six (structure F) causal conditions: structure × N (100, 200, 500) × saturation × DGP | 72 | 500 |
| E19 | solutions in small samples: N (20, 30, 60) × conditions (4, 6) × saturation × DGP × with or without structure | 72 | 200 |
| E20 | condition distribution: Beta(1, 1), (2, 2), (5, 5), (10, 10), (2, 5), (5, 2) × saturation × N (50, 200) × DGP | 144 | 500 |

**Table S3. Number of cells in which each rule works under alternative definitions of the window (E01 to E09, 894 cells).** Column headings give the upper bound on FDR / the lower bound on recall. The last row gives the Spearman rank correlation with the definition used in the article (0.05 / 0.80).

| Rule | 0.05 / 0.80 (article) | 0.10 / 0.80 | 0.05 / 0.70 | 0.10 / 0.70 | 0.05 / 0.90 | 0.025 / 0.80 |
|---|---|---|---|---|---|---|
| Permutation | 361 | 372 | 419 | 431 | 233 | 341 |
| Permutation, two-stage | 345 | 357 | 381 | 393 | 228 | 327 |
| adj $\geq 0.10$ and permutation | 314 | 321 | 400 | 408 | 233 | 305 |
| adj $\geq 0.10$ | 230 | 315 | 269 | 355 | 186 | 150 |
| Permutation, BH | 221 | 222 | 305 | 307 | 184 | 216 |
| Permutation, step-down max-T | 186 | 186 | 240 | 241 | 115 | 186 |
| $p_I$, observed reference | 95 | 95 | 102 | 103 | 43 | 95 |
| Fixed + PRI $\geq 0.70$ | 48 | 53 | 54 | 60 | 24 | 37 |
| Prevalence-adjusted | 47 | 57 | 68 | 79 | 40 | 36 |
| Haesebrouck | 33 | 41 | 44 | 55 | 22 | 26 |
| Fixed 0.80 | 26 | 35 | 31 | 42 | 20 | 25 |
| Contrapositive | 26 | 35 | 31 | 42 | 20 | 25 |
| Modified (Veri) | 24 | 24 | 28 | 28 | 22 | 21 |
| Rank correlation | 1.00 | 0.99 | 0.98 | 0.99 | 0.96 | 0.98 |

**Table S4. Decision rules for coding a truth table row as sufficient.**

| Rule | Criterion | Source |
| --- | --- | --- |
| Fixed | consistency ≥ 0.80 | convention (Greckhamer et al. 2018) |
| Fixed with PRI | and PRI ≥ 0.50 or ≥ 0.70 | Greckhamer et al. (2018) |
| Prevalence-adjusted consistency | ≥ 0.80 | De Souter and Baumgartner (2025), as implemented in cna 4.1.0 |
| Contrapositive | consistency ≥ 0.80 and contrapositive consistency ≥ 0.80 | De Souter (2024), fuzzy form |
| Modified consistency | ≥ 0.75 (≥ 0.70 for more than three conditions) | Veri (2019) |
| Haesebrouck consistency | ≥ 0.80 | Haesebrouck (2015) |
| $p_I$ test | one-sided bound on the share with $Y \geq C$ exceeds $1 - 1/(k + 1)$ (fixed; k is the number of conditions in the configuration) or the observed-distribution reference $(1/n^2)\sum_i \sum_j \mathbf{1}(Y_j \geq C_i)$ | Braumoeller (2017); observed reference ours |
| Chance-adjusted | adj ≥ θ | Section 3.5 |
| Chance-adjusted and permutation | adj ≥ θ and permutation $p < 0.05$ | Section 7.3 |
| Permutation | $p < 0.05$, 999 or 199 permutations | Braumoeller (2015) |
| Permutation, corrected | BH, Holm, single-step or step-down max-T over the observed rows | Benjamini and Hochberg (1995); Holm (1979); Westfall and Young (1993); Dudoit, Shaffer, and Boldrick (2003) |
| Permutation, two-stage | $p < 0.05$, applied only if at least one observed row passes the step-down max-T test | Section 4.4 |
| Frequency cutoff | any of the above, restricted to rows with ≥ 3 cases | convention |
| Consistency gap | observed rows with consistency ≥ 0.75 are ordered by consistency and cut where the drop to the next row (including rows below 0.75) is largest; rows above the cut are sufficient | applied practice |
| Two-stage with a sum statistic | first stage replaced by a permutation test of the sum of the positive parts of the standardized excess (consistency − $E_0$)/SD over the observed rows | for comparison; not used in the article |
| Four highest rows | the four observed rows with the highest consistency; used only in the summaries of model ambiguity for E10 (Section S6.1) | for comparison; not used in the article |
| Chance-adjusted with room | adj ≥ 0.10 and $1 - E_0 \geq 0.05$; used only in the summaries of model ambiguity for E10 (Section S6.1) | for comparison; not used in the article |

Note: Veri (2019) and Braumoeller (2017) state the thresholds used here. Haesebrouck (2015), De Souter (2024) and De Souter and Baumgartner (2025) fix no threshold; we apply the conventional 0.80 and, as De Souter (2024) does, set the contrapositive threshold equal to the consistency threshold. Prevalence-adjusted consistency uses the fuzzy-set form implemented in cna 4.1.0. The modified consistency of Veri (2019) is computed as defined in the text of that article, by subtracting from the numerator the memberships of ambivalent cases, those with $X \leq \min(Y, 1 - Y)$; in this form it reproduces the values in Table 5 of that article, whereas the printed formula does not.

**Table S5. Calibration from raw data (E15, 500 data sets per cell).** Panel A: for each combination of blend, N, signal strength and anchor width, the crossover quantile of the raw outcome at which the diagnostic first warns (mean null level of the corners at or above 0.80 in most data sets) and at which the fixed threshold first fails (false admission rate at least 0.10), with the outcome mean and the null level at failure. The crossover is lowered from the 70th to the 5th percentile. Panel B: FDR and recall of truth table rows for one setting (no blend, signal 2.5, anchor width 1).

*Panel A. Onset of failure*

| Blend | N | Signal | Anchor width | Warning: crossover quantile | Failure: crossover quantile | Failure: outcome mean | Failure: null level |
|---|---|---|---|---|---|---|---|
| 0 | 100 | 1.5 | 1 | 0.40 | 0.40 | 0.59 | 0.813 |
| 0.4 | 100 | 1.5 | 1 | 0.40 | 0.40 | 0.59 | 0.811 |
| 0 | 300 | 1.5 | 1 | 0.40 | 0.40 | 0.59 | 0.813 |
| 0.4 | 300 | 1.5 | 1 | 0.40 | 0.40 | 0.59 | 0.810 |
| 0 | 100 | 2.5 | 1 | 0.40 | 0.40 | 0.60 | 0.831 |
| 0.4 | 100 | 2.5 | 1 | 0.40 | 0.40 | 0.59 | 0.820 |
| 0 | 300 | 2.5 | 1 | 0.40 | 0.40 | 0.60 | 0.832 |
| 0.4 | 300 | 2.5 | 1 | 0.40 | 0.40 | 0.59 | 0.817 |
| 0 | 100 | 1.5 | 2 | 0.60 | 0.60 | 0.44 | 0.807 |
| 0.4 | 100 | 1.5 | 2 | 0.60 | 0.60 | 0.43 | 0.806 |
| 0 | 300 | 1.5 | 2 | 0.60 | 0.50 | 0.50 | 0.858 |
| 0.4 | 300 | 1.5 | 2 | 0.60 | 0.50 | 0.50 | 0.856 |
| 0 | 100 | 2.5 | 2 | 0.60 | 0.50 | 0.52 | 0.870 |
| 0.4 | 100 | 2.5 | 2 | 0.60 | 0.60 | 0.44 | 0.806 |
| 0 | 300 | 2.5 | 2 | 0.60 | 0.50 | 0.52 | 0.872 |
| 0.4 | 300 | 2.5 | 2 | 0.60 | 0.50 | 0.51 | 0.861 |

*Panel B. Rows, no blend, signal 2.5, anchor width 1*

| N | Crossover quantile | MR | Outcome mean | $E_0$ | Fixed FDR | Fixed recall | Perm. FDR | Perm. recall | Two-stage FDR | Two-stage recall | max-T FDR | max-T recall |
|---|---|---|---|---|---|---|---|---|---|---|---|---|
| 100 | 0.70 | 0.30 | 0.32 | 0.525 | – | 0.00 | 0.008 | 0.63 | 0.008 | 0.56 | 0.000 | 0.30 |
| 100 | 0.60 | 0.40 | 0.42 | 0.646 | 0.002 | 0.07 | 0.006 | 0.64 | 0.007 | 0.55 | 0.000 | 0.29 |
| 100 | 0.50 | 0.50 | 0.52 | 0.751 | 0.064 | 0.70 | 0.014 | 0.58 | 0.018 | 0.43 | 0.001 | 0.23 |
| 100 | 0.40 | 0.60 | 0.60 | 0.831 | 0.425 | 0.99 | 0.015 | 0.50 | 0.019 | 0.32 | 0.004 | 0.16 |
| 100 | 0.30 | 0.70 | 0.68 | 0.893 | 0.615 | 1.00 | 0.027 | 0.39 | 0.039 | 0.18 | 0.005 | 0.08 |
| 100 | 0.20 | 0.80 | 0.76 | 0.939 | 0.625 | 1.00 | 0.068 | 0.28 | 0.093 | 0.10 | 0.043 | 0.05 |
| 100 | 0.10 | 0.90 | 0.85 | 0.975 | 0.625 | 1.00 | 0.168 | 0.12 | 0.139 | 0.03 | 0.158 | 0.01 |
| 100 | 0.05 | 0.95 | 0.90 | 0.989 | 0.625 | 1.00 | 0.288 | 0.02 | 0.241 | 0.01 | 0.214 | 0.00 |
| 300 | 0.70 | 0.30 | 0.31 | 0.520 | – | 0.00 | 0.001 | 0.91 | 0.001 | 0.91 | 0.000 | 0.78 |
| 300 | 0.60 | 0.40 | 0.42 | 0.644 | 0.000 | 0.01 | 0.001 | 0.93 | 0.001 | 0.93 | 0.000 | 0.78 |
| 300 | 0.50 | 0.50 | 0.52 | 0.749 | 0.003 | 0.77 | 0.002 | 0.91 | 0.002 | 0.91 | 0.000 | 0.73 |
| 300 | 0.40 | 0.60 | 0.60 | 0.832 | 0.427 | 1.00 | 0.003 | 0.88 | 0.003 | 0.87 | 0.000 | 0.62 |
| 300 | 0.30 | 0.70 | 0.69 | 0.893 | 0.624 | 1.00 | 0.007 | 0.80 | 0.007 | 0.76 | 0.002 | 0.45 |
| 300 | 0.20 | 0.80 | 0.77 | 0.939 | 0.625 | 1.00 | 0.013 | 0.65 | 0.015 | 0.49 | 0.000 | 0.24 |
| 300 | 0.10 | 0.90 | 0.85 | 0.975 | 0.625 | 1.00 | 0.030 | 0.39 | 0.040 | 0.16 | 0.015 | 0.07 |
| 300 | 0.05 | 0.95 | 0.90 | 0.989 | 0.625 | 1.00 | 0.107 | 0.22 | 0.102 | 0.07 | 0.058 | 0.03 |

**Table S6. Structures with five and six causal conditions (E18, 36 cells per structure, 500 data sets per cell).** Structure E is $(X1 \wedge X2 \wedge \neg X3) \vee (X4 \wedge X5)$, and structure F is $(X1 \wedge \neg X2 \wedge X3) \vee (X4 \wedge X5 \wedge \neg X6) \vee (\neg X1 \wedge X6)$. N = 100, 200 and 500; saturation levels 1, 3, 5, 7, 9 and 11; binary and fuzzy processes. Number of cells inside the window, and share of cells with FDR at most 0.05 among the cells in which FDR is defined.

| Rule | Window: structure E | Window: structure F | FDR $\leq$ 0.05: structure E | FDR $\leq$ 0.05: structure F |
| --- | --- | --- | --- | --- |
| Fixed 0.80 | 0 | 0 | 0.09 | 0.06 |
| Fixed + PRI $\geq$ 0.70 | 0 | 1 | 0.28 | 0.22 |
| Gap | 0 | 0 | 0.09 | 0.03 |
| adj $\geq$ 0.10 | 6 | 1 | 0.33 | 0.19 |
| Permutation | 11 | 3 | 0.66 | 0.88 |
| Permutation, BH | 10 | 0 | 0.94 | 0.86 |
| Permutation, step-down max-T | 6 | 0 | 0.97 | 1.00 |
| Permutation, two-stage | 9 | 3 | 0.63 | 0.84 |

**Table S7. False admission rate by threshold (E08, 500 data sets per cell).**

| DGP | Outcome mean | 0.70 | 0.75 | 0.80 | 0.85 | 0.90 | 0.95 |
| --- | --- | --- | --- | --- | --- | --- | --- |
| binary | 0.37 | 0.015 | 0.000 | 0.000 | 0.000 | 0.000 | 0.000 |
| binary | 0.50 | 0.883 | 0.630 | 0.193 | 0.011 | 0.000 | 0.000 |
| binary | 0.62 | 1.000 | 1.000 | 0.984 | 0.819 | 0.341 | 0.004 |
| binary | 0.72 | 1.000 | 1.000 | 1.000 | 1.000 | 1.000 | 0.862 |
| fuzzy | 0.40 | 0.788 | 0.470 | 0.138 | 0.004 | 0.000 | 0.000 |
| fuzzy | 0.48 | 0.991 | 0.880 | 0.715 | 0.316 | 0.028 | 0.000 |
| fuzzy | 0.55 | 1.000 | 1.000 | 0.982 | 0.833 | 0.484 | 0.033 |
| fuzzy | 0.61 | 1.000 | 1.000 | 1.000 | 1.000 | 0.936 | 0.621 |

**Table S8. Parsimonious solutions by threshold (E10T, 200 data sets per cell).** Panel A: share of data sets in which the solution under the fixed threshold is a tautology. Panel B: share in which it is correct (covers no false corner); “–” where no solution was obtained. Panel C: share of correct solutions under the two-stage permutation test, which does not depend on the threshold (each threshold is a separate set of data sets).

*Panel A. Fixed threshold: tautology*

| DGP | Outcome mean | $\tau = 0.70$ | $\tau = 0.75$ | $\tau = 0.80$ | $\tau = 0.85$ | $\tau = 0.90$ | $\tau = 0.95$ |
| --- | --- | --- | --- | --- | --- | --- | --- |
| binary | 0.17 | 0.00 | 0.00 | 0.00 | 0.00 | 0.00 | 0.00 |
| binary | 0.37 | 0.01 | 0.00 | 0.00 | 0.00 | 0.00 | 0.00 |
| binary | 0.50 | 1.00 | 0.84 | 0.04 | 0.00 | 0.00 | 0.00 |
| binary | 0.63 | 1.00 | 1.00 | 1.00 | 1.00 | 0.32 | 0.00 |
| binary | 0.72 | 1.00 | 1.00 | 1.00 | 1.00 | 1.00 | 1.00 |
| binary | 0.81 | 1.00 | 1.00 | 1.00 | 1.00 | 1.00 | 1.00 |
| binary | 0.90 | 1.00 | 1.00 | 1.00 | 1.00 | 1.00 | 1.00 |
| fuzzy | 0.28 | 0.43 | 0.01 | 0.00 | 0.00 | 0.00 | 0.00 |
| fuzzy | 0.40 | 1.00 | 0.53 | 0.01 | 0.00 | 0.00 | 0.00 |
| fuzzy | 0.48 | 1.00 | 1.00 | 0.99 | 0.23 | 0.00 | 0.00 |
| fuzzy | 0.55 | 1.00 | 1.00 | 1.00 | 1.00 | 0.65 | 0.00 |
| fuzzy | 0.61 | 1.00 | 1.00 | 1.00 | 1.00 | 1.00 | 0.92 |
| fuzzy | 0.66 | 1.00 | 1.00 | 1.00 | 1.00 | 1.00 | 1.00 |
| fuzzy | 0.72 | 1.00 | 1.00 | 1.00 | 1.00 | 1.00 | 1.00 |

*Panel B. Fixed threshold: correct solutions*

| DGP | Outcome mean | $\tau = 0.70$ | $\tau = 0.75$ | $\tau = 0.80$ | $\tau = 0.85$ | $\tau = 0.90$ | $\tau = 0.95$ |
| --- | --- | --- | --- | --- | --- | --- | --- |
| binary | 0.17 | – | – | – | – | – | – |

| DGP | Outcome mean | $\tau = 0.70$ | $\tau = 0.75$ | $\tau = 0.80$ | $\tau = 0.85$ | $\tau = 0.90$ | $\tau = 0.95$ |
|---|---|---|---|---|---|---|---|
| binary | 0.37 | 0.78 | 0.98 | 1.00 | – | – | – |
| binary | 0.50 | 0.00 | 0.00 | 0.07 | 0.86 | 0.97 | – |
| binary | 0.63 | 0.00 | 0.00 | 0.00 | 0.00 | 0.00 | 0.89 |
| binary | 0.72 | 0.00 | 0.00 | 0.00 | 0.00 | 0.00 | 0.00 |
| binary | 0.81 | 0.00 | 0.00 | 0.00 | 0.00 | 0.00 | 0.00 |
| binary | 0.90 | 0.00 | 0.00 | 0.00 | 0.00 | 0.00 | 0.00 |
| fuzzy | 0.28 | 0.00 | 0.19 | 0.97 | 1.00 | – | – |
| fuzzy | 0.40 | 0.00 | 0.00 | 0.04 | 0.90 | 1.00 | – |
| fuzzy | 0.48 | 0.00 | 0.00 | 0.00 | 0.00 | 0.52 | 1.00 |
| fuzzy | 0.55 | 0.00 | 0.00 | 0.00 | 0.00 | 0.00 | 0.54 |
| fuzzy | 0.61 | 0.00 | 0.00 | 0.00 | 0.00 | 0.00 | 0.00 |
| fuzzy | 0.66 | 0.00 | 0.00 | 0.00 | 0.00 | 0.00 | 0.00 |
| fuzzy | 0.72 | 0.00 | 0.00 | 0.00 | 0.00 | 0.00 | 0.00 |

*Panel C. Two-stage permutation test: correct solutions*

| DGP | Outcome mean | $\tau = 0.70$ | $\tau = 0.75$ | $\tau = 0.80$ | $\tau = 0.85$ | $\tau = 0.90$ | $\tau = 0.95$ |
|---|---|---|---|---|---|---|---|
| binary | 0.17 | 0.81 | 0.83 | 0.82 | 0.76 | 0.79 | 0.82 |
| binary | 0.37 | 0.97 | 0.97 | 0.96 | 0.96 | 0.98 | 0.98 |
| binary | 0.50 | 0.99 | 0.98 | 0.99 | 0.96 | 0.99 | 0.97 |
| binary | 0.63 | 0.98 | 0.98 | 0.96 | 0.97 | 0.98 | 0.98 |
| binary | 0.72 | 0.85 | 0.91 | 0.82 | 0.89 | 0.88 | 0.90 |
| binary | 0.81 | 0.90 | 1.00 | 1.00 | 0.90 | 0.91 | 1.00 |
| binary | 0.90 | – | – | – | – | – | – |
| fuzzy | 0.28 | 0.77 | 0.80 | 0.73 | 0.81 | 0.78 | 0.78 |
| fuzzy | 0.40 | 0.93 | 0.88 | 0.89 | 0.90 | 0.92 | 0.87 |
| fuzzy | 0.48 | 0.92 | 0.92 | 0.93 | 0.91 | 0.90 | 0.91 |
| fuzzy | 0.55 | 0.93 | 0.94 | 0.97 | 0.90 | 0.95 | 0.94 |
| fuzzy | 0.61 | 0.94 | 0.98 | 0.97 | 0.97 | 0.94 | 0.98 |
| fuzzy | 0.66 | 0.98 | 0.95 | 0.98 | 0.95 | 0.98 | 0.99 |
| fuzzy | 0.72 | 1.00 | 1.00 | 1.00 | 1.00 | 1.00 | 1.00 |

**Table S9. Window by calibration sharpness (E05, 500 data sets per cell; range of outcome means over which FDR $\leq 0.05$ and recall $\geq 0.80$, with the number of the sixteen saturation levels in parentheses).**

| Sharpness | Fixed 0.80, binary DGP | Fixed 0.80, fuzzy DGP | Permutation, binary DGP | Permutation, fuzzy DGP |
|---|---|---|---|---|
| 1 (fuzzy) | none (0) | none (0) | 0.37–0.50 (3) | 0.28–0.67 (11) |
| 2 | 0.53 (1) | 0.46 (1) | 0.22–0.62 (6) | 0.18–0.75 (11) |
| 4 | 0.60 (1) | 0.47–0.53 (2) | 0.20–0.60 (6) | 0.24–0.82 (10) |
| 8 | 0.45–0.59 (3) | 0.41–0.64 (4) | 0.19–0.77 (7) | 0.24–0.86 (10) |
| $\infty$ (crisp) | 0.35–0.59 (5) | 0.36–0.64 (6) | 0.35–0.59 (5) | 0.24–0.70 (8) |

**Table S10. FDR and recall of truth table rows (E01, 1,000 data sets per level).** “–” marks a rule that coded no row in any data set.

*Panel A. Fixed thresholds, alternative measures and the $p_I$ test*

| DGP | Outcome mean | Fixed | Fixed + PRI 0.70 | Prevalence-adjusted | Contrapositive | Haesebrouck | $p_I$, observed reference |
|---|---|---|---|---|---|---|---|
| | | *FDR* | | | | | |
| binary | 0.37 | 0.000 | – | 0.015 | 0.000 | – | 0.250 |
| binary | 0.50 | 0.414 | 0.000 | 0.435 | 0.414 | 0.033 | 0.005 |
| binary | 0.62 | 0.625 | 0.603 | 0.624 | 0.625 | 0.625 | 0.001 |
| binary | 0.72 | 0.625 | 0.625 | 0.625 | 0.625 | 0.625 | 0.004 |
| fuzzy | 0.40 | 0.361 | – | 0.623 | 0.361 | 0.003 | 0.010 |
| fuzzy | 0.48 | 0.625 | 0.000 | 0.625 | 0.625 | 0.453 | 0.005 |
| fuzzy | 0.55 | 0.625 | 0.203 | 0.625 | 0.625 | 0.625 | 0.003 |
| fuzzy | 0.61 | 0.625 | 0.604 | 0.625 | 0.625 | 0.625 | 0.002 |
| | | *Recall* | | | | | |
| binary | 0.37 | 0.00 | 0.00 | 0.76 | 0.00 | 0.00 | 0.00 |

| DGP | Outcome mean | Fixed | Fixed + PRI 0.70 | Prevalence-adjusted | Contrapositive | Haesebrouck | $p_I$, observed reference |
| --- | --- | --- | --- | --- | --- | --- | --- |
| binary | 0.50 | 1.00 | 0.25 | 1.00 | 1.00 | 0.76 | 0.09 |
| binary | 0.62 | 1.00 | 1.00 | 1.00 | 1.00 | 1.00 | 0.21 |
| binary | 0.72 | 1.00 | 1.00 | 1.00 | 1.00 | 1.00 | 0.26 |
| fuzzy | 0.40 | 1.00 | 0.00 | 1.00 | 1.00 | 0.54 | 0.03 |
| fuzzy | 0.48 | 1.00 | 0.55 | 1.00 | 1.00 | 1.00 | 0.30 |
| fuzzy | 0.55 | 1.00 | 1.00 | 1.00 | 1.00 | 1.00 | 0.66 |
| fuzzy | 0.61 | 1.00 | 1.00 | 1.00 | 1.00 | 1.00 | 0.90 |

*Panel B. Chance-adjusted consistency and permutation tests*

| DGP | Outcome mean | adj ≥ 0.10 | Permutation | Perm., two-stage | Perm., BH | Perm., step-down max-T |
| --- | --- | --- | --- | --- | --- | --- |
| | | *FDR* | | | | |
| binary | 0.37 | 0.002 | 0.005 | 0.005 | 0.001 | 0.000 |
| binary | 0.50 | 0.012 | 0.004 | 0.004 | 0.001 | 0.000 |
| binary | 0.62 | 0.047 | 0.005 | 0.006 | 0.001 | 0.000 |
| binary | 0.72 | 0.196 | 0.014 | 0.015 | 0.003 | 0.003 |
| fuzzy | 0.40 | 0.031 | 0.015 | 0.015 | 0.008 | 0.002 |
| fuzzy | 0.48 | 0.052 | 0.015 | 0.015 | 0.006 | 0.002 |
| fuzzy | 0.55 | 0.082 | 0.009 | 0.009 | 0.003 | 0.001 |
| fuzzy | 0.61 | 0.114 | 0.007 | 0.007 | 0.002 | 0.000 |
| | | *Recall* | | | | |
| binary | 0.37 | 0.77 | 0.84 | 0.83 | 0.73 | 0.62 |
| binary | 0.50 | 0.90 | 0.84 | 0.82 | 0.70 | 0.58 |
| binary | 0.62 | 0.95 | 0.74 | 0.65 | 0.49 | 0.38 |
| binary | 0.72 | 0.96 | 0.53 | 0.35 | 0.20 | 0.15 |
| fuzzy | 0.40 | 0.98 | 0.97 | 0.97 | 0.94 | 0.89 |
| fuzzy | 0.48 | 1.00 | 0.99 | 0.99 | 0.98 | 0.95 |
| fuzzy | 0.55 | 1.00 | 0.99 | 0.99 | 0.98 | 0.95 |
| fuzzy | 0.61 | 1.00 | 0.99 | 0.99 | 0.97 | 0.89 |

**Table S11. Number of design cells in which each rule works (FDR ≤ 0.05 and recall ≥ 0.80), by experiment, all rules.**

| Rule | E01 (32) | E02 (128) | E03 (64) | E04 (124) | E05 (160) | E06 (72) | E07 (80) | E08 (192) | E09 (42) | Total (894) |
| --- | --- | --- | --- | --- | --- | --- | --- | --- | --- | --- |
| Permutation | 14 | 49 | 9 | 59 | 77 | 30 | 24 | 84 | 15 | 361 |
| Permutation, rows with ≥ 3 cases | 14 | 49 | 7 | 59 | 77 | 30 | 24 | 84 | 15 | 359 |
| Permutation, two-stage | 14 | 48 | 7 | 52 | 75 | 29 | 23 | 82 | 15 | 345 |
| Permutation, two-stage, rows with ≥ 3 cases | 14 | 48 | 7 | 52 | 75 | 29 | 23 | 82 | 15 | 345 |
| adj ≥ 0.10 and permutation | 12 | 48 | 8 | 38 | 73 | 29 | 23 | 68 | 15 | 314 |
| adj ≥ 0.15 | 9 | 38 | 4 | 33 | 58 | 22 | 17 | 47 | 5 | 233 |
| adj ≥ 0.10 | 7 | 37 | 3 | 47 | 54 | 23 | 14 | 42 | 3 | 230 |
| Permutation, BH | 10 | 41 | 4 | 0 | 59 | 23 | 16 | 54 | 14 | 221 |
| Permutation, step-down max-T | 8 | 31 | 4 | 0 | 50 | 23 | 13 | 48 | 9 | 186 |
| Permutation, Holm | 8 | 26 | 0 | 0 | 0 | 0 | 0 | 0 | 7 | 41 |
| $p_I$, observed reference | 4 | 13 | 2 | 0 | 27 | 8 | 5 | 24 | 12 | 95 |
| Fixed + PRI ≥ 0.70 | 2 | 6 | 0 | 4 | 25 | 0 | 2 | 9 | 0 | 48 |
| Prevalence-adjusted | 0 | 2 | 0 | 2 | 39 | 1 | 0 | 3 | 0 | 47 |
| Fixed + PRI ≥ 0.50 | 0 | 6 | 0 | 2 | 24 | 3 | 1 | 2 | 0 | 38 |
| Haesebrouck | 1 | 3 | 0 | 0 | 23 | 2 | 2 | 2 | 0 | 33 |
| Fixed 0.80 | 0 | 2 | 0 | 0 | 23 | 0 | 0 | 1 | 0 | 26 |
| Contrapositive | 0 | 2 | 0 | 0 | 23 | 0 | 0 | 1 | 0 | 26 |
| Modified (Veri) | 0 | 0 | 0 | 0 | 24 | 0 | 0 | 0 | 0 | 24 |
| $p_I$, fixed reference | 0 | 0 | 0 | 0 | 0 | 0 | 0 | 0 | 0 | 0 |

*Number of cells per experiment in parentheses. In E03, permutation rules are not computed for twelve conditions, so at most 48 of the 64 cells can enter. The E05 cells of the fixed threshold and similar rules are cells with sharpened or crisp calibration.*

**Table S12. Data without causal structure (E13, 500 data sets per cell).** Share of data sets in which a rule codes at least one truth table row as sufficient (mean over saturation levels 1 to 9). Every such row is a false discovery. The last column gives the largest share of rows coded sufficient by the uncorrected permutation test in any cell.

| DGP | Conditions | N | Fixed 0.80 | adj ≥ 0.10 | Permutation | Perm., ≥ 3 cases | Perm., two-stage | Two-stage, ≥ 3 cases | Perm., BH | Step-down max-T | Perm., share of rows coded (max.) |
|---|---|---|---|---|---|---|---|---|---|---|---|
| binary | 4 | 50 | 0.592 | 0.791 | 0.356 | 0.289 | 0.044 | 0.043 | 0.008 | 0.044 | 0.050 |
| binary | 4 | 200 | 0.555 | 0.567 | 0.416 | 0.416 | 0.040 | 0.040 | 0.009 | 0.040 | 0.050 |
| binary | 4 | 1,000 | 0.556 | 0.300 | 0.418 | 0.418 | 0.047 | 0.047 | 0.009 | 0.047 | 0.048 |
| fuzzy | 4 | 50 | 0.920 | 0.933 | 0.400 | 0.313 | 0.048 | 0.045 | 0.009 | 0.048 | 0.049 |
| fuzzy | 4 | 200 | 0.855 | 0.732 | 0.434 | 0.434 | 0.039 | 0.039 | 0.008 | 0.039 | 0.047 |
| fuzzy | 4 | 1,000 | 0.795 | 0.354 | 0.437 | 0.437 | 0.049 | 0.049 | 0.010 | 0.049 | 0.049 |
| binary | 8 | 50 | 0.696 | 0.933 | 0.446 | 0.011 | 0.038 | 0.044 | 0.004 | 0.038 | 0.052 |
| binary | 8 | 200 | 0.629 | 0.781 | 0.643 | 0.284 | 0.045 | 0.044 | 0.002 | 0.045 | 0.049 |
| binary | 8 | 1,000 | 0.573 | 0.500 | 0.774 | 0.753 | 0.045 | 0.046 | 0.003 | 0.045 | 0.049 |
| fuzzy | 8 | 50 | 1.000 | 0.993 | 0.482 | 0.008 | 0.035 | 0.034 | 0.003 | 0.035 | 0.046 |
| fuzzy | 8 | 200 | 1.000 | 0.983 | 0.778 | 0.340 | 0.044 | 0.042 | 0.002 | 0.044 | 0.049 |
| fuzzy | 8 | 1,000 | 1.000 | 0.789 | 0.858 | 0.837 | 0.042 | 0.042 | 0.000 | 0.042 | 0.050 |

**Table S13. FDR of permutation rules by sample size, fuzzy DGP (E12, 300 data sets per cell, mean over three saturation levels).**

| Conditions | N | Permutation | Perm., two-stage | Perm., BH | Perm., step-down max-T | adj ≥ 0.20 and $p < 0.05$ | adj ≥ 0.30 and $p < 0.05$ |
|---|---|---|---|---|---|---|---|
| 6 | 200 | 0.051 | 0.052 | 0.022 | 0.003 | 0.042 | 0.025 |
| 6 | 1,000 | 0.089 | 0.089 | 0.049 | 0.009 | 0.017 | 0.001 |
| 6 | 2,000 | 0.136 | 0.136 | 0.088 | 0.022 | 0.004 | 0.000 |
| 8 | 200 | 0.068 | 0.078 | 0.038 | 0.004 | 0.064 | 0.046 |
| 8 | 1,000 | 0.147 | 0.147 | 0.091 | 0.012 | 0.058 | 0.021 |
| 8 | 2,000 | 0.203 | 0.203 | 0.154 | 0.032 | 0.044 | 0.006 |

*FDR is the mean over the data sets in which at least one row was judged sufficient (positive FDR; Section 4.3 of the article). A saturation level at which no row was judged sufficient in any data set enters the mean over the three levels with an FDR of 0.*

**Table S14. Design factors crossed at random (E14, 1,500 designs, 100 data sets each).** Panel A: for each rule, the number of designs in which its FDR is defined (it coded some row in at least one data set), the share of those with FDR at most 0.05, the median FDR, the mean recall, and the number of designs inside the window. Panels B to D: share of designs with FDR at most 0.05, by level of one factor.

*Panel A. All designs*

| Rule | Designs with FDR defined | Share with FDR ≤ 0.05 | Median FDR | Mean recall | Designs in window |
|---|---|---|---|---|---|
| Fixed 0.80 | 1326 | 0.15 | 0.497 | 0.72 | 28 |
| Fixed 0.80, rows with ≥ 3 cases | 1274 | 0.24 | 0.450 | 0.35 | 18 |
| Fixed + PRI ≥ 0.70 | 1184 | 0.22 | 0.451 | 0.62 | 32 |
| adj ≥ 0.10 | 1500 | 0.19 | 0.274 | 0.75 | 107 |
| adj ≥ 0.10 and permutation | 1400 | 0.54 | 0.038 | 0.40 | 126 |
| adj ≥ 0.20 and permutation | 1362 | 0.58 | 0.028 | 0.35 | 122 |
| Permutation | 1400 | 0.52 | 0.044 | 0.42 | 120 |
| Permutation, rows with ≥ 3 cases | 1397 | 0.60 | 0.019 | 0.27 | 104 |

| Rule | Designs with FDR defined | Share with FDR ≤ 0.05 | Median FDR | Mean recall | Designs in window |
| --- | --- | --- | --- | --- | --- |
| Permutation, BH | 948 | 0.52 | 0.045 | 0.26 | 103 |
| Permutation, BH, rows with ≥ 3 cases | 1197 | 0.67 | 0.006 | 0.20 | 90 |
| Step-down max-T | 1380 | 0.73 | 0.001 | 0.26 | 94 |
| Step-down max-T, rows with ≥ 3 cases | 1378 | 0.75 | 0.000 | 0.20 | 81 |
| Permutation, two-stage | 1380 | 0.53 | 0.039 | 0.38 | 118 |
| Permutation, two-stage, rows with ≥ 3 cases | 1378 | 0.62 | 0.014 | 0.25 | 103 |

*Panel B. By marginal distribution of the conditions*

| Level | Permutation | Perm., two-stage | Perm., two-stage, ≥ 3 cases | Perm., BH, ≥ 3 cases | Step-down max-T |
| --- | --- | --- | --- | --- | --- |
| Beta(1, 1) | 0.67 | 0.68 | 0.78 | 0.85 | 0.93 |
| Beta(2, 2) | 0.54 | 0.55 | 0.69 | 0.77 | 0.86 |
| Beta(2, 5) | 0.06 | 0.07 | 0.15 | 0.22 | 0.24 |
| Beta(5, 2) | 0.75 | 0.76 | 0.78 | 0.78 | 0.83 |

*Panel C. By causal structure*

| Level | Permutation | Perm., two-stage | Perm., two-stage, ≥ 3 cases | Perm., BH, ≥ 3 cases | Step-down max-T |
| --- | --- | --- | --- | --- | --- |
| A | 0.17 | 0.19 | 0.29 | 0.44 | 0.54 |
| B | 0.63 | 0.62 | 0.74 | 0.76 | 0.81 |
| C | 0.65 | 0.66 | 0.76 | 0.81 | 0.84 |
| D | 0.65 | 0.66 | 0.70 | 0.69 | 0.75 |

*Panel D. By correlation between conditions*

| Level | Permutation | Perm., two-stage | Perm., two-stage, ≥ 3 cases | Perm., BH, ≥ 3 cases | Step-down max-T |
| --- | --- | --- | --- | --- | --- |
| 0 | 0.57 | 0.58 | 0.69 | 0.77 | 0.81 |
| 0.3 | 0.57 | 0.59 | 0.66 | 0.69 | 0.75 |
| 0.6 | 0.42 | 0.42 | 0.50 | 0.54 | 0.64 |

**Table S15. Shape of the condition distribution (E20, 24 cells per distribution, 500 data sets per cell).** Structure B; $N = 50$ and 200; saturation levels 1, 3, 5, 7, 9 and 11; binary and fuzzy processes. Number of cells inside the window, and the recall and FDR of the two-stage test at $N = 200$ (mean over saturation levels).

| Condition distribution | Window: fixed 0.80 | Window: permutation | Window: two-stage | Two-stage recall, binary | Two-stage recall, fuzzy | Two-stage FDR, binary | Two-stage FDR, fuzzy |
| --- | --- | --- | --- | --- | --- | --- | --- |
| Beta(1, 1) | 0 | 10 | 9 | 0.61 | 0.99 | 0.008 | 0.009 |
| Beta(2, 2) | 0 | 8 | 8 | 0.47 | 0.95 | 0.019 | 0.014 |
| Beta(5, 5) | 0 | 4 | 4 | 0.39 | 0.74 | 0.036 | 0.018 |
| Beta(10, 10) | 0 | 3 | 3 | 0.36 | 0.58 | 0.104 | 0.027 |
| Beta(2, 5) | 0 | 0 | 0 | 0.38 | 0.88 | 0.127 | 0.280 |
| Beta(5, 2) | 0 | 0 | 0 | 0.23 | 0.32 | 0.005 | 0.001 |

**Table S16. Small-sample designs (E16, 500 data sets per cell, mean over saturation levels 3, 5, 7 and 9).** FDR is the share of false rows among the rows coded sufficient; “Opens” is the share of data sets in which the first stage of the two-stage test opened.

| DGP | Conditions | N | Cases per row | Fixed FDR | Gap FDR | Perm. FDR | Perm. recall | Two-stage FDR | Two-stage recall | Opens |
| --- | --- | --- | --- | --- | --- | --- | --- | --- | --- | --- |
| binary | 4 | 15 | 1.5 | 0.42 | 0.42 | 0.17 | 0.15 | 0.16 | 0.04 | 0.08 |
| binary | 4 | 20 | 1.7 | 0.43 | 0.43 | 0.10 | 0.17 | 0.18 | 0.06 | 0.11 |
| binary | 4 | 30 | 2.2 | 0.44 | 0.44 | 0.07 | 0.20 | 0.06 | 0.08 | 0.15 |
| binary | 4 | 40 | 2.7 | 0.43 | 0.44 | 0.08 | 0.24 | 0.10 | 0.11 | 0.21 |
| binary | 4 | 60 | 3.8 | 0.43 | 0.44 | 0.03 | 0.33 | 0.03 | 0.19 | 0.35 |

| DGP | Conditions | N | Cases per row | Fixed FDR | Gap FDR | Perm. FDR | Perm. recall | Two-stage FDR | Two-stage recall | Opens |
|---|---|---|---|---|---|---|---|---|---|---|
| binary | 4 | 80 | 5.0 | 0.41 | 0.44 | 0.03 | 0.42 | 0.04 | 0.27 | 0.45 |
| binary | 5 | 15 | 1.2 | 0.44 | 0.44 | 0.19 | 0.11 | 0.17 | 0.03 | 0.07 |
| binary | 5 | 20 | 1.3 | 0.45 | 0.45 | 0.08 | 0.13 | 0.09 | 0.04 | 0.08 |
| binary | 5 | 30 | 1.5 | 0.45 | 0.46 | 0.14 | 0.15 | 0.06 | 0.05 | 0.10 |
| binary | 5 | 40 | 1.7 | 0.46 | 0.46 | 0.10 | 0.18 | 0.12 | 0.07 | 0.14 |
| binary | 5 | 60 | 2.2 | 0.46 | 0.46 | 0.11 | 0.21 | 0.13 | 0.10 | 0.20 |
| binary | 5 | 80 | 2.7 | 0.46 | 0.47 | 0.06 | 0.26 | 0.07 | 0.13 | 0.26 |
| binary | 6 | 15 | 1.1 | 0.46 | 0.46 | 0.14 | 0.09 | 0.11 | 0.03 | 0.05 |
| binary | 6 | 20 | 1.2 | 0.46 | 0.46 | 0.20 | 0.11 | 0.20 | 0.03 | 0.06 |
| binary | 6 | 30 | 1.2 | 0.47 | 0.46 | 0.14 | 0.13 | 0.19 | 0.04 | 0.09 |
| binary | 6 | 40 | 1.3 | 0.48 | 0.48 | 0.12 | 0.15 | 0.17 | 0.05 | 0.10 |
| binary | 6 | 60 | 1.5 | 0.47 | 0.48 | 0.12 | 0.17 | 0.13 | 0.07 | 0.13 |
| binary | 6 | 80 | 1.7 | 0.48 | 0.48 | 0.10 | 0.20 | 0.13 | 0.09 | 0.18 |
| binary | 7 | 15 | 1.1 | 0.46 | 0.45 | 0.13 | 0.09 | 0.08 | 0.02 | 0.04 |
| binary | 7 | 20 | 1.1 | 0.47 | 0.46 | 0.10 | 0.10 | 0.10 | 0.03 | 0.05 |
| binary | 7 | 30 | 1.1 | 0.48 | 0.48 | 0.34 | 0.11 | 0.11 | 0.03 | 0.07 |
| binary | 7 | 40 | 1.2 | 0.49 | 0.48 | 0.33 | 0.11 | 0.12 | 0.03 | 0.07 |
| binary | 7 | 60 | 1.3 | 0.48 | 0.49 | 0.16 | 0.15 | 0.32 | 0.05 | 0.11 |
| binary | 7 | 80 | 1.3 | 0.48 | 0.48 | 0.14 | 0.16 | 0.17 | 0.06 | 0.12 |
| fuzzy | 4 | 15 | 1.5 | 0.52 | 0.52 | 0.03 | 0.26 | 0.03 | 0.11 | 0.18 |
| fuzzy | 4 | 20 | 1.7 | 0.54 | 0.54 | 0.02 | 0.32 | 0.03 | 0.16 | 0.28 |
| fuzzy | 4 | 30 | 2.2 | 0.55 | 0.56 | 0.03 | 0.44 | 0.03 | 0.27 | 0.45 |
| fuzzy | 4 | 40 | 2.7 | 0.56 | 0.56 | 0.02 | 0.54 | 0.03 | 0.38 | 0.60 |
| fuzzy | 4 | 60 | 3.8 | 0.56 | 0.57 | 0.02 | 0.70 | 0.02 | 0.61 | 0.82 |
| fuzzy | 4 | 80 | 5.0 | 0.56 | 0.57 | 0.02 | 0.81 | 0.02 | 0.77 | 0.93 |
| fuzzy | 5 | 15 | 1.2 | 0.55 | 0.54 | 0.07 | 0.19 | 0.04 | 0.07 | 0.12 |
| fuzzy | 5 | 20 | 1.3 | 0.57 | 0.56 | 0.04 | 0.23 | 0.05 | 0.09 | 0.17 |
| fuzzy | 5 | 30 | 1.5 | 0.58 | 0.58 | 0.04 | 0.31 | 0.04 | 0.15 | 0.27 |
| fuzzy | 5 | 40 | 1.7 | 0.59 | 0.59 | 0.03 | 0.38 | 0.04 | 0.23 | 0.40 |
| fuzzy | 5 | 60 | 2.2 | 0.60 | 0.61 | 0.04 | 0.49 | 0.04 | 0.36 | 0.58 |
| fuzzy | 5 | 80 | 2.7 | 0.61 | 0.62 | 0.03 | 0.61 | 0.04 | 0.50 | 0.73 |
| fuzzy | 6 | 15 | 1.1 | 0.57 | 0.55 | 0.05 | 0.16 | 0.04 | 0.05 | 0.10 |
| fuzzy | 6 | 20 | 1.2 | 0.59 | 0.58 | 0.04 | 0.20 | 0.03 | 0.07 | 0.13 |
| fuzzy | 6 | 30 | 1.2 | 0.60 | 0.60 | 0.04 | 0.25 | 0.04 | 0.11 | 0.21 |
| fuzzy | 6 | 40 | 1.3 | 0.61 | 0.61 | 0.05 | 0.30 | 0.04 | 0.15 | 0.27 |
| fuzzy | 6 | 60 | 1.5 | 0.62 | 0.62 | 0.05 | 0.38 | 0.05 | 0.23 | 0.39 |
| fuzzy | 6 | 80 | 1.7 | 0.62 | 0.63 | 0.05 | 0.46 | 0.05 | 0.32 | 0.54 |
| fuzzy | 7 | 15 | 1.1 | 0.58 | 0.57 | 0.04 | 0.12 | 0.03 | 0.04 | 0.08 |
| fuzzy | 7 | 20 | 1.1 | 0.60 | 0.59 | 0.06 | 0.15 | 0.07 | 0.05 | 0.11 |
| fuzzy | 7 | 30 | 1.1 | 0.61 | 0.61 | 0.07 | 0.20 | 0.09 | 0.08 | 0.15 |
| fuzzy | 7 | 40 | 1.2 | 0.62 | 0.62 | 0.07 | 0.25 | 0.11 | 0.10 | 0.19 |
| fuzzy | 7 | 60 | 1.2 | 0.62 | 0.62 | 0.05 | 0.30 | 0.06 | 0.16 | 0.28 |
| fuzzy | 7 | 80 | 1.3 | 0.62 | 0.62 | 0.06 | 0.37 | 0.06 | 0.23 | 0.40 |

**Table S17. Small samples, data without structure (E17, 500 data sets per cell, mean over saturation levels 3, 5, 7 and 9).** Share of data sets in which a rule codes at least one row as sufficient. Every such row is a false discovery.

| DGP | Conditions | N | Fixed 0.80 | Fixed + PRI $\geq$ 0.70 | Gap | Permutation | Perm., BH, $\geq 3$ cases | Step-down max-T | Two-stage |
|---|---|---|---|---|---|---|---|---|---|
| binary | 4 | 15 | 0.820 | 0.653 | 0.882 | 0.196 | 0.033 | 0.036 | 0.036 |
| binary | 4 | 20 | 0.800 | 0.640 | 0.871 | 0.244 | 0.039 | 0.038 | 0.038 |
| binary | 4 | 30 | 0.781 | 0.606 | 0.861 | 0.284 | 0.025 | 0.029 | 0.029 |
| binary | 4 | 40 | 0.766 | 0.602 | 0.829 | 0.307 | 0.026 | 0.036 | 0.036 |
| binary | 4 | 60 | 0.757 | 0.567 | 0.809 | 0.350 | 0.007 | 0.035 | 0.035 |
| binary | 4 | 80 | 0.748 | 0.547 | 0.804 | 0.402 | 0.009 | 0.044 | 0.044 |
| binary | 5 | 15 | 0.843 | 0.679 | 0.898 | 0.220 | 0.044 | 0.026 | 0.026 |
| binary | 5 | 20 | 0.836 | 0.666 | 0.892 | 0.261 | 0.040 | 0.032 | 0.032 |
| binary | 5 | 30 | 0.820 | 0.637 | 0.898 | 0.309 | 0.029 | 0.032 | 0.032 |
| binary | 5 | 40 | 0.800 | 0.629 | 0.879 | 0.333 | 0.031 | 0.043 | 0.043 |
| binary | 5 | 60 | 0.780 | 0.597 | 0.866 | 0.387 | 0.022 | 0.041 | 0.041 |
| binary | 5 | 80 | 0.766 | 0.577 | 0.838 | 0.414 | 0.008 | 0.042 | 0.042 |
| binary | 6 | 15 | 0.863 | 0.695 | 0.918 | 0.224 | 0.015 | 0.026 | 0.026 |
| binary | 6 | 20 | 0.864 | 0.676 | 0.922 | 0.262 | 0.032 | 0.042 | 0.042 |

| DGP | Conditions | N | Fixed 0.80 | Fixed + PRI ≥ 0.70 | Gap | Permutation | Perm., BH, ≥ 3 cases | Step-down max-T | Two-stage |
|---|---|---|---|---|---|---|---|---|---|
| binary | 6 | 30 | 0.841 | 0.657 | 0.910 | 0.333 | 0.036 | 0.030 | 0.030 |
| binary | 6 | 40 | 0.839 | 0.649 | 0.922 | 0.386 | 0.032 | 0.037 | 0.037 |
| binary | 6 | 60 | 0.806 | 0.618 | 0.901 | 0.401 | 0.031 | 0.033 | 0.033 |
| binary | 6 | 80 | 0.781 | 0.600 | 0.885 | 0.431 | 0.023 | 0.040 | 0.040 |
| binary | 7 | 15 | 0.889 | 0.705 | 0.942 | 0.201 | 0.045 | 0.028 | 0.028 |
| binary | 7 | 20 | 0.871 | 0.696 | 0.935 | 0.257 | 0.025 | 0.031 | 0.031 |
| binary | 7 | 30 | 0.857 | 0.673 | 0.928 | 0.322 | 0.033 | 0.030 | 0.030 |
| binary | 7 | 40 | 0.850 | 0.668 | 0.929 | 0.377 | 0.035 | 0.034 | 0.034 |
| binary | 7 | 60 | 0.838 | 0.648 | 0.922 | 0.427 | 0.039 | 0.032 | 0.032 |
| binary | 7 | 80 | 0.814 | 0.633 | 0.924 | 0.470 | 0.035 | 0.036 | 0.036 |
| fuzzy | 4 | 15 | 0.977 | 0.686 | 0.994 | 0.228 | 0.033 | 0.026 | 0.026 |
| fuzzy | 4 | 20 | 0.984 | 0.667 | 1.000 | 0.267 | 0.029 | 0.030 | 0.030 |
| fuzzy | 4 | 30 | 0.990 | 0.616 | 0.998 | 0.330 | 0.036 | 0.047 | 0.047 |
| fuzzy | 4 | 40 | 0.993 | 0.588 | 1.000 | 0.359 | 0.028 | 0.044 | 0.044 |
| fuzzy | 4 | 60 | 0.994 | 0.548 | 1.000 | 0.432 | 0.005 | 0.044 | 0.044 |
| fuzzy | 4 | 80 | 0.996 | 0.535 | 1.000 | 0.447 | 0.006 | 0.046 | 0.046 |
| fuzzy | 5 | 15 | 0.992 | 0.742 | 0.998 | 0.215 | 0.028 | 0.028 | 0.028 |
| fuzzy | 5 | 20 | 0.998 | 0.710 | 1.000 | 0.258 | 0.031 | 0.033 | 0.033 |
| fuzzy | 5 | 30 | 0.998 | 0.667 | 1.000 | 0.344 | 0.029 | 0.035 | 0.035 |
| fuzzy | 5 | 40 | 1.000 | 0.641 | 1.000 | 0.388 | 0.024 | 0.038 | 0.038 |
| fuzzy | 5 | 60 | 1.000 | 0.614 | 1.000 | 0.470 | 0.018 | 0.038 | 0.038 |
| fuzzy | 5 | 80 | 1.000 | 0.579 | 1.000 | 0.561 | 0.007 | 0.049 | 0.049 |
| fuzzy | 6 | 15 | 0.997 | 0.795 | 1.000 | 0.201 | 0.029 | 0.031 | 0.031 |
| fuzzy | 6 | 20 | 0.998 | 0.763 | 1.000 | 0.274 | 0.045 | 0.032 | 0.032 |
| fuzzy | 6 | 30 | 1.000 | 0.717 | 1.000 | 0.347 | 0.033 | 0.037 | 0.037 |
| fuzzy | 6 | 40 | 1.000 | 0.679 | 1.000 | 0.406 | 0.029 | 0.036 | 0.036 |
| fuzzy | 6 | 60 | 1.000 | 0.634 | 1.000 | 0.491 | 0.028 | 0.050 | 0.050 |
| fuzzy | 6 | 80 | 1.000 | 0.622 | 1.000 | 0.585 | 0.026 | 0.044 | 0.044 |
| fuzzy | 7 | 15 | 1.000 | 0.835 | 1.000 | 0.209 | 0.084 | 0.029 | 0.029 |
| fuzzy | 7 | 20 | 1.000 | 0.800 | 1.000 | 0.261 | 0.049 | 0.033 | 0.033 |
| fuzzy | 7 | 30 | 1.000 | 0.754 | 1.000 | 0.354 | 0.032 | 0.033 | 0.033 |
| fuzzy | 7 | 40 | 1.000 | 0.717 | 1.000 | 0.405 | 0.044 | 0.036 | 0.036 |
| fuzzy | 7 | 60 | 1.000 | 0.680 | 1.000 | 0.481 | 0.035 | 0.036 | 0.036 |
| fuzzy | 7 | 80 | 1.000 | 0.659 | 1.000 | 0.555 | 0.029 | 0.041 | 0.041 |

**Table S18. Solutions in small samples (E19, 200 data sets per cell, mean over saturation levels 3, 5 and 7).** “Sol.” is the share of data sets in which a non-tautological solution was reported, “taut.” the share in which the solution was a tautology, and “corr.” the share of reported solutions that contain no false corner. When there are several solutions, values are averaged over the model space, and a tautology counts as an incorrect solution (values for the best model are given in Section S6.1). The uncorrected permutation test and the two-stage test never returned a tautology.

*Panel A. Data without structure (every reported solution is false)*

| DGP | Conditions | N | Fixed 0.80 (sol. / taut.) | Fixed + PRI ≥ 0.70 (sol. / taut.) | Gap (sol. / taut.) | Permutation (sol. / taut.) | Two-stage (sol. / taut.) |
|---|---|---|---|---|---|---|---|
| binary | 4 | 20 | 0.38 / 0.35 | 0.37 / 0.13 | 0.32 / 0.50 | 0.32 / 0.00 | 0.04 / 0.00 |
| binary | 4 | 30 | 0.31 / 0.38 | 0.30 / 0.18 | 0.25 / 0.54 | 0.36 / 0.00 | 0.05 / 0.00 |
| binary | 4 | 60 | 0.26 / 0.42 | 0.21 / 0.21 | 0.18 / 0.58 | 0.45 / 0.00 | 0.05 / 0.00 |
| binary | 6 | 20 | 0.43 / 0.39 | 0.44 / 0.13 | 0.36 / 0.55 | 0.35 / 0.00 | 0.05 / 0.00 |
| binary | 6 | 30 | 0.36 / 0.45 | 0.35 / 0.19 | 0.33 / 0.57 | 0.45 / 0.00 | 0.05 / 0.00 |
| binary | 6 | 60 | 0.21 / 0.53 | 0.22 / 0.27 | 0.20 / 0.66 | 0.53 / 0.00 | 0.05 / 0.00 |
| fuzzy | 4 | 20 | 0.42 / 0.55 | 0.51 / 0.02 | 0.26 / 0.74 | 0.36 / 0.00 | 0.04 / 0.00 |
| fuzzy | 4 | 30 | 0.39 / 0.59 | 0.45 / 0.02 | 0.22 / 0.78 | 0.40 / 0.00 | 0.04 / 0.00 |
| fuzzy | 4 | 60 | 0.31 / 0.69 | 0.39 / 0.02 | 0.10 / 0.90 | 0.45 / 0.00 | 0.04 / 0.00 |
| fuzzy | 6 | 20 | 0.36 / 0.64 | 0.64 / 0.01 | 0.13 / 0.87 | 0.34 / 0.00 | 0.04 / 0.00 |
| fuzzy | 6 | 30 | 0.28 / 0.72 | 0.62 / 0.01 | 0.09 / 0.91 | 0.48 / 0.00 | 0.05 / 0.00 |
| fuzzy | 6 | 60 | 0.16 / 0.84 | 0.51 / 0.03 | 0.01 / 0.99 | 0.63 / 0.00 | 0.04 / 0.00 |

*Panel B. Data with structure*

| DGP | Conditions | N | Fixed 0.80 (sol. / taut. / corr.) | Fixed + PRI ≥ 0.70 (sol. / taut. / corr.) | Gap (sol. / taut. / corr.) | Permutation (sol. / taut. / corr.) | Two-stage (sol. / taut. / corr.) |
| --- | --- | --- | --- | --- | --- | --- | --- |
| binary | 4 | 20 | 0.44 / 0.32 / 0.15 | 0.49 / 0.10 / 0.20 | 0.39 / 0.47 / 0.18 | 0.52 / 0.00 / 0.53 | 0.13 / 0.00 / 0.54 |
| binary | 4 | 30 | 0.40 / 0.36 / 0.20 | 0.46 / 0.11 / 0.29 | 0.38 / 0.48 / 0.22 | 0.69 / 0.00 / 0.65 | 0.20 / 0.00 / 0.61 |
| binary | 4 | 60 | 0.34 / 0.38 / 0.30 | 0.42 / 0.14 / 0.41 | 0.31 / 0.53 / 0.32 | 0.89 / 0.00 / 0.86 | 0.41 / 0.00 / 0.79 |
| binary | 6 | 20 | 0.45 / 0.39 / 0.04 | 0.50 / 0.10 / 0.16 | 0.40 / 0.51 / 0.07 | 0.45 / 0.00 / 0.23 | 0.06 / 0.00 / 0.20 |
| binary | 6 | 30 | 0.38 / 0.42 / 0.07 | 0.46 / 0.13 / 0.09 | 0.36 / 0.55 / 0.09 | 0.64 / 0.00 / 0.26 | 0.12 / 0.00 / 0.25 |
| binary | 6 | 60 | 0.31 / 0.47 / 0.13 | 0.36 / 0.21 / 0.16 | 0.30 / 0.64 / 0.13 | 0.76 / 0.00 / 0.40 | 0.16 / 0.00 / 0.21 |
| fuzzy | 4 | 20 | 0.53 / 0.47 / 0.03 | 0.73 / 0.00 / 0.38 | 0.32 / 0.68 / 0.06 | 0.82 / 0.00 / 0.56 | 0.34 / 0.00 / 0.54 |
| fuzzy | 4 | 30 | 0.48 / 0.52 / 0.02 | 0.69 / 0.00 / 0.48 | 0.29 / 0.71 / 0.06 | 0.94 / 0.00 / 0.69 | 0.49 / 0.00 / 0.66 |
| fuzzy | 4 | 60 | 0.40 / 0.60 / 0.01 | 0.65 / 0.00 / 0.69 | 0.21 / 0.79 / 0.06 | 1.00 / 0.00 / 0.86 | 0.88 / 0.00 / 0.85 |
| fuzzy | 6 | 20 | 0.40 / 0.60 / 0.00 | 0.78 / 0.00 / 0.16 | 0.19 / 0.81 / 0.02 | 0.61 / 0.00 / 0.30 | 0.18 / 0.00 / 0.32 |
| fuzzy | 6 | 30 | 0.30 / 0.70 / 0.00 | 0.73 / 0.01 / 0.19 | 0.10 / 0.90 / 0.01 | 0.84 / 0.00 / 0.28 | 0.26 / 0.00 / 0.22 |
| fuzzy | 6 | 60 | 0.22 / 0.78 / 0.00 | 0.68 / 0.00 / 0.33 | 0.03 / 0.97 / 0.00 | 0.97 / 0.00 / 0.31 | 0.47 / 0.00 / 0.25 |

**Table S19. Worked example: the thirteen observed truth table rows (N = 30, structure B, seed_of(12, 1, 1)).** Permutation p values from 9,999 permutations; the step-down max-T p is adjusted over the thirteen rows. Under the two-stage rule the first stage opens (smallest max-T p 0.014), and the rows with uncorrected p below 0.05 are coded sufficient.

| Row | True row | Cases | Consistency | $E_0$ | Permutation p | Step-down max-T p | Passes 0.80 | Two-stage rule |
| --- | --- | --- | --- | --- | --- | --- | --- | --- |
| X1·X2·X3·X4 | yes | 3 | 0.988 | 0.942 | 0.0092 | 0.0143 | yes | sufficient |
| X1·¬X2·X3·X4 | yes | 2 | 1.000 | 0.967 | 0.0120 | 0.0929 | yes | sufficient |
| X1·¬X2·¬X3·X4 | yes | 3 | 1.000 | 0.970 | 0.0256 | 0.1452 | yes | sufficient |
| X1·¬X2·X3·¬X4 | yes | 1 | 1.000 | 0.978 | 0.0531 | 0.4597 | yes | – |
| X1·X2·¬X3·X4 | no | 4 | 0.982 | 0.955 | 0.0616 | 0.3945 | yes | – |
| ¬X1·X2·¬X3·X4 | no | 1 | 0.987 | 0.977 | 0.2590 | 0.8913 | yes | – |
| ¬X1·¬X2·X3·X4 | no | 3 | 0.981 | 0.974 | 0.3669 | 0.9575 | yes | – |
| ¬X1·¬X2·¬X3·X4 | no | 2 | 0.964 | 0.960 | 0.4485 | 0.9680 | yes | – |
| ¬X1·X2·X3·¬X4 | no | 1 | 0.973 | 0.974 | 0.5331 | 0.9702 | yes | – |
| X1·X2·X3·¬X4 | no | 3 | 0.952 | 0.967 | 0.8125 | 0.9987 | yes | – |
| ¬X1·¬X2·¬X3·¬X4 | no | 3 | 0.944 | 0.967 | 0.8659 | 0.9987 | yes | – |
| ¬X1·X2·¬X3·¬X4 | no | 1 | 0.948 | 0.980 | 0.9886 | 0.9987 | yes | – |
| X1·X2·¬X3·¬X4 | no | 3 | 0.917 | 0.963 | 0.9957 | 0.9987 | yes | – |

**Table S20. All observed rows of the data of Schneider, Schulze-Bentrop, and Paunescu (2010) (N = 76, six conditions, 22 rows).** Ordered by consistency. Rows are written with the initials of the conditions, uppercase for presence and lowercase for absence (E employment protection, B collective bargaining, U university education, O occupational training, S stock market size, M cross-border mergers and acquisitions; for example, eBuoSm is $\neg EMP \wedge BARGAIN \wedge \neg UNI \wedge \neg OCCUP \wedge STOCK \wedge \neg MA$). p is the uncorrected permutation p, and max-T the step-down max-T p (adjusted over the 22 observed rows). “Cases” permutes the 76 cases, and “countries” permutes the blocks of four time points of the 19 countries (9,999 permutations each). The mean consistency under country-level reassignment differed from the null level by at most 0.073. “Two-stage” is the coding by the two-stage test with cases as the unit; with country-level permutation the first stage does not open. The top 18 rows pass the threshold of 0.80.

| Row | Cases | Consistency | $E_0$ | adj | PRI | p (cases) | max-T (cases) | p (countries) | max-T (countries) | Two-stage |
|---|---|---|---|---|---|---|---|---|---|---|
| eBuoSm | 1 | 0.982 | 0.923 | 0.76 | 0.911 | 0.139 | 0.806 | 0.031 | 0.231 | – |
| eBUoSM | 2 | 0.966 | 0.917 | 0.59 | 0.899 | 0.027 | 0.307 | 0.127 | 0.903 | sufficient |
| ebUOSM | 1 | 0.964 | 0.961 | 0.07 | 0.866 | 0.519 | 0.995 | 0.735 | 1.000 | – |
| EbUoSm | 4 | 0.951 | 0.866 | 0.63 | 0.875 | 0.075 | 0.652 | 0.257 | 0.978 | – |
| EBUOSm | 2 | 0.941 | 0.883 | 0.50 | 0.755 | 0.092 | 0.727 | 0.231 | 0.981 | – |
| EBUOSM | 7 | 0.941 | 0.836 | 0.64 | 0.860 | 0.005 | 0.032 | 0.154 | 0.938 | sufficient |
| eBUoSm | 1 | 0.930 | 0.910 | 0.23 | 0.714 | 0.334 | 0.977 | 0.274 | 0.985 | – |
| ebuOSM | 3 | 0.930 | 0.863 | 0.49 | 0.776 | 0.211 | 0.927 | 0.405 | 0.987 | – |
| EBUoSM | 4 | 0.929 | 0.875 | 0.43 | 0.796 | 0.103 | 0.727 | 0.422 | 0.995 | – |
| ebUoSm | 6 | 0.920 | 0.815 | 0.57 | 0.849 | 0.035 | 0.335 | 0.097 | 0.756 | sufficient |
| eBUOSM | 4 | 0.910 | 0.868 | 0.32 | 0.765 | 0.150 | 0.889 | 0.465 | 0.996 | – |
| eBUOsm | 1 | 0.900 | 0.930 | -0.43 | 0.333 | 0.750 | 1.000 | 0.600 | 1.000 | – |
| EBuOSM | 5 | 0.894 | 0.835 | 0.36 | 0.653 | 0.177 | 0.903 | 0.182 | 0.968 | – |
| EBUOsM | 1 | 0.883 | 0.920 | -0.47 | 0.267 | 0.810 | 1.000 | 0.794 | 1.000 | – |
| ebUoSM | 10 | 0.880 | 0.789 | 0.43 | 0.789 | 0.045 | 0.454 | 0.250 | 0.985 | sufficient |
| EBUOsm | 2 | 0.844 | 0.888 | -0.39 | 0.228 | 0.811 | 1.000 | 0.653 | 1.000 | – |
| EBuOSm | 2 | 0.835 | 0.862 | -0.20 | 0.297 | 0.681 | 1.000 | 0.686 | 1.000 | – |
| EBUosm | 1 | 0.824 | 0.885 | -0.53 | 0.214 | 0.853 | 1.000 | 0.723 | 1.000 | – |
| ebuosM | 1 | 0.787 | 0.922 | -1.72 | 0.316 | 0.977 | 1.000 | 0.950 | 1.000 | – |
| EBuosm | 4 | 0.742 | 0.833 | -0.54 | 0.115 | 0.931 | 1.000 | 0.616 | 1.000 | – |
| ebUosM | 2 | 0.662 | 0.865 | -1.51 | 0.158 | 1.000 | 1.000 | 0.974 | 1.000 | – |
| EBuOsm | 12 | 0.607 | 0.740 | -0.51 | 0.091 | 0.988 | 1.000 | 0.843 | 1.000 | – |

**Table S21. Application to fuzzy-set data from published studies included in the packages QCA and SetMethods (eleven analyses).** Panel A: data. “Data” is the name in the package. In analyses whose cases are grouped (country × time point and the like; see “Unit of cases”), the assumption of the permutation test that cases can be interchanged is weak (Section S6.15). Panel B: results. $E_0$ is the range of the null levels of the observed rows. “Sufficient at 0.80” is the number of rows coded sufficient at a threshold of 0.80, and “Of which $p \geq 0.05$” the number of those with p of 0.05 or more under the uncorrected permutation test (cases as the unit, 9,999 permutations). “First stage” is the smallest step-down max-T p of the two-stage test (it opens below 0.05), and “Two-stage” the number of rows coded sufficient by the two-stage test.

*Panel A. Data*

| Data | Source | Outcome | Unit of cases |
|---|---|---|---|
| PAYF (HL) | Paykani, Rafiey, and Sajjadi (2018) | high life expectancy | 131 countries |
| PAYF (LL) | Paykani, Rafiey, and Sajjadi (2018) | low life expectancy | 131 countries |
| SCHF | Schneider, Schulze-Bentrop, and Paunescu (2010) | export strength in high-technology industries | 19 countries × 4 time points |
| PENF | Pennings (2003) | constitutional control of the executive | 45 countries |
| THOF | Thomann (2015) | substantial customization in domestic implementation | 19 directives × 4 countries |
| VISF | Vis (2009) | unpopular reform | 25 governments in 4 countries |
| EMMF | Emmenegger (2011) | job security regulation | 19 countries |
| LIPF | Lipset (1959); Ragin (2009) | survival of democracy | 18 countries |
| NF | Nieuwbeerta (1995); Ragin (2008) | weak class voting | 12 countries |
| SAMF | Samford (2010) | trade liberalization | 61 country periods |
| CVF | Cebotari and Vink (2013) | ethnic minority protest | 29 ethnic minorities in 19 countries |

*Panel B. Results*

| Data | N | Conditions | Outcome mean | Observed rows | Median cases per row | $E_0$ | Rows with $E_0 > 0.80$ | Sufficient at 0.80 | Of which $p \geq 0.05$ | First stage | Two-stage |
|---|---|---|---|---|---|---|---|---|---|---|---|
| PAYF (HL) | 131 | 5 | 0.43 | 22 | 2 | 0.51–0.70 | 0 | 11 | 0 | 0.000 | 13 |
| PAYF (LL) | 131 | 5 | 0.57 | 22 | 2 | 0.64–0.81 | 6 | 20 | 1 | 0.000 | 19 |
| SCHF | 76 | 6 | 0.55 | 22 | 2 | 0.74–0.96 | 20 | 18 | 14 | 0.032 | 4 |
| PENF | 45 | 4 | 0.42 | 13 | 2 | 0.75–0.80 | 0 | 3 | 2 | 0.112 | 0 |
| THOF | 76 | 6 | 0.55 | 26 | 3 | 0.72–0.82 | 3 | 11 | 5 | 0.000 | 6 |
| VISF | 25 | 3 | 0.51 | 5 | 6 | 0.75–0.87 | 3 | 3 | 2 | 0.014 | 1 |
| EMMF | 19 | 6 | 0.53 | 13 | 1 | 0.63–0.80 | 1 | 7 | 6 | 0.066 | 0 |
| LIPF | 18 | 5 | 0.47 | 9 | 2 | 0.57–0.72 | 0 | 2 | 1 | 0.061 | 0 |
| NF | 12 | 4 | 0.57 | 8 | 1 | 0.76–0.82 | 5 | 4 | 2 | 0.026 | 2 |
| SAMF | 61 | 2 | 0.17 | 4 | 10 | 0.18–0.27 | 0 | 0 | 0 | 0.042 | 1 |
| CVF | 29 | 5 | 0.51 | 17 | 1 | 0.75–0.86 | 14 | 9 | 7 | 0.084 | 0 |

*“Median cases per row” is the median number of cases in the observed rows. Over the eleven analyses, the threshold of 0.80 codes 88 rows as sufficient, and 40 of them have p of 0.05 or more under the uncorrected permutation test. PAYF (LL) is the analysis of the negated outcome by Paykani, Rafiey, and Sajjadi (2018). With step-down max-T instead of the two-stage test, the numbers of rows coded sufficient are, from the top, 8, 16, 1, 0, 4, 1, 0, 0, 1, 1 and 0 (Section S6.15). In PENF, 16 of the 45 cases have a membership of exactly 0.5 in some condition*

*and belong to no row (as in QCA::truthTable). These cases still enter the computation of consistency and the null level with their partial memberships.*

# S3. Supplementary Figures

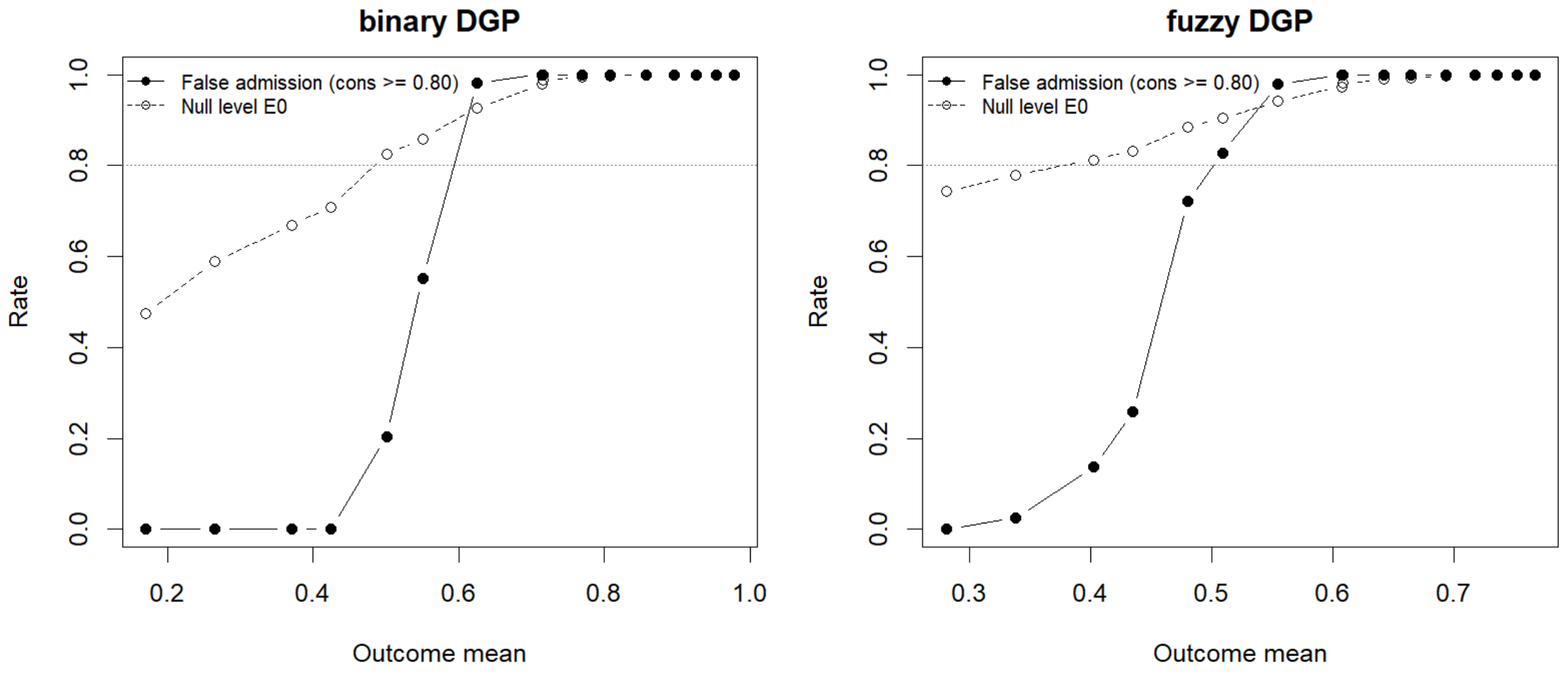

***Figure S1.*** *False admission rate of false conjunctive terms at 0.80 and mean null level of the sixteen corners, by outcome mean (E01). The dotted line marks 0.80.*

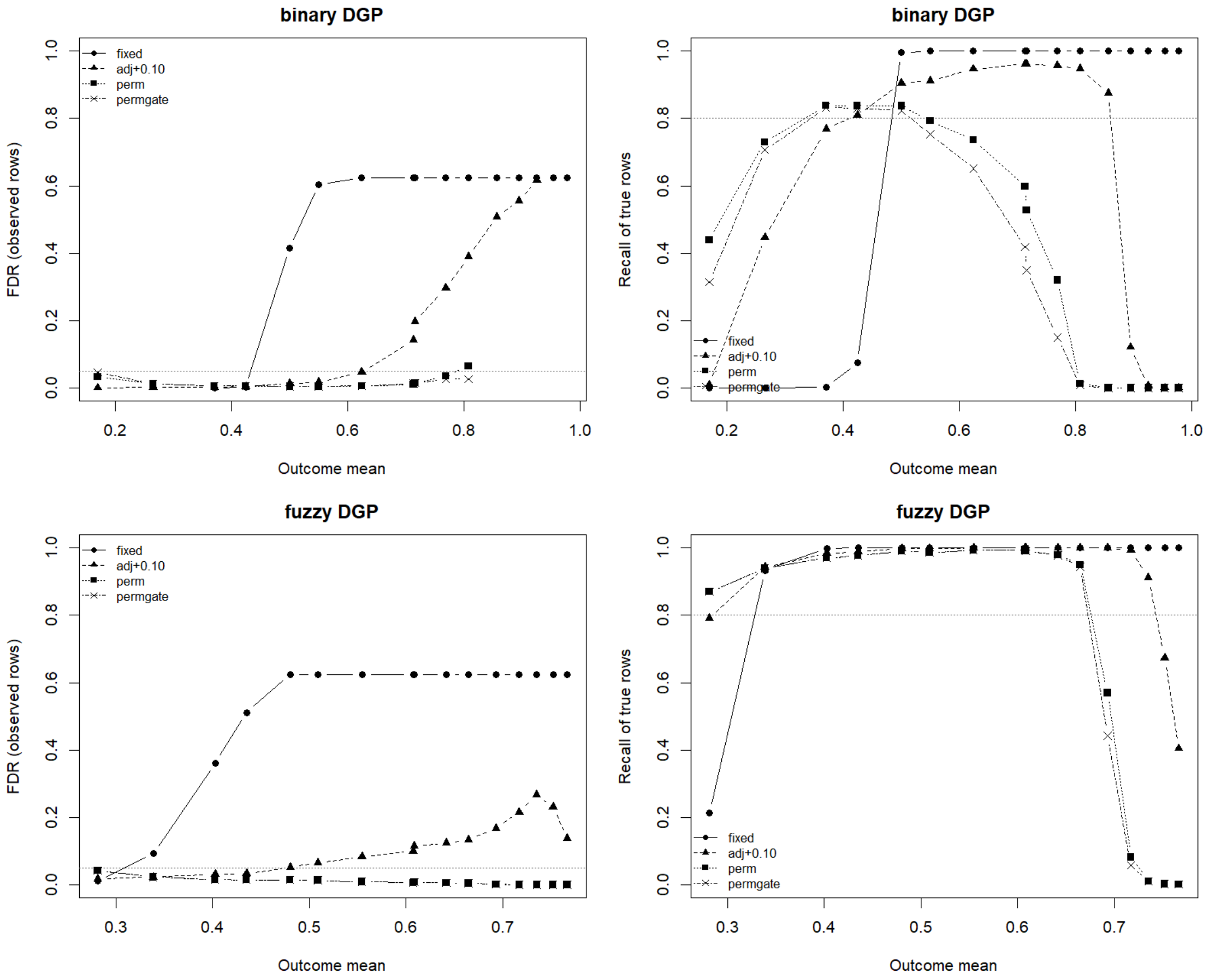

***Figure S2.*** *FDR (left) and recall (right) of truth table rows under the fixed threshold, chance-adjusted consistency at 0.10, the uncorrected permutation test and the two-stage permutation test, by outcome mean (E01). Dotted lines mark FDR 0.05 and recall 0.80. In the figure, the uncorrected permutation test is labeled “perm” and the two-stage test “permgate”.*

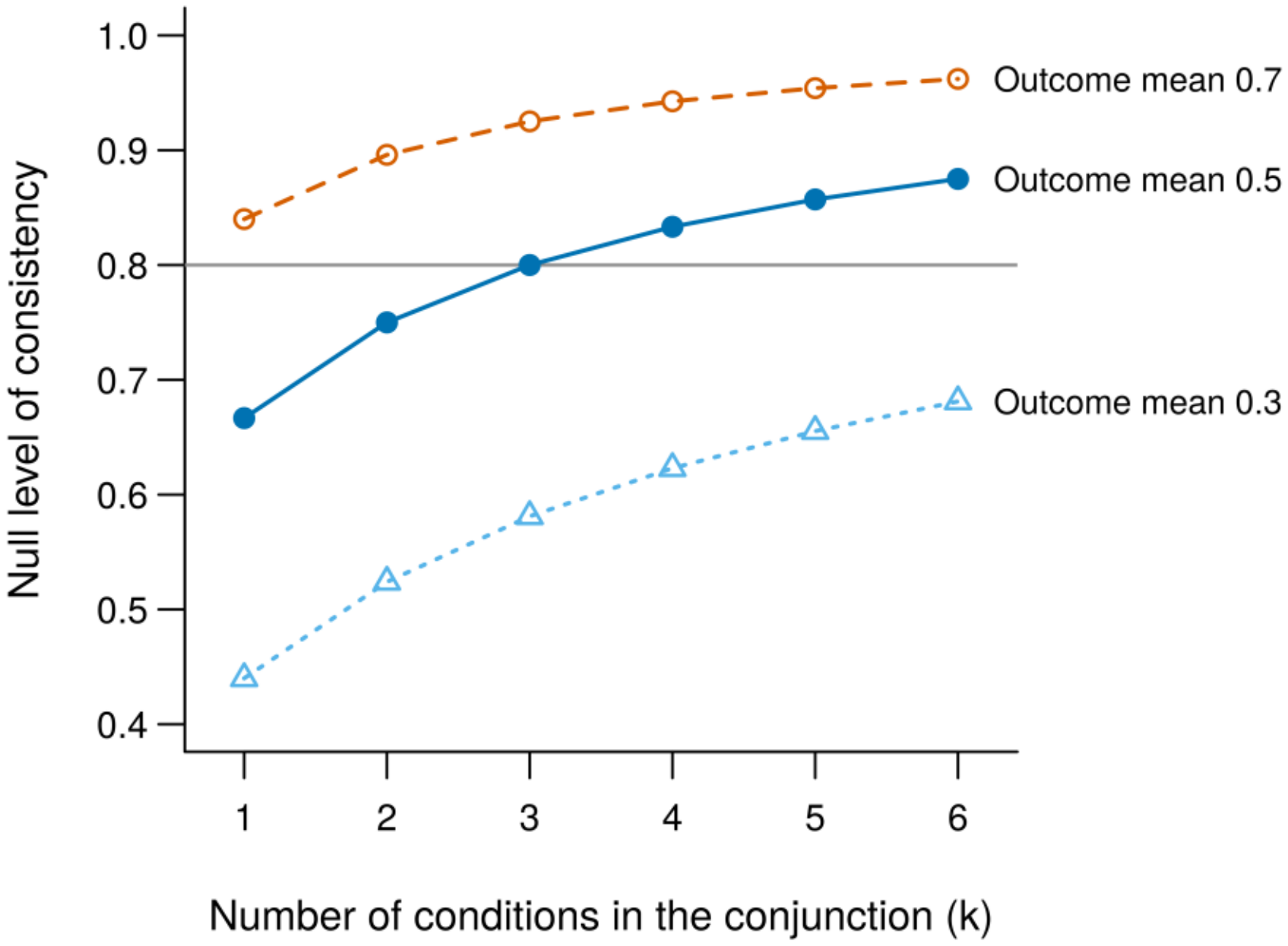

***Figure S3.*** *Null level of a conjunction of k conditions unrelated to the outcome, by outcome mean (Section 3.4 of the article). Large-sample values of $E_0$ from the formula of Section 3.2 of the article, with condition memberships independent and uniformly distributed on [0, 1] and outcome memberships drawn from a Beta distribution with mean 0.3, 0.5 or 0.7 (shape parameters summing to 2; a mean of 0.5 is the uniform case of Section 3.4). The horizontal line marks 0.80. The values are in figures/Figure_null_level_by_k_values.csv.*

# S4. Classification Trees for the Stress Test (E14)

Each tree classifies the designs of E14 in which a rule’s FDR is defined by whether that FDR exceeds 0.05 (“fail”) or not (“ok”), using the nine design factors (rpart, minimum terminal node of 20 designs, complexity 0.01). The trees describe where the rules fail; they are not used for inference. For each node the output gives the split, the number of designs, the number misclassified, the majority class and the shares of the two classes. x_shape is the marginal distribution of the conditions (the two parameters of the Beta distribution), structure the causal structure, rho the correlation between conditions, sat the saturation level, and y_model the data-generating process. In the program output, the two-stage test is named permgate.

*Tree for the two-stage permutation test*

```
Rule permgate: cells with FDR > 0.05 (fail) among the 1380 cells where FDR is defined
n= 1380

node), split, n, loss, yval, (yprob)
      * denotes terminal node

 1) root 1380 647 ok (0.53115942 0.46884058)
```

```
   2) x_shape=1,1,2,2,5,2 1076 364 ok (0.66171004 0.33828996)
     4) structure=B,C,D 797 150 ok (0.81179423 0.18820577)
       8) x_shape=5,2 274   6 ok (0.97810219 0.02189781) *
       9) x_shape=1,1,2,2 523 144 ok (0.72466539 0.27533461)
        18) rho< 0.45 344  64 ok (0.81395349 0.18604651) *
        19) rho>=0.45 179  80 ok (0.55307263 0.44692737)
          38) sat>=10.5 33   2 ok (0.93939394 0.06060606) *
          39) sat< 10.5 146  68 fail (0.46575342 0.53424658)
            78) y_model=binary 68  23 ok (0.66176471 0.33823529) *
            79) y_model=fuzzy 78  23 fail (0.29487179 0.70512821) *
     5) structure=A 279  65 fail (0.23297491 0.76702509) *
   3) x_shape=2,5 304  21 fail (0.06907895 0.93092105) *
```

### *Tree for the step-down max-T test*

```
Rule permsdmaxT: cells with FDR > 0.05 (fail) among the 1380 cells where FDR is defined
n= 1380

node), split, n, loss, yval, (yprob)
      * denotes terminal node

 1) root 1380 370 ok (0.73188406 0.26811594)
   2) x_shape=1,1,2,2,5,2 1076 140 ok (0.86988848 0.13011152)
     4) structure=B,C,D 797  30 ok (0.96235885 0.03764115) *
     5) structure=A 279 110 ok (0.60573477 0.39426523)
      10) x_shape=1,1,2,2 198  51 ok (0.74242424 0.25757576) *
      11) x_shape=5,2 81  22 fail (0.27160494 0.72839506)
        22) rho< 0.15 26  10 ok (0.61538462 0.38461538) *
        23) rho>=0.15 55   6 fail (0.10909091 0.89090909) *
   3) x_shape=2,5 304  74 fail (0.24342105 0.75657895)
     6) rho< 0.15 117  53 fail (0.45299145 0.54700855)
      12) structure=A,B,C 83  32 ok (0.61445783 0.38554217) *
      13) structure=D 34   2 fail (0.05882353 0.94117647) *
     7) rho>=0.15 187  21 fail (0.11229947 0.88770053) *
```

# S5. Index of Output Files

The program writes every table to the folder tables/ of its output folder, and tables/INDEX.csv records which file feeds which table or section. File names are those of the program; the numbering of the article follows this version. For each table and figure of the article, the program also copies the source files to by_table/ under names that carry the article’s numbering (for example, by_table/Table_S03__T_window_definition_sensitivity.csv); by_table/INDEX.csv lists the correspondence.

| Article | Output file | Experiment |
| --- | --- | --- |
| Figure 1 (worked example: consistency and null level of every observed row) | figures/Figure_worked_example_rows.pdf; .eps; .png | worked_example() |
| Figure 2 (null level and consistency by saturation) | figures/Figure_null_level_by_saturation.pdf; .eps; .png | E01 |
| Figure 3 (diagnostic procedure) | figures/Figure_diagnostic_procedure.pdf; .eps; .png | no computation |
| Table S9 (window by calibration sharpness) | tables/T_window_ranges_by_sharpness.csv; tables/T08_fuzzy_to_crisp.csv | E05 |

| Article | Output file | Experiment |
| --- | --- | --- |
| Table 2 and Table S11 (cells in which each rule works) | tables/T_rule_comparison_cells_in_window.csv | E01-E09 |
| Table 3 (parsimonious solutions) | tables/T08_T11_solution_level.csv | E10 |
| Table 4 (choice of the permutation procedure) | no computation | |
| Table 5 and Table S19 (worked example) | additional/worked_example_table.csv; worked_example_summary.csv; worked_example_rows.csv | worked_example() |
| Table S1 (values of Figure 2, all sixteen levels) | tables/S01_table1_all_levels.csv | E01 |
| Table S2 (list of experiments) | the list EXPERIMENTS in the program | |
| Table S7 (false admission rate by threshold) | tables/T03_threshold.csv | E08 |
| Table S4 (decision rules) | the list RULES in the program | |
| Table S10 (FDR and recall of truth table rows) | tables/T10_row_level_rules.csv | E01 |
| Table S13 (FDR of permutation rules by sample size) | tables/T_adjperm_theta_by_N_and_K.csv; tables/T_ncut_by_N_and_K.csv | E12 |
| Section 9 and S6.1 (model ambiguity) | tables/T_solution_model_ambiguity.csv; T_small_n_model_ambiguity.csv; T_small_n_model_ambiguity_by_N_K.csv | E10, E19 |
| Section 5.1 (onset of failure) | tables/T12_diagnostic_vs_onset.csv; tables/T13_onset_by_structure.csv | E01, E02 |
| Section 5.2 (sample size) | tables/T02_T14_sample_size.csv; tables/T14_onset_by_sample_size.csv | E06 |
| Section 5.2 (length of conjunctions) | tables/T04_false_admission_by_term_length.csv | E01 |
| Section S6.4 (fixed signal) | tables/T_fixed_signal.csv | E04 |
| Section 5.3 and Table S8 (tautology across thresholds) | tables/T_tau_sweep_solution.csv; tables/T_tau_sweep_robust_but_wrong.csv | E10, E10T |
| Section S6.17 (number of permutations; validation of $\theta$) | tables/T_permutation_resolution.csv; E11_validation.csv | E09, E11 |
| Section 7.1 (irrelevant conditions) | tables/T_irrelevant_conditions.csv | E03 |
| Section 7.2 (frequency cutoffs) | tables/T_ncut_by_N_and_K.csv; tables/T_ncut_summary.csv; tables/T_ncut_best_rule.csv | E12 |
| Section 7.3 (smallest safe $\theta$) | tables/T_adjperm_smallest_safe_theta.csv | E12 |
| Section 7.4 (correlated and skewed conditions, measurement error) | tables/T_correlation_marginals_error.csv | E07 |
| Figures S1 and S2 | figures/F1_false_admission_and_null_level.png; figures/F2_row_level_fdr_recall.png | E01 |
| Figure S3 (null level of a conjunction by number of conditions) | figures/Figure_null_level_by_k.pdf; .eps; .png; Figure_null_level_by_k_values.csv | formula (no simulation) |
| Section 6.2 and Table S12 (data without structure) | tables/T_null_calibration.csv | E13 |
| Section 7.4, Table S14 and Section S4 (factors crossed at random) | tables/T_stress_rule_summary.csv; T_stress_by_factor.csv; T_stress_worst_cells.csv; T_stress_tree_*.txt | E14 |
| Section 5.1 and Table S5 (calibration from raw data) | tables/T_raw_calibration.csv; T_raw_calibration_onset.csv; T_raw_calibration_windows.csv | E15 |
| Section 7.5 and Table S16 (small samples) | tables/T_small_n_structure.csv; tables/T_small_n_structure_by_N_K.csv | E16 |
| Section 7.5 and Table S17 (small samples, no structure) | tables/T_small_n_null.csv; tables/T_small_n_null_by_N_K.csv | E17 |
| Section 7.5 and Table S18 (small samples, solutions) | tables/T_small_n_solution_level.csv | E19 |
| Sections 5.1 and 9, Table S6 (structures with five and six conditions) | tables/T_larger_structures.csv; E18_windows.csv | E18 |
| Section 7.4 and Table S15 (shape of the condition distribution) | tables/T_condition_concentration.csv; E20_windows.csv | E20 |
| Section 4.3 and Table S3 (definition of the window) | tables/T_window_definition_sensitivity.csv | E01-E09 |
| Section 8.2 (representativeness of the worked example) | tables/T_small_n_structure.csv (fuzzy, four conditions, $N = 30$, saturation 7 and 9) | E16 |
| Section 8.3, Tables 6, S20 and S21 (application to published data) | realdata/published_data_summary.csv; realdata/SCHF_rows_country_blocks.csv; realdata/rows_*.csv | nulllevel_realdata.R |

# S6. Additional Results

This section gives details of results that the article summarizes. Section numbers without S refer to the article, and FDR denotes the causal FDR of the article (Section 4.3).

## S6.1 Model Ambiguity

When several minimal solutions fit a truth table equally well, we summarize them in two ways: the mean over the model space, and the best model in the space, reading the model space disjunctively (Rohlfing 2015; Arel-Bundock 2022). How much ambiguity arises differs greatly between designs. In E10 ($N = 200$, four conditions) it is rare. Among the combinations of rule and cell in which minimization returns a solution, the mean number of models per data set with a solution is between 1.00 and 1.09 in 93 percent and never exceeds 1.63. The two summaries agree on condition recall, exact recovery and correctness, and differ by at most 0.02 on the share of wrong disjuncts. In the small samples of E19 ($N = 20$, 30 and 60), ambiguity is common, especially with six conditions. The mean number of models per data set with a solution (the median over each rule’s cells) is 1.1 to 1.4 with four conditions and 3.6 to 5.8 with six, and it reaches 27 at most. With four conditions, the shares of correct solutions under the two summaries differ by at most 0.09 (for each row of Table S18). With six conditions the difference is larger. In data with structure, the share of correct solutions is 0.20 to 0.32 as the mean over the model space and 0.32 to 0.56 for the best model under the two-stage permutation test, and 0.23 to 0.40 and 0.46 to 0.55 under the uncorrected permutation test. Table S18 shows the mean. Under both permutation tests, and under either summary, the share of correct solutions is lower with six conditions than with four. Exact recovery is 0.03 or less with six conditions under either summary (output files tables/T_small_n_model_ambiguity.csv and T_small_n_model_ambiguity_by_N_K.csv). Designs with still more conditions may produce more ambiguity; Section 9 returns to this point.

## S6.2 Data-Generating Processes of E13 to E15

*No causal structure (E13).* The outcome is generated as in E01 from a second, independent draw of the conditions and then paired with the first draw. It therefore has the distribution of the corresponding saturation level but is independent of every condition analyzed, and every row coded sufficient is a false discovery.

*Factors crossed at random (E14).* E01 to E12 vary one or two factors at a time. E14 draws each factor independently and uniformly from its levels for 1,500 designs: process (binary or fuzzy), structure (A to D), saturation (levels 1 to 13), N (50, 100, 200, 500, 1,000), irrelevant conditions (0, 2, 4), correlation (0, 0.3, 0.6), the marginal distribution of the conditions (the four shapes of E07), measurement error (0, 0.05, 0.10), and sharpness (1, 2, 4).

*Calibration from raw data (E15).* Raw condition scores are standard normal and are calibrated by the direct method, with anchors at their 5th, 50th and 95th percentiles. The raw outcome is the indicator of the structure, or its blend with the fuzzy evaluation of the structure, scaled by a signal strength, with standard normal noise added. The outcome is calibrated with its crossover at a chosen quantile of the raw scores and its full-membership and non-membership anchors a fixed number of standard deviations on either side. Lowering the quantile moves the anchors down over the same raw scores. This is how outcome saturation arises in practice: a researcher who sets the crossover where most cases already lie above it obtains a saturated outcome.

## S6.3 Sample Size, Threshold and Length of Conjunctions

Because the onset is governed by the null level, which is a property of the distributions, adding cases does not move it. In E06 the onset falls at the same saturation level for every sample size from 30 to 1,000: an outcome mean of 0.50 under the binary process and 0.40 under the fuzzy process. Above the onset, more cases make matters worse rather than better. At a binary outcome mean of 0.62 the false admission rate is 0.91 with 30 cases and 0.9997 with 1,000, because the sampling variation that occasionally kept false terms below the threshold disappears.

A stricter threshold delays the onset by a few saturation levels (Table S7). At a binary outcome mean of 0.50 the false admission rate falls from 0.19 at 0.80 to 0.01 at 0.85 and to zero at 0.90. At 0.62, however, it remains 0.82 at 0.85 and 0.34 at 0.90, and at 0.72 it is 0.86 even at 0.95. Under the fuzzy process the threshold would have to exceed 0.90 to hold false admission below 0.05 at an outcome mean of 0.48. Raising the threshold also lowers the consistency of true rows relative to the cutoff, so it trades false admissions for missed true rows; Section 6 shows that no single value of $\tau$ gives a window under fuzzy calibration.

Conjunction lowers memberships and so raises the null level (Section 3.2). At an outcome mean of 0.50 under the binary process, the null level of false terms is 0.75 for two-literal terms, 0.80 for three and 0.83 for four, and their false admission rates are 0.000, 0.055 and 0.515. Under the fuzzy process at a mean of 0.48 the rates are 0.006, 0.779 and 0.999. Long conjunctions, which is what truth table rows are, reach the threshold first.

## S6.4 The Fixed-Signal Design (E04)

In the fixed-signal design (E04), the outcome distribution of the cases that satisfy the structure is held fixed and only the outcome of the other cases is raised, so that the contrast $m_1 - m_0$ narrows as saturation rises. With $m_1 = 0.80$ and $\kappa = 6$, the false admission rate is zero while $m_0 \leq 0.20$ (null level 0.72 or below), 0.017 at $m_0 = 0.25$ (null level 0.78), 0.25 at 0.30 (0.83), and 0.68 at 0.35 (0.87). The outcome of the cases on the true paths does not change, although the contrast narrows from 0.60 to 0.45 over this range. The onset again appears near the point at which the null level reaches the threshold.

## S6.5 Solutions Across Thresholds (E10T)

When enough false rows are coded sufficient, minimization absorbs every condition. Under the fixed threshold, the share of data sets in which the parsimonious solution is a tautology (the formula that declares every case sufficient) is 0.08 at a binary outcome mean of 0.50 and 1.00 from 0.63 onward. Under the fuzzy process it is 0.01 at 0.40 and 0.98 from 0.48 onward. The same holds with a frequency cutoff of three.

Such a result does not change across thresholds (E10T; Table S8). Once the binary outcome mean reaches 0.63, or the fuzzy outcome mean 0.55, the tautology rate is 1.00 at every threshold from 0.70 to 0.85, and no correct solution appears at any of them. At 0.90 it is still 0.32 (binary, mean 0.63) and 0.65 (fuzzy, mean 0.55), and one saturation level higher it is 1.00 at 0.90 as well. The solution would therefore pass a robustness check of the threshold (Section 2.2) while being wrong. At lower saturation a stricter threshold does help: at a binary mean of 0.50, solutions are correct in 86 percent of data sets at 0.85 and in 97 percent at 0.90, although at 0.70 they are all tautologies. The permutation rules, which do not depend on the threshold, return no tautology in any cell and return correct solutions in 73 to 100 percent of the data sets that yielded a solution.

## S6.6 Calibration From Raw Data (E15)

The data-generating processes of E01 to E12 draw memberships directly. E15 instead calibrates raw scores and produces saturation by lowering the crossover of the outcome, as a researcher would by placing it where most cases already lie above it. The fixed threshold fails at the same point. With anchors close to the crossover, the false admission rate reaches 0.10 when the crossover is placed at the 40th percentile of the raw outcome, so that 60 percent of cases lie above it and the outcome mean is about 0.60. With wider anchors, which leave more memberships near 0.5, it fails earlier, at outcome means of 0.44 to 0.52, as Section 5.4 would lead one to expect. Across the sixteen combinations of signal strength, anchor width, blend and N, the null level of the corners at the onset lies between 0.81 and 0.87, the range found in E01 and E02. The diagnostic (mean null level at or above 0.80) warns at the same step in eleven combinations and one step earlier in five, and it never warns late. The onset is therefore a property of consistency, not of the way the simulated memberships were drawn (Table S5).

## S6.7 Row-Level Behavior of the Competing Rules

Table S10 gives the FDR and recall of the main rules at four saturation levels of the baseline design.

An FDR of 0.625 means that every observed row was coded sufficient, because ten of the sixteen corners are false under structure B. The modified consistency of Veri (2019) coded no row at its published thresholds until saturation was high, and it is omitted from the table; its FDR is 0.36 at a binary mean of 0.62 and 0.96 at 0.72.

Three patterns stand out. Every rule that compares a consistency-type measure with a fixed value (the fixed threshold with or without PRI, prevalence-adjusted and contrapositive consistency, and Haesebrouck’s measure) passes from admitting nothing to admitting everything within the range of Table S10. PRI at 0.70 delays the passage by one or two levels but does not prevent it. The $p_I$ test with the observed-distribution reference keeps FDR low throughout but recovers few true rows. The permutation rules keep FDR at or below 0.015 at every level and keep recall high under the fuzzy process; under the binary process their recall falls as saturation rises. The two-stage rule has the FDR of the uncorrected test and nearly its recall. The two part only under the binary process at high saturation, where the first stage finds no row in a growing share of data sets.

## S6.8 Irrelevant Conditions (E03) and Frequency Cutoffs (E12)

Adding conditions unrelated to the outcome multiplies the truth table rows and thins them. In E03, with four irrelevant conditions added to the four causal ones (eight in all), the number of observed rows rises from 16 to about 139. The uncorrected permutation test admits false rows at rates up to 0.27 under the binary process and 0.06 to 0.09 under the fuzzy process, and its recall falls. The cause is multiplicity: with more than a hundred rows each tested at 0.05, some false rows pass by chance.

A frequency cutoff and a correction address this. Restricting the test to rows with at least three cases raises the share of E03 cells in which FDR is at most 0.05 from 0.67 to 0.93, and adding BH correction over those rows raises it to 1.00, with a maximum FDR of 0.038 (shares over the cells with four to eight conditions in which FDR is defined; with eight conditions alone they are 1 of 8, 7 of 8 and 7 of 7). The cost is recall. Among true rows with at least three cases, the corrected rule recovers at most 0.22 under the binary process and 0.03 to 0.73 under the fuzzy process, falling as saturation rises, and none at the highest levels.

The two-stage procedure does not address this problem. Once the first stage finds some row, the second stage tests every row at 0.05, so across the E03 cells with four to eight conditions the share in which the two-stage test keeps FDR at or below 0.05 is 0.57, and with eight conditions it is 0 of 8. Restricting both stages to rows with at least three cases raises these to 0.93 and 8 of 8. With many conditions, a frequency cutoff or a correction is therefore required whichever test is used.

Experiment E12 crosses frequency cutoffs (counts of 2, 3, 5 and 10 cases, and shares of 0.5, 1 and 2 percent of N) with sample sizes from 50 to 2,000 and with four, six or eight conditions. The effect of a cutoff depends on the number of cases per observed row (N divided by the number of observed rows; in the simulated data no membership equals 0.5 exactly, so every case belongs to one row), not on N or on the number of conditions separately.

- With ten or more cases per row (four conditions and $N \geq 200$), no row falls below a cutoff of three, and the cutoff changes nothing.
- With one to three cases per row (eight conditions and $N \leq 200$, or six conditions and $N \leq 100$), a cutoff of two or three lowers FDR, but recall falls to between zero and about 0.1. For example, with eight conditions, $N = 200$ and the binary process, FDR falls from 0.071 to 0.027 and recall from 0.27 to 0.03. Such data do not contain the information needed to distinguish true from false rows, and no cutoff can supply it.
- Cutoffs proportional to N discard many true rows in large samples. At 2 percent of $N = 2{,}000$, recall is zero with eight conditions.

These results bear on the debate summarized in Section 2.2. They do not support a fixed ratio of cases to conditions. They show that the information available to the decision rule is set by how many cases populate each observed row, which grows with N and falls with the number of conditions, and they leave to the theory of the study whether to add cases or to restrict the conditions (Glaesser 2025; Thiem and Mkrtchyan 2024).

## S6.9 The Large-Sample Hazard in Detail (E12)

E12 also reveals a problem that grows with sample size. Under the fuzzy process with six or eight conditions, the FDR of the uncorrected permutation test rises with N (Table S13). With eight conditions it is 0.068 at $N = 200$, 0.147 at $N = 1,000$ and 0.203 at $N = 2,000$. BH correction lowers but does not remove the rise (0.038, 0.091, 0.154). The binary process and the four-condition design show no such rise.

The explanation is one that the permutation test cannot exclude by design. Under fuzzy calibration a false row overlaps partly with the true paths, so its membership is weakly but genuinely associated with the outcome, and with enough cases the test detects that association. The test answers whether a row is associated with the outcome more than chance allows; it does not answer whether the row is sufficient. In small samples the two questions give the same answer often enough, whereas in large samples they part. The two-stage procedure does not help here, because these data do contain structure and the first stage opens. It guards against noise, not against weak association.

Two responses work. The step-down max-T correction controls the familywise error of the first kind (coding some row sufficient when the outcome is independent of it), and it also kept the causal FDR at or below 0.044 in every fuzzy cell of E12. With six or eight conditions its recall is 0.71 to 1.00 for $N \geq 1,000$ but 0.05 to 0.45 at $N = 200$, and with four conditions it is about 0.90 at $N = 200$. Under the binary process its FDR is at most 0.007 for $N \geq 500$. With six or eight conditions and $N \leq 200$, however, it exceeds 0.05 in four cells, up to 0.19; all four are at the highest saturation level (outcome mean 0.63), in cells where the test codes any row in only 6 to 12 percent of data sets. Alternatively, a lower bound on chance-adjusted consistency can be combined with the test, so that a row must be both significant and substantial. The required bound, however, depends on the design. The smallest $\theta$ that holds mean FDR at 0.05 is zero for four conditions, about 0.15 for six, and 0.20 to 0.30 for eight, and at the highest saturation level even 0.30 leaves FDR between 0.05 and 0.08 in some cells. No single value can be recommended. This is the large-sample counterpart of the familiar observation that significance and size are different questions. In the setting of QCA, it is distinct from the hazard identified by Arel-Bundock (2022), which arises from measurement error rather than from the graded overlap of fuzzy sets.

## S6.10 Factors Crossed at Random (E14)

The experiments so far vary one or two factors at a time, and the hazard of Section 7.3 appeared only when sample size and the number of conditions were crossed. E14 therefore draws all nine design factors at random for 1,500 designs (Section 4.2), so that interactions that no single experiment anticipates can appear.

Among the designs in which a rule’s FDR is defined (Table S14, Panel A), the share in which the rule keeps FDR at or below 0.05 is 0.15 for the fixed threshold, 0.19 for chance-adjusted consistency at 0.10, 0.52 for the uncorrected permutation test, 0.53 for the two-stage test, 0.67 for the BH-corrected test on rows with at least three cases, and 0.73 for the step-down max-T test. The ordering of Section 6 holds, but no rule is safe in every design.

Classification trees of the cells in which a rule’s FDR exceeds 0.05 split first on the marginal distribution of the conditions, for every permutation rule examined. With conditions skewed toward zero, the share of cells with FDR at or below 0.05 falls to 0.06 for the uncorrected test, 0.07 for the two-stage test, 0.22 for the BH-corrected test on rows with at least three cases, and 0.24 for the step-down max-T test. Among the remaining designs, the next splits are the causal structure (structure A, in which two of the four conditions are irrelevant) and a correlation of 0.6 between conditions. Sample size, measurement error and calibration sharpness matter less. Skew toward zero, which Thomann and Maggetti (2020) identified as inflating consistency, also defeats every test of consistency against its null level that we examine (Table S14 and Section S4).

## S6.11 Small Samples (E16, E17, E19)

Many applied studies analyze about 20 to 80 cases with four to seven conditions. E16 uses data with causal structure B and sets the number of cases to 15, 20, 30, 40, 60 or 80, the number of irrelevant conditions to zero to three (four to seven conditions in all), and the saturation level to 3, 5, 7 or 9. E17 uses the same design but generates the outcome from a separate draw of the conditions (as in E13), so that there is no causal structure. E19 minimizes each rule’s coding with QCA for data with and without structure, with $N = 20$, 30 or 60, four or six conditions, and saturation levels 3, 5 and 7.

In this range there are about one to five cases per row (Table S16). The null level (the mean over the corners) exceeds 0.80 in every design under the fuzzy process, and under the binary process in every design from saturation level 5 on. At saturation level 3 under the binary process it is 0.67 to 0.73.

In data without structure, the fixed threshold and the consistency gap code some row as sufficient in 75 to 100 percent of data sets (Table S17). In data with structure, 41 to 63 percent of the rows they code sufficient are false (Table S16). At the level of minimized solutions, the fixed threshold returns a tautology or some solution in 68 to 100 percent of data sets even without structure. Adding PRI $\geq 0.70$ reduces tautologies to 1 to 27 percent, but non-tautological solutions then appear in 21 to 64 percent of data sets (Table S18, Panel A).

In data without structure, the two-stage test codes some row as sufficient in 2.6 to 5.0 percent of data sets (3.6 percent on average over cells, at most 6.8 percent) and reports a solution in 4 to 5 percent. Together with E13 ($N$ from 50 to 1,000), the two-stage test stays near the nominal level for $N$ from 15 to 1,000. In data with structure, the share of data sets in which the first stage opens and the recall are low (Table S16). Table S16 averages over saturation levels; counted by design cell, including the saturation level, the number of cells inside the window is 1 of 192 for the two-stage test (fuzzy process, four conditions, $N = 80$, saturation level 5; recall 0.82, FDR 0.020), 3 for the uncorrected permutation test, and 0 for the fixed threshold, the consistency gap and chance-adjusted consistency. At the level of solutions, with four conditions and $N = 60$, the two-stage test reports a solution in 41 percent (binary) and 88 percent (fuzzy) of data sets, and 79 and 85 percent of those solutions are correct. With six conditions, the share of reported solutions that are correct is low under every rule (Table S18, Panel B). This share is the mean over the model space. With six conditions, many solutions fit equally well, and the share is higher when the best model is counted; even so, under both permutation tests it is lower with six conditions than with four (Section S6.1).

We also examined a rule whose first stage is replaced by an omnibus test based on a sum statistic (Table S4). Its error in data without structure was almost the same as that of the max-T first stage (3.4 percent on average over cells, against 3.6 percent), and the share of data sets in which the first stage opens and the recall hardly changed. The article therefore uses the max-T first stage.

## S6.12 Structures with Five and Six Causal Conditions (E18)

Structure E uses five causal conditions and structure F six. The FDR of the fixed threshold is 0.01 or less in cells with a null level below 0.75 and 0.50 to 0.66 in cells with a null level of 0.80 or more. As in the baseline design, it rises steeply where the null level approaches the threshold. Under neither structure did the fixed threshold or the consistency gap have any cell inside the window (Table S6). The share of cells in which the permutation rules kept FDR at or below 0.05 is 0.63 to 1.00. The cells in which the two-stage test exceeded 0.05 (up to 0.15) are the lowest saturation level of the binary process (where true rows rarely become sufficient), its highest level (null level of 0.99 or more), and $N = 500$ under the fuzzy process. The last is the same phenomenon as in Section 7.3, in which large samples pick up weak association. With structure F, which has six conditions, cases are spread over many rows, so recall falls and few cells are inside the window.

## S6.13 Shape of the Condition Distribution (E20)

We varied the condition distribution from Beta(1, 1) (uniform) to Beta(10, 10) (concentrated near 0.5) and compared it with the skewed distributions Beta(2, 5) and Beta(5, 2) of E07 (Table S15). The more memberships cluster near 0.5, the smaller the windows of the permutation rules (10, 8, 4 and 3 cells for the uncorrected permutation test), the lower the recall of true rows, and the higher the FDR. A case near 0.5 belongs almost equally to neighboring corners, so the differences in consistency between rows shrink. Skew toward zero (Beta(2, 5)) raises FDR further (0.28 under the fuzzy process with $N = 200$). Skew toward one (Beta(5, 2)) raises the null level to 0.92 to 0.97, and FDR is low but so is recall. The fixed threshold had no window under any distribution. From Beta(1, 1) to Beta(10, 10) at $N = 200$, the recall of the two-stage test under the fuzzy process fell from 0.99 to 0.58, and its FDR under the binary process rose from 0.008 to 0.104.

## S6.14 Definition of the Window and Monte Carlo Error

When the window criterion (FDR $\leq 0.05$ and recall $\geq 0.80$) is varied, with the upper bound on FDR from 0.025 to 0.10 and the lower bound on recall from 0.70 to 0.90, the ranking of the rules by the number of cells in which they work hardly changes. The Spearman rank correlation with the definition used in the article is 0.96 to 0.99 (Table S3). Under every definition, the uncorrected permutation test and the two-stage test rank at the top, and the fixed threshold and similar rules at the bottom. Each share in a cell is computed from 100 to 1,000 data sets (100 in E14). With 500 data sets the Monte Carlo standard error is at most 0.022, when the share is 0.5, and about 0.010 for shares near 5 percent.

## S6.15 Application to Published Data (Section 8.3)

*Choice of data.* We used every data set included in the packages QCA (Thiem and Dușa 2013) and SetMethods (Oana and Schneider 2018) that comes from a published study, has a fuzzy-set outcome, and has its outcome identified in the package documentation. We excluded crisp-set and multi-value data, raw data before calibration, fictitious data (JOBF), and data whose outcome is not identified (KAF). Where the same data appear in both packages (LF and LIPF, Emme and EMMF), we used the SetMethods version, and a derived column (HorG in SAMF) was not included among the conditions. Paykani, Rafiey, and Sajjadi (2018) analyze both high life expectancy and its negation (low life expectancy), so we treated them as two analyses. This gave eleven analyses from ten data sets. The memberships were used as included, without recalibration.

*Computation.* For every observed row of each analysis (a row with at least one case with membership above 0.5), we computed consistency, the null level, chance-adjusted consistency, PRI, and the p values of the uncorrected permutation test and the step-down max-T test (9,999 permutations, random seed 20261207). The procedure is that of Section 8.1 and uses the same functions as the worked example (Section 8.2). No minimization was performed. These examples show what the procedure reports in real data; they do not evaluate the conclusions of the original studies.

*Results.* In 7 of the 11 analyses, the null level of some observed row exceeded 0.80. In all seven, the rows coded sufficient by the threshold of 0.80 included rows with p of 0.05 or more even under the uncorrected permutation test (Table S21). In the remaining four analyses, which have no row with a null level above 0.80, there were three such rows in all (two in PENF and one in LIPF). The largest null level in PENF is 0.798, just below the threshold. In PAYF (HL), where the null levels are low, all 11 rows coded sufficient by the threshold of 0.80 also exceeded chance under the permutation test, and so did two further rows whose consistency is below 0.80.

Where null levels are low, the fixed threshold can even act conservatively. The first stage of the two-stage test did not open in four analyses (PENF, EMMF, LIPF and CVF), all with 45 cases or fewer and few cases per row. This agrees with the results of Section 7.5.

*Independence of cases.* The permutation test assumes that cases can be interchanged (exchangeability). Of the eleven analyses, SCHF (country × time point), THOF (directive × country), VISF (governments within countries), SAMF (periods within countries) and CVF (ethnic minorities within countries) have grouped cases. Case-level permutation ignores the similarity of cases within a group and so tends to understate p. The results of Table S21 for these analyses should therefore be read as optimistic. In SCHF the groups are of equal size (four time points per country), so we also ran a permutation that treats the four time points of each country as one block and reassigns the outcome across countries (9,999 permutations, random seed 20261208). The mean consistency under country-level reassignment differed from the null level by at most 0.073. The first stage, on the other hand, did not open (the smallest step-down max-T p was 0.231; Table S20). The conditions of SCHF are also strongly correlated (0.65 between employment protection and collective bargaining, and 0.70 between collective bargaining and occupational training), so following Table 4 this is a case for the most cautious procedure, step-down max-T. Under it, one row is coded sufficient with case-level permutation (EMP $\wedge$ BARGAIN $\wedge$ UNI $\wedge$ OCCUP $\wedge$ STOCK $\wedge$ MA, step-down max-T $p = 0.032$) and none with country-level permutation (the max-T columns of Table S20), so the conclusion is the same under either rule. The function nulllevel() selects step-down max-T automatically from this correlation. For the other grouped data, the groups are of unequal size, and the same reassignment was not performed.

*Applying the rules of Table 4.* The codings in Table S21 use the two-stage test, the default rule of Step 3. When the rules of Table 4 are applied to all eleven analyses, step-down max-T is used in the six analyses whose conditions are strongly correlated (the two PAYF analyses, SCHF, THOF, LIPF and NF; the largest absolute correlation between conditions is 0.64 to 0.90). The rows coded sufficient then fall from 13 to 8 in PAYF (HL), from 19 to 16 in PAYF (LL), from 4 to 1 in SCHF, from 6 to 4 in THOF and from 2 to 1 in NF, and LIPF remains at zero. Because the step-down max-T p is never smaller than the uncorrected p, the analyses in which some row is coded sufficient are the same as under the two-stage test (note to Table S21).

*Sources of the data (not in the references of the article).*

## S6.16 Computing the Standard Deviation under Reassignment, and p Values

With $a_{ij} = \min(C_i, Y_j)$, row sums $R_i = \sum_j a_{ij}$, column sums $Q_j = \sum_i a_{ij}$ and grand total $G$, the sum of squares of Section 3.3 of the article equals

$$\sum_i \sum_j a_{ij}^2 - \frac{1}{n} \sum_i R_i^2 - \frac{1}{n} \sum_j Q_j^2 + \frac{G^2}{n^2}.$$

Once $Y$ is sorted, $R_i$ is the sum of the $Y_j$ that do not exceed $C_i$ plus $C_i$ times the number of $Y_j$ that exceed it. $\sum_j a_{ij}^2$ follows in the same way from the cumulative sums of $Y_j^2$, and, once $C$ is sorted, so does $Q_j$. Every term is therefore obtained at a cost of order $n \log n$. The program checks this result against 20,000 random permutations, and nulllevel_check.R checks it against the mean and standard deviation over all 5,040 permutations of seven cases (Section S1).

In these checks, the mean given by the closed form agreed with the mean of 20,000 random permutations within Monte Carlo error (within four Monte Carlo standard errors), and the standard deviation agreed within 3 percent.

Rows with zero standard deviation. If the standard deviation of a row is zero, its consistency does not vary under reassignment. Such a row cannot be standardized and is left out of the max-T comparison (its step-down max-T p is undefined). Its uncorrected p is then 1, because every permuted consistency equals the observed one and ties count as at least as large, so the row is never coded sufficient.

p values. The uncorrected permutation p of a row is (1 + the number of permutations whose consistency is at least the observed consistency) / (B + 1), where B is the number of permutations and a tolerance of $10^{-12}$ is applied, so that ties count as at least as large. The step-down max-T p values are computed from the same permutations and made monotone. A mid-p version, which counts ties as one half, is computed for comparison (Section S6.17).

Undefined chance-adjusted consistency. Chance-adjusted consistency is undefined when $E_0 = 1$ (Section 3.5 of the article). In the program it is treated as undefined whenever $E_0$ exceeds 0.9999, because the denominator $1 - E_0$ is then too small to give a stable value. A row whose value is undefined is never coded sufficient by a rule based on chance-adjusted consistency.

## S6.17 Number of Permutations and the Cutoff for Chance-Adjusted Consistency

With 199, 999 or 1,999 permutations (E09), the FDR and recall of the permutation rules agreed within Monte Carlo error. In highly saturated data, many permuted values equal the observed one, and the mid-p version found more true rows.

We also examined the cutoff for chance-adjusted consistency. A cutoff chosen to maximize the window on two of the four causal structures ($\theta = 0.15$) worked in 21 cells when applied to the other two structures, against 23 for the uncorrected permutation test and 0 for the fixed threshold (E11). A cutoff placed on the adjusted effect size thus performs close to the permutation test, but no single cutoff serves every design (Section S6.9).

## S6.18 Solutions of the Two-Stage Test (E10)

Whenever its first stage opens, the two-stage test gives the same solution as the uncorrected test. What it loses is the recall of the true conditions at high saturation under the binary process. At an outcome mean of 0.72 (saturation level 9), the share of the four causal conditions that appear in the solution, averaged over all data sets with zero where no solution is reported, was 0.48 for the two-stage test against 0.91 for the uncorrected test (output file tables/T08_T11_solution_level.csv). There the first stage often finds nothing, and no solution is reported.